\documentclass[a4paper,10pt]{article}
\usepackage[bbgreekl]{mathbbol}
\usepackage[small]{titlesec}
\usepackage[utf8]{inputenc}
\usepackage[T1]{fontenc}
\usepackage[]{mdframed}
\usepackage{mathrsfs}
\usepackage[backend=biber,style=alphabetic,natbib=false,giveninits=true,doi=true,isbn=false,url=false,date=year,maxbibnames=99,sorting=nty,defernumbers=true]{biblatex}
\DeclareNameAlias{default}{family-given}

\DeclareFieldFormat[article]{title}{#1}
\renewbibmacro{in:}{}
\DeclareFieldFormat[article]{pages}{#1}
\DeclareFieldFormat{journal}{#1}
\renewcommand\bf\bfseries

\renewbibmacro*{volume+number+eid}{\printfield{volume}\setunit*{\addnbspace}\printfield{number}\setunit{\addcomma\space}\printfield{eid}}
\DeclareFieldFormat[article]{number}{\mkbibparens{#1}}
\DeclareFieldFormat[article]{volume}{\textbf{#1}}
\DeclareFieldFormat{year}{\mkbibparens{#1}}
\DeclareBibliographyDriver{article}{\printnames{author}:\newunit\newblock
	\printfield{title}\newunit\newblock
	\printfield{journaltitle}
	\newunit
	\iffieldundef{number}{\printfield{volume}}{\printfield{volume}\addspace\printfield{number}}
	\addcomma\addspace\printfield{pages}\addspace
	\printfield{year}
}
\AtEveryBibitem{\clearfield{month}}
\AtEveryBibitem{\clearfield{day}}
\usepackage[english]{babel}
\usepackage{csquotes}
\usepackage{bbm}
\usepackage[leqno]{amsmath}
\usepackage{amsfonts,amsthm,amsbsy,amssymb,dsfont,stmaryrd}
\usepackage{aliascnt}
\usepackage[dvipsnames]{xcolor}
\usepackage{braket}

\makeatletter
\newcommand{\leqnomode}{\tagsleft@true\let\veqno\@@leqno}
\newcommand{\reqnomode}{\tagsleft@false\let\veqno\@@eqno}
\makeatother

\usepackage{mathtools}
\usepackage[makeroom]{cancel}

\numberwithin{equation}{section}

\newcommand\myshade{85}
\colorlet{mylinkcolor}{violet}
\colorlet{mycitecolor}{YellowOrange}
\colorlet{myurlcolor}{Aquamarine}

\usepackage[left=2.5cm,right=2.5cm,top=2.5cm,bottom=2.5cm]{geometry}
\usepackage[unicode=true,pdfusetitle,
bookmarks=true,bookmarksnumbered=false,bookmarksopen=false,
breaklinks=false,pdfborder={0 0 1},backref=false,
linkcolor  = mylinkcolor!\myshade!black,
citecolor  = mycitecolor!\myshade!black,
urlcolor   = myurlcolor!\myshade!black,
colorlinks = true,
]
{hyperref}

\usepackage{tikz}
\usetikzlibrary{arrows}
\usetikzlibrary{intersections}

\usepackage{graphicx}
\usepackage{caption}
\usepackage{slashed}
\definecolor{ct_black}{HTML}{000000}
\definecolor{ct_orange}{HTML}{ED872D}
\definecolor{ct_purple}{HTML}{7A68A6}
\definecolor{ct_blue}{HTML}{348ABD}
\definecolor{ct_turquoise}{HTML}{188487}
\definecolor{ct_red}{HTML}{E32636}
\definecolor{ct_pink}{HTML}{CF4457}
\definecolor{ct_green}{HTML}{467821}

\definecolor{ct2_green}{HTML}{9FF781}
\definecolor{ct2_green_dark}{HTML}{088A08}

\providecommand{\assumptionname}{Assumption}
\providecommand{\claimname}{Claim}
\providecommand{\corollaryname}{Corollary}
\providecommand{\definitionname}{Definition}
\providecommand{\lemmaname}{Lemma}
\providecommand{\propositionname}{Proposition}
\providecommand{\remarkname}{Remark}
\providecommand{\theoremname}{Theorem}
\providecommand{\examplename}{Example}

\theoremstyle{plain}
\newtheorem{thm}{\protect\theoremname}[section]

\newaliascnt{lem}{thm}
\newtheorem{lem}[lem]{\protect\lemmaname}
\aliascntresetthe{lem}

\newaliascnt{cor}{thm}
\newtheorem{cor}[cor]{\protect\corollaryname}
\aliascntresetthe{cor}

\newaliascnt{prop}{thm}
\newtheorem{prop}[prop]{\protect\propositionname}
\aliascntresetthe{prop}

\newaliascnt{claim}{thm}

\aliascntresetthe{claim}

\newaliascnt{assumption}{thm}
\newtheorem{assumption}[assumption]{\protect\assumptionname}
\aliascntresetthe{assumption}

\theoremstyle{remark}
\newaliascnt{rem}{thm}
\newtheorem{rem}[rem]{\protect\remarkname}
\aliascntresetthe{rem}

\theoremstyle{definition}
\newaliascnt{defn}{thm}
\newtheorem{defn}[defn]{\protect\definitionname}
\aliascntresetthe{defn}

\theoremstyle{plain}
\newaliascnt{example}{thm}
\newtheorem{example}[example]{\protect\examplename}
\aliascntresetthe{example}

\newtheorem*{lem*}{\protect\lemmaname}

\usepackage[nameinlink]{cleveref}

\crefname{section}{Section}{Sections}
\crefname{appendix}{Appendix}{Appendices}
\crefname{figure}{Figure}{Figures}
\crefname{assumption}{Assumption}{Assumptions}
\crefname{thm}{Theorem}{Theorems}
\crefname{lem}{Lemma}{Lemmas}
\crefname{cor}{Corollary}{Corollaries}
\crefname{prop}{Proposition}{Propositions}
\crefname{claim}{Claim}{Claims}
\crefname{rem}{Remark}{Remarks}
\crefname{defn}{Definition}{Definitions}
\crefname{example}{Example}{Examples}
\crefname{table}{Table}{Tables}

\Crefname{section}{Section}{Sections}
\Crefname{appendix}{Appendix}{Appendices}
\Crefname{figure}{Figure}{Figures}
\Crefname{assumption}{Assumption}{Assumptions}
\Crefname{thm}{Theorem}{Theorems}
\Crefname{lem}{Lemma}{Lemmas}
\Crefname{cor}{Corollary}{Corollaries}
\Crefname{prop}{Proposition}{Propositions}
\Crefname{claim}{Claim}{Claims}
\Crefname{rem}{Remark}{Remarks}
\Crefname{defn}{Definition}{Definitions}
\Crefname{example}{Example}{Examples}
\Crefname{table}{Table}{Tables}

\crefformat{equation}{(#2#1#3)}
\crefrangelabelformat{equation}{(#3#1#4--#5#2#6)}
\crefmultiformat{equation}{(#2#1#3}{, #2#1#3)}{#2#1#3}{#2#1#3}
\Crefmultiformat{equation}{(#2#1#3}{, #2#1#3)}{#2#1#3}{#2#1#3}

\newcommand{\ee}{\operatorname{e}}
\newcommand{\ii}{\operatorname{i}}
\newcommand{\Mat}{\operatorname{Mat}}

\newcommand{\ZZ}{\mathbb{Z}}
\newcommand{\TT}{\mathbb{T}}

\newcommand{\RR}{\mathbb{R}}

\newcommand{\CC}{\mathbb{C}}

\newcommand{\EE}{\mathbb{E}}

\newcommand{\calB}{\mathcal{B}}

\newcommand{\calF}{\mathcal{F}}
\newcommand{\calN}{\mathcal{N}}

\newcommand{\calD}{\mathcal{D}}

\newcommand{\calH}{\mathcal{H}}

\newcommand{\calJ}{\mathcal{J}}

\newcommand{\Gras}[2]{\operatorname{Gr}_{#1}(#2)}

\newcommand\norm[1]{\left\lVert#1\right\rVert}
\newcommand{\ip}[2]{\langle #1, #2 \rangle}
\newcommand{\HSip}[2]{\langle #1, #2 \rangle_{\mathrm{HS}}}

\newcommand{\dif}{\operatorname{d}\!}
\newcommand{\tr}{\operatorname{tr}}

\renewcommand{\Im}[1]{\operatorname{\mathbb{I}\mathbbm{m}}\{#1\}}
\renewcommand{\Re}[1]{\operatorname{\mathbb{R}\mathbbm{e}}\{#1\}}

\newcommand{\Id}{\mathds{1}}

\newcommand{\BLO}[1]{\mathcal{B}(#1)}

\newcommand{\br}[1]{\left(#1\right)}

\newcommand{\diag}{\operatorname{diag}}

\newcommand{\im}{\operatorname{im}}

\usepackage{environ}

\NewEnviron{malign}{\begin{align}\begin{split}
			\BODY
	\end{split}\end{align}
}

\newcommand{\HSn}[1]{\norm{#1}_{\mathrm{HS}}}

\newcommand{\eq}[1]{\begin{align*}#1\end{align*}}
\newcommand{\eql}[1]{\begin{align}#1\end{align}}

\title{Minimal Quantum Geometry for Disordered Systems}
\author{\href{mailto:zd0134@princeton.edu}{Zachary Ducorsky}\\
{\footnotesize Department of Physics, Princeton University}\\[0.5em]
\href{mailto:jacobshapiro@princeton.edu}{Jacob Shapiro}\\
{\footnotesize Department of Mathematics, Princeton University and Faculty of Mathematics, University of Vienna}
}
\date{\today}
\begin{document}
\reqnomode
\maketitle
\begin{abstract}
We study the motion of two electrons with an on-site attraction projected onto a pair of flat bands related by time reversal. Without assuming translation invariance we compute the Drude weight of the pair, i.e., the time-averaged response of its current to an electric impulse. As initial state we take the normalized projection of the sum of the on-site pairs in a box.

Assuming locality, uniform pairing and the existence of certain thermodynamic limits, we prove that the Drude weight in any given direction is proportional to the infimum of the one-electron quantum metric in that direction over bounded changes of the position coordinate. In the periodic case it suffices to vary the positions of the orbitals in one unit cell and we recover, for a simple lowest pair eigenvalue at zero momentum, the formula of Huhtinen et al.\ for the inverse effective mass. In general the infimum need not be attained. Even then, in two dimensions a nonzero Chern number of the spin-up band implies a strictly positive Drude weight in every direction. We exhibit a disordered flat Chern band for which the uncorrected quantum geometric tensor is unchanged whereas the trace of the Drude tensor strictly decreases.
\end{abstract}
\tableofcontents

\section{Introduction}\label{sec:introduction}
An electron in a flat band evolves only by a phase. Two such electrons, once allowed to interact, may propagate together~\cite{VidalEtAl2000}. What determines the mobility of the pair?

In a crystal one can ask for the inverse effective mass of a bound pair. Its relation to the quantum metric of the one-electron band~\cite{TormaLiangPeotta2018,Iskin2021,Iskin2022} presents a puzzle. We can change the metric by moving the orbitals within a unit cell, keeping all hopping amplitudes and the interaction fixed~\cite{FruchartEtAl2014,SimonRudner2020}. How could this affect the dispersion relation of the pair? In the projected flat-band problem of Huhtinen et al.~\cite{HuhtinenEtAl2022} it is the \emph{minimal} metric, obtained by varying the orbital positions, that determines the inverse mass.

What if there is neither a unit cell in which to vary the positions nor a total momentum with respect to which to differentiate the energy? We allow bounded changes of the orbital positions from site to site and measure the mobility by the response of the pair to an electric impulse. Our main result is a necessary and sufficient condition for minimality without translation invariance. The one-electron projection defines an electrical network on which the currents must balance in mean square. The infimum of the metric determines the Drude weight of the pair even when no bounded change of coordinates attains it.

\paragraph{The one-electron geometry.}
Let $P$ project onto the flat band of a spin-up electron on $\ell^2(\ZZ^d)\otimes\CC^N$. Write $a=(x,\alpha)$ for orbital $\alpha$ at site $x$, and similarly $b=(y,\beta)$. The canonical position operators are given by $X_i\delta_a=x_i\delta_a$.

What do we vary? We keep $P$ fixed and change the coordinates assigned to the orbitals. A correction $\varphi=(\varphi_1,\ldots,\varphi_d)$ consists of bounded real functions $\ZZ^d\times\Set{1,\cdots,N}\to\RR$ of the site \emph{and} the orbital. The corrected position operators are
\eq{
 Y_i^\varphi=X_i+M_{\varphi_i},\qquad
 Y_i^\varphi\delta_a=(y_i^\varphi)_a\delta_a,\qquad
 (y_i^\varphi)_a=x_i+(\varphi_i)_a.
}
For a self-adjoint generator $A$ we write $\delta_A(P):=\ii[A,P]$ for the tangent to $e^{\ii tA}Pe^{-\ii tA}$ at $t=0$. For tangent operators $V,W$ at $P$, the real-space quantum geometric tensor and its real part, the quantum metric, are
\eq{
 Q_P(V,W)=\tau(PVW),\qquad g_P(V,W)=\Re{Q_P(V,W)}.
}
Here $\tau$ is the trace per unit volume. We sum over all $N$ orbitals at each site of $\Lambda_n=[-n,n]^d\cap\ZZ^d$, divide by $|\Lambda_n|$ and take $n\to\infty$. For the corrected coordinates, \cref{sec:qgt} gives, whenever the limits exist,
\eql{\label{eq:intro metric}
 g_P(\delta_{Y_i^\varphi}(P),\delta_{Y_j^\varphi}(P))
 =\lim_{n\to\infty}\frac1{2|\Lambda_n|}
 \sum_{\substack{a=(x,\alpha)\\x\in\Lambda_n}}\sum_b |P_{ab}|^2
 \br{(y_i^\varphi)_a-(y_i^\varphi)_b}
 \br{(y_j^\varphi)_a-(y_j^\varphi)_b}.
}
The quantum metric~\cite{ProvostVallee1980} enters the theory of Wannier spread and localization~\cite{MarzariVanderbilt1997,SouzaEtAl2000,Resta2005}. For real-space formulations see~\cite{MarrazzoResta2019,MartinezEtAl2025}.

\paragraph{Which coordinates minimize the metric?}
For each $i$ we minimize $g_P(\delta_{Y_i^\varphi}(P),\delta_{Y_i^\varphi}(P))$ over all bounded $\varphi_i$ for which this diagonal entry exists. There is no common bound on their supremum norms.

Regard $|P_{ab}|^2$ as a conductance and $(y_i^\varphi)_a$ as a potential. Must the net current out of each orbital vanish at a minimum? Moving a single orbital can change the current there without affecting \cref{eq:intro metric}. We prove that $g_P(\delta_{Y_i^\varphi}(P),\delta_{Y_i^\varphi}(P))$ exists and equals its infimum if and only if
\eql{\label{eq:intro minimality}
 \lim_{n\to\infty}\frac1{N|\Lambda_n|}
 \sum_{\substack{a=(x,\alpha)\\x\in\Lambda_n}}
 \left|\sum_b |P_{ab}|^2\br{(y_i^\varphi)_a-(y_i^\varphi)_b}\right|^2=0.
}
Thus the harmonic-coordinate equation need only hold in mean square. The correction $\varphi$ gives minimal geometry if \cref{eq:intro minimality} holds for each $i$ and the mixed tensor entries exist.

For this criterion (\cref{thm:minimal metric}) and the transport formula below we assume that $P_{ab}$ decays exponentially in $|x-y|$ and that $\sum_b|P_{ab}|^2=P_{aa}=\nu>0$ independently of $a$ (uniform pairing). We also assume that the uncorrected tensor and the current correlations at fixed times have ordinary thermodynamic limits, see \cref{ass:local UPC,ass:trace limits,ass:coherent limit}. We require neither covariance nor ergodicity.

\par\medskip
\noindent\begin{minipage}{\linewidth}
\textbf{From one electron to a pair.}\enspace
We start with a projection $P$ onto the flat band of a spin up Hamiltonian $H$. Time reversal gives the spin-down projection $\overline P$. Let $\chi_a$ denote the state of two electrons of opposite spin occupying orbital $a$, and put $\iota\delta_a=\chi_a$. The attraction is $-\mu\mathfrak Q$, where $\mu>0$ and $\mathfrak Q=\iota\iota^*$ projects onto the on-site  opposite-spin pairs. The map $A$ sends the amplitudes of a superposition of on-site pairs to the projected two-electron state.
\begin{center}
\begin{tikzpicture}[
    x=1cm,y=1cm,
    stage/.style={inner sep=1.6pt,outer sep=0pt},
    note/.style={font=\footnotesize,inner sep=0pt,text=black!78},
    flow/.style={->,>=stealth,semithick,draw=black!78,shorten >=2pt,shorten <=2pt}]
  \node[stage] (p)  at (0,0)    {$P$};
  \node[stage] (s)  at (2.45,0) {$\widetilde P=P\oplus\overline P$};
  \node[stage] (pp) at (5.75,0) {$\mathfrak P=\bigwedge^2\widetilde P$};
  \node[stage] (a)  at (8.35,0) {$A=\mathfrak P\iota$};
  \node[stage] (h)  at (12.85,0.68)  {$\mathfrak H_\flat=-\mu AA^*$};
  \node[stage] (f)  at (12.85,-0.68) {$H_\flat=-\mu A^*A$};
  \node[note] at (0,-0.45) {spin up};
  \node[note] at (2.45,-0.45) {both spins};
  \node[note] at (5.75,-0.45) {two electrons};
  \node[note] at (8.35,-0.45) {project each pair};
  \node[note] at (12.85,0.23) {projected two-electron states};
  \node[note] at (12.85,-1.13) {on-site pair amplitudes};
  \draw[flow] (p) -- (s);
  \draw[flow] (s) -- (pp);
  \draw[flow] (pp) -- (a);
  \draw[flow] (a.east) -- (10.02,0) |- (h.west);
  \draw[flow] (a.east) -- (10.02,0) |- (f.west);
\end{tikzpicture}
\end{center}
\end{minipage}\par\medskip
\noindent
Setting the flat-band energy to zero gives $\mathfrak H_\flat=-\mu\mathfrak P\mathfrak Q\mathfrak P$ on $\im\mathfrak P$. The reduction to pair amplitudes in \cref{sec:model} gives $\mathfrak H_\flat A=AH_\flat$. Thus we may evolve the amplitudes with $H_\flat$ and project afterwards~\cite{HerzogArbeitmanEtAl2022}. The overlap of two projected pairs gives
\eq{
 (H_\flat)_{ab}=-\mu\ip{\chi_a}{\mathfrak P\chi_b}
 =-\mu P_{ab}\overline{P_{ab}}=-\mu|P_{ab}|^2 .
}
The weights in the one-electron metric are, up to the factor $-\mu$, the hopping amplitudes of the pair.

\paragraph{The response to an electric impulse.}
For $H_\flat$ we take the normalized sum $\Omega_n$ of the $\delta_a$ over all orbitals in $\Lambda_n$. The current in direction $i$ is $J_i=\ii q_{\mathrm{pair}}[H_\flat,X_i]$, where $q_{\mathrm{pair}}=-2e$. With $\alpha_t(J_i)=e^{\ii tH_\flat}J_i e^{-\ii tH_\flat}$, the Kubo formula~\cite{Kubo1957} gives the response to a unit impulse in direction $j$,
\eq{
 \sigma^{H_\flat}_{ij}(t)=\ii q_{\mathrm{pair}}\lim_{n\to\infty}
 \ip{\Omega_n}{[\alpha_t(J_i),X_j]\Omega_n},\qquad t\geq0.
}
At $t=0$ the two commutators give
$\bigl(\ii q_{\mathrm{pair}}[J_i,X_j]\bigr)_{ab}=\mu q_{\mathrm{pair}}^2|P_{ab}|^2(x_i-y_i)(x_j-y_j)$.
Taking the expectation in $\Omega_n$ gives the sum in \cref{eq:intro metric} at $\varphi=0$, up to a prefactor and a boundary error which vanishes by locality. Thus
\eq{
 \sigma^{H_\flat}_{ij}(0^+)=\frac{2\mu q_{\mathrm{pair}}^2}{N}\,g_P(\delta_{X_i}(P),\delta_{X_j}(P)).
}

What remains of this response at later times? Applying the current to the constant function $\mathbf{1}$ gives
\eq{
 J_i\mathbf{1}=\ii q_{\mathrm{pair}} b_i,\qquad
 (b_i)_a=\mu\sum_b|P_{ab}|^2(x_i-y_i).
}
By uniform pairing, replacing $X_i$ by $Y_i^\varphi$ adds $(H_\flat+\mu\nu\Id)\varphi_i$ to $b_i$. This same operator enters the response. Indeed, putting $b_{i,n}=M_{b_i}\Omega_n$ and commuting $X_j$ through the time evolution, we find in \cref{thm:response} that
\eq{
 \sigma^{H_\flat}_{ij}(0^+)-\sigma^{H_\flat}_{ij}(t)
 =2q_{\mathrm{pair}}^2\lim_{n\to\infty}
 \ip{b_{i,n}}{\frac{\Id-\cos\!\br{t(H_\flat+\mu\nu\Id)}}{H_\flat+\mu\nu\Id}\,b_{j,n}} .
}
The quotient is defined by continuity at zero. By \cref{lem:energy bound} the cosine drops out upon time averaging. Regularizing the remaining inverse gives the corrections
$\varphi_{i,\epsilon}=-(H_\flat+\mu\nu\Id+\epsilon\Id)^{-1}b_i$.
Completing the square in finite boxes, we show that the metric tends to its infimum as $\epsilon\downarrow0$ and that
\eql{\label{eq:intro Drude}
 \calD^{H_\flat}_{ii}
 =\lim_{T\to\infty}\frac1T\int_0^T\sigma^{H_\flat}_{ii}(t)\,\dif t
 =\frac{2\mu q_{\mathrm{pair}}^2}{N}\inf_{\varphi_i}g_P(\delta_{Y_i^\varphi}(P),\delta_{Y_i^\varphi}(P)).
}
The response may keep oscillating~\cite{WatanabeLiuOshikawa2020}. Its initial value measures the original metric. Its Cesàro average measures the minimal metric. Polarizing with a common $\epsilon$ gives
\eq{
 \calD^{H_\flat}_{ij}=\frac{2\mu q_{\mathrm{pair}}^2}{N}
 \lim_{\epsilon\downarrow0}g_P(\delta_{Y_i^{\varphi_\epsilon}}(P),\delta_{Y_j^{\varphi_\epsilon}}(P)).
}

\paragraph{Back to the two electrons.}
For $\mathfrak H_\flat$ we take $A\Omega_n/\norm{A\Omega_n}$ and couple the field to the compressed center of mass. Since $A$ need not intertwine the positions, the longitudinal responses may differ at $t=0^+$. Their difference has zero Cesàro average, so the symmetric Drude tensors agree (\cref{thm:projected Drude}). We take the thermodynamic limit before the time average.

\subsection*{Consequences and relation to earlier work}
\paragraph{Periodicity and disorder.}
For periodic $P$ it suffices to repeat the same $N$ orbital positions in every cell (\cref{prop:periodic attainment}). The average in \cref{eq:intro minimality} then reduces to the mean of $N$ squares, so the currents must balance at each orbital. In \cref{sec:periodic minimality} we show that this gives precisely the condition of Huhtinen et al.~\cite{HuhtinenEtAl2022} that every row sum of the pair Hamiltonian be stationary at zero momentum. For a simple lowest pair eigenvalue $E(0)$ we recover $\calD^{H_\flat}_{ij}=q_{\mathrm{pair}}^2\partial_{q_i}\partial_{q_j}E(0)$ (\cref{cor:periodic mass}).

Without periodicity the infimum may be unattained even when strictly positive (\cref{sec:nonattainment}). For the use of the resolvent in \cref{eq:regularized corrector} compare~\cite{Kunnemann1983,KipnisVaradhan1986,Biskup2011}.

Can disorder change the Drude weight while leaving the entire uncorrected quantum geometric tensor fixed? In \cref{sec:disorder} we randomly mix the two orbitals at each site of a flattened Chern band~\cite{QiWuZhang2006}, keeping the attraction fixed. The rotations commute with position but need not preserve the space of on-site pairs. In one direction a site-dependent correction lowers the metric although no repeated choice of orbital positions does. The trace of the Drude tensor strictly decreases for every positive probability of mixing. For related studies of disorder see~\cite{SeiboldEtAl2012,LauEtAl2022,KolarEtAl2026,vanPoppelenEtAl2026} and, for disorder preserving flatness,~\cite{BilitewskiMoessner2018,KimKim2026}.

\paragraph{Topology.}
In two dimensions $\operatorname{Chern}(P)=4\pi\Im{Q_P(\delta_{X_1}(P),\delta_{X_2}(P))}$. Bounded coordinate changes leave this pairing invariant, see \cref{prop:qgt coordinate corrections} and~\cite{BellissardEtAl1994,BiancoResta2011,ElgartGrafSchenker2005}. Using the same $\epsilon$ for both coordinates we approach the infima in all directions simultaneously. The determinant bound~\cite{PeottaTorma2015,PeottaHuhtinenTorma2025} then gives
\eq{
 \det\calD^{H_\flat}\geq\left(\frac{\mu q_{\mathrm{pair}}^2}{2\pi N}\operatorname{Chern}(P)\right)^2.
}
Thus a nonzero Chern number of \emph{one} spin guarantees transport in every direction, even without a minimizer (\cref{thm:topological Drude bound}).

Saturation of the integrated trace bound implies minimality with respect to orbital positions~\cite{WangRacaSimon2026}. In \cref{app:geometry} we show that for a positive definite averaged metric saturation of the \emph{determinant} bound already suffices, even without periodicity. Pointwise equality need not survive averaging~\cite{Roy2014,MeraOzawa2021,OzawaMera2021}. For connections with vortexability and stiffness see~\cite{LedwithEtAl2023,WangBraunsteinWang2026}.

\paragraph{Why a single pair?}
Our motivation comes from the geometric contribution to the superfluid weight found by Peotta and T\"orm\"a~\cite{PeottaTorma2015}, see also~\cite{JulkuEtAl2016,LiangEtAl2017}. Allowing the orbital order parameters to respond to a phase twist leads to the minimal metric~\cite{HuhtinenEtAl2022,TamPeotta2024}. For the difference between the physical and minimal metrics in optical absorption see~\cite{VirtanenEtAl2026}. Varying the twist in space to bound the stiffness goes back to Leggett~\cite{Leggett1970}. Paramekanti, Trivedi and Randeria~\cite{ParamekantiEtAl1998} related this variational problem to an electrical network.

In the projected attractive Hubbard model with uniform pairing, the effective Hamiltonian for pair excitations above the exact ground states~\cite{TovmasyanEtAl2016,HerzogArbeitmanEtAl2022} is the one studied here. For stiffness bounds in models with quantum geometric nesting see~\cite{HanEtAl2024,GaoEtAl2026}. Under their respective hypotheses Wu, Li and Yao~\cite{WuEtAl2026} and Herzog-Arbeitman, Khalaf and Han~\cite{HerzogKhalafHan2026} relate the zero-temperature stiffness to the inverse pair mass. How to relate the Drude weight \emph{per pair} to the superfluid density at finite filling without periodicity remains open, cf.\ \cite{ScalapinoEtAl1992}.

\paragraph{The effect of projection.}
For a one-electron Hamiltonian with energies $0$ and $\Delta>0$ we also compute the Drude tensor before projection (\cref{prop:microscopic Drude,app:microscopic}). For $\nu=1/2$ it equals the projected tensor times $1-\mu/\sqrt{4\Delta^2+\mu^2}$, as in the periodic inverse mass of~\cite{EldenIskin2026}. For optical weight and projected position see~\cite{VermaEtAl2021,MaoChowdhury2023}.

\paragraph{Acknowledgements.}
JS was supported in part by NSF grant DMS-2510207 and by OpenAI's
ChatGPT for Academic Researchers program. ZD and JS previously studied
the quantum metric in the absence of translation invariance
in~\cite{Ducorsky2026}. JS is grateful to Gian Michele Graf and
Pok Man Tam for many useful discussions. We are particularly grateful to
GMG for sharing his unpublished notes on the minimal quantum metric
and for drawing our attention to the distinction between positivity
and K\"ahler compatibility under pullback and averaging.
	\bigskip

\section{The quantum geometric tensor}\label{sec:qgt}
How does the geometry of a one-particle projection enter the motion of a pair? We shall see in \cref{sec:model} that, up to the coupling constant, the amplitude for the pair to hop from $b$ to $a$ is $|P_{ab}|^2$. To compute the response in direction $i$ we shall have occasion to multiply this amplitude by the square of the distance traversed in that direction and sum over $b$. One recognizes in the result the $aa$ matrix element of $(\ii[X_i,P])^2$. In what sense is $\ii[X_i,P]$ a tangent vector and how are we to measure its length?

The quantum geometric tensor is usually defined in momentum space. We define it in real space, on pairs of tangent operators at a projection. This requires no translation invariance.

\subsection{Tangent vectors at a projection}
Let $P$ be an orthogonal projection on $\calH:=\ell^2(\ZZ^d)\otimes\CC^N$.
We write $\delta_a:=\delta_x\otimes e_\alpha$ for $a=(x,\alpha)\in\ZZ^d\times\{1,\ldots,N\}$ and use the position operators $X_i\delta_a=x_i\delta_a$.

Given a norm-differentiable curve $t\mapsto P(t)$ of orthogonal projections with $P(0)=P$, put $V=\dot P(0)$. Differentiating the two defining relations for a projection we find
\eq{
 V=V^*,\qquad PV+VP=V.
}
Thus $V$ is off-diagonal w.r.t.\ $P$. Conversely, any bounded $V$ satisfying these relations is such a derivative. Indeed, putting $A=\ii[P,V]$ we have
\eq{
 V=\ii[A,P]=\left.\frac{\dif}{\dif t}e^{\ii tA}Pe^{-\ii tA}\right|_{t=0}.
}
We write $\delta_A(P):=\ii[A,P]$. For a self-adjoint, possibly unbounded $A$, we use this notation provided $P$ preserves $\operatorname{Dom}(A)$ and the commutator on this domain has a bounded extension. The resulting operator $\delta_A(P)$ satisfies the same two relations. For the $X_i$ we shall verify also that $t\mapsto e^{\ii tX_i}Pe^{-\ii tX_i}$ is differentiable in norm.

To measure $V$ it suffices to consider the part $VP$ which maps $\im P$ into $\ker P$, since $V=VP+(VP)^*$. We would thus like to take the Hilbert--Schmidt norm of $VP$. There is, however, little reason for the sum of the squared norms of its columns to be finite on the whole lattice. Let us average over the sites.

For the spatial cutoffs, $\norm{X}$ denotes multiplication by $|x|_\infty:=\max_i|x_i|$ on $\ell^2(\ZZ^d)$. Thus, for $L\geq0$,
\eq{
 \Lambda_L:=\{-\lfloor L\rfloor,\ldots,\lfloor L\rfloor\}^d,
 \qquad
 C_L:=\chi_{[0,L]}(\norm{X})\otimes\Id_N,
 \qquad
 v_L:=|\Lambda_L|.
}
We shall use the same boxes throughout, in particular at integer $L=n$ when forming the pair states on $\Lambda_n$.

\begin{defn}[The trace per unit volume]
For $A\in\BLO{\calH}$ put
\eq{
 \tau_L(A):=\frac{\tr(AC_L)}{v_L},\qquad
 \tau(A):=\lim_{L\to\infty}\tau_L(A)
}
whenever the latter limit exists. We denote the domain of $\tau$ by $\calD(\tau)$.
\end{defn}
We have divided by the number of sites, counting all the orbitals in the numerator, so $\tau(\Id)=N$.
For $f\in\ell^\infty(\ZZ^d\times\{1,\ldots,N\})$ let $M_f$ denote the multiplication operator $(M_f\psi)_a=f_a\psi_a$. Then
\eq{
 \frac1N\tau(M_f)
 =\lim_{n\to\infty}\frac1{N|\Lambda_n|}
   \sum_{a\in\Lambda_n\times\{1,\ldots,N\}}f_a
} is the average of $f$ over sites and orbitals, whenever it exists.

Already for multiplication operators the limit may fail to exist. We shall specify as we go along which ordinary limits we require.

\begin{defn}[The quantum geometric tensor]
For real tangent operators $V,W$ at a projection $P$, define
\eql{\label{eq:qgt tangent tensor}
 Q_P(V,W):=\tau(PVW)
          =\tau\br{(VP)^*WP},
}
whenever the limit exists. For tangent directions generated by
self-adjoint operators $A,B$ satisfying the preceding domain and
commutator conditions, we have
\eql{\label{eq:qgt derivation tensor}
 Q_P(\delta_A(P),\delta_B(P))
 &=\tau\br{P\ii[A,P]\ii[B,P]}\\
 &=\tau\br{(P^\perp AP)^*P^\perp BP}.
}
Here $P^\perp AP$ denotes the bounded extension $P^\perp[A,P]$.
The identities hold already at the operator level, so that we need no cyclicity of $\tau$. In particular, the generators enter only through the tangent vectors they give at $P$.
We denote the real and imaginary parts, respectively, by
\eql{\label{eq:qgt metric and alternating form}
 g_P(V,W):=\Re{Q_P(V,W)},\qquad
 \omega_P(V,W):=\Im{Q_P(V,W)}.
}
\end{defn}

The advantage of the second expression in \cref{eq:qgt tangent tensor} is that already in a finite box we have
\eq{
 \tau_L(PVW)=\frac1{v_L}\HSip{VPC_L}{WPC_L}.
}
Thus $Q_P$ is Hermitian and satisfies Cauchy--Schwarz whenever the requisite limits exist. We call $g_P$ the quantum metric and $g_P(V,V)$ the squared length of $V$. Of course a nonzero vector may have length zero, as happens, e.g., for any finite-rank tangent vector. We return in \cref{app:geometry} to the question of what space carries this metric.

\subsection{The metric in real space}
Commuting with position multiplies a matrix element by the corresponding coordinate difference. To control the resulting kernels, as well as the boundary terms incurred in permuting operators under the trace, we assume locality in the following form.

\begin{assumption}[Locality]\label{ass:qgt locality}
The projection $P$ has uniformly exponentially decaying matrix elements: there are $c,m>0$ such that
\eql{\label{eq:qgt locality}
 |P_{ab}|\leq c e^{-m\norm{x-y}},
 \qquad a=(x,\alpha),\quad b=(y,\beta).
}
\end{assumption}
We shall continue to assume the existence of the requisite traces per unit volume. For cyclicity, however, locality suffices.

\begin{lem}[Boundary traces]\label{lem:qgt boundary}
Suppose bounded operators $C,D$ have uniformly exponentially decaying matrix elements. Then
\eql{\label{eq:qgt boundary trace}
 \lim_{n\to\infty}\tau_n([C,D])=0.
}
In particular, if either $\tau(CD)$ or $\tau(DC)$ exists, then both exist and are equal.
\end{lem}
\begin{proof}
Choose $m,c_C,c_D>0$ such that
$|C_{ab}|\leq c_Ce^{-m|x-y|_1}$ and
$|D_{ab}|\leq c_De^{-m|x-y|_1}$.
By absolute convergence we may interchange the two indices whenever both sites are in $\Lambda_n$. The corresponding terms cancel in pairs, leaving us with
\eq{
 \tr(C_n[C,D])
 =\sum_{\substack{a=(x,\alpha),\ x\in\Lambda_n\\
                   b=(y,\beta),\ y\notin\Lambda_n}}
   \br{C_{ab}D_{ba}-D_{ab}C_{ba}}.
}
For each displacement $z\in\ZZ^d$, at most
$|z|_1(2n+1)^{d-1}$ points $x\in\Lambda_n$ satisfy
$x+z\notin\Lambda_n$. Therefore
\eq{
 |\tr(C_n[C,D])|
 \leq 2N^2c_Cc_D(2n+1)^{d-1}
       \sum_{z\in\ZZ^d}|z|_1e^{-2m|z|_1}.
}
Dividing by $v_n=(2n+1)^d$ we get the claim, even though neither of the two products need have a trace per unit volume a priori.

We note for later use that products remain exponentially localized, possibly with a smaller exponent. Indeed for $0<m'<m$,
\eq{
 \sum_{z\in\ZZ^d}e^{-m|x-z|_1-m|z-y|_1}
 \leq e^{-m'|x-y|_1}
       \sum_{z\in\ZZ^d}e^{-(m-m')|x-z|_1},
}
and the last sum is independent of $x$ and finite.
\end{proof}

We give the real part of the tensor in terms of matrix elements, since it is in this form that it will reappear in the two-particle problem.

\begin{prop}[The metric in real space]\label{prop:qgt real space}
Under \cref{ass:qgt locality}, the position operators $X_i$ satisfy the domain and commutator conditions in the definition of $Q_P$. Whenever $Q_P(\delta_{X_i}(P),\delta_{X_j}(P))$ exists, we have
\eql{\label{eq:qgt real space}
 2g_P(\delta_{X_i}(P),\delta_{X_j}(P))
 &=\tau\br{\delta_{X_i}(P) \delta_{X_j}(P)}\\
 &=\lim_{n\to\infty}\frac1{|\Lambda_n|}
   \sum_{\substack{a=(x,\alpha)\\x\in\Lambda_n}}
   \sum_{b=(y,\beta)}
   (x_i-y_i)(x_j-y_j)|P_{ab}|^2.
}
\end{prop}
\begin{proof}
On finitely supported vectors,
\eq{
 \br{\delta_{X_i}(P)}_{ab}=\ii(x_i-y_i)P_{ab}.
}
The factor multiplying the matrix element of the projection can be absorbed by decreasing the exponent in \eqref{eq:qgt locality}. Hence the absolute row and column sums are uniformly bounded and Schur's test applies. By the same decay, $P$ maps finitely supported vectors into $\operatorname{Dom}(X_i)$, so that
\eq{
 X_iPf=PX_if+[X_i,P]f
}
holds on this core. Approximating in the graph norm of $X_i$ and using closedness of $X_i$ we see that $P$ preserves $\operatorname{Dom}(X_i)$ and obtain the required bounded extension.

It remains to see how the factor of two comes about. Since $P^2=P$, we have
\eq{
 P\delta_{X_i}(P)=\delta_{X_i}(P) P^\perp,\qquad P^\perp \delta_{X_i}(P)=\delta_{X_i}(P) P.
}
To compare the two diagonal blocks of the product we interchange the factors in one of them, keeping track of the resulting commutator,
\eq{
 \delta_{X_i}(P) \delta_{X_j}(P)=P\delta_{X_i}(P) \delta_{X_j}(P)+P\delta_{X_j}(P) \delta_{X_i}(P)+[\delta_{X_i}(P),P\delta_{X_j}(P)].
}
Both entries of the commutator are exponentially localized. Applying $\tau_n$ and using \cref{lem:qgt boundary} we therefore find, by Hermiticity,
\eq{
 \lim_{n\to\infty}\tau_n(\delta_{X_i}(P) \delta_{X_j}(P))
 &=Q_P(\delta_{X_i}(P),\delta_{X_j}(P))
  +Q_P(\delta_{X_j}(P),\delta_{X_i}(P))\\
 &=2g_P(\delta_{X_i}(P),\delta_{X_j}(P)).
}
On the other hand, multiplying out the kernels we have
\eq{
 (\delta_{X_i}(P) \delta_{X_j}(P))_{aa}
 =\sum_{b=(y,\beta)}(x_i-y_i)(x_j-y_j)|P_{ab}|^2,
}
with absolute convergence. Summing these diagonal entries proves \eqref{eq:qgt real space}.
\end{proof}

\subsection{The Chern pairing and a lower bound on the metric}
Suppose now that $d=2$. Can the two commutators with position both be small in the above sense? To see an obstruction to this, let us look at the imaginary part of the same tensor.

\begin{prop}\label{prop:qgt chern}
    In $d=2$ one has the two self-adjoint position operators $X_1,X_2$. The imaginary part of $Q_P(\delta_{X_1}(P),\delta_{X_2}(P))$ determines the (non-commutative) Chern number and Hall conductivity associated with $P$. 
    
    More precisely, let $P$ be an orthogonal projection on $\ell^2(\ZZ^2)\otimes\CC^N$ satisfying \cref{ass:qgt locality} and suppose the indicated traces per unit volume exist. Then
    \eql{
    2\pi \sigma_{\rm Hall}(P)=\operatorname{Chern}(P) := 2\pi \ii \tau\br{P \left[\left[X_1,P\right],\left[X_2,P\right]\right]}\in\ZZ\,.
    } Here $\sigma_{\rm Hall}$ denotes the Hall conductivity divided by the square of the one-particle charge, with $\hbar=1$. Then the connection between $\operatorname{Chern}$ and the quantum geometric tensor is
    \eql{
    \operatorname{Chern}(P) = 4\pi \Im{Q_P\br{\delta_{X_1}(P),\delta_{X_2}(P)}}\,.
    }
\end{prop}
\begin{proof}
    For the relation with the Hall conductivity see \cite{BellissardEtAl1994}. For integrality in the absence of translation covariance we apply Proposition~3 and Remark~3 in the Appendix of \cite{ElgartGrafSchenker2005} to $\Id-2P$ at Fermi energy zero. Indeed, the Fermi projection is then $P$ and the locality estimates follow from \cref{ass:qgt locality}. For $N$ orbitals one simply takes the trace over $\CC^N$ of the products of kernels in the index formula. Our convention for the Hall conductivity differs from theirs by a sign.

    To check the factor relating the Chern number to $Q_P$, recall that by Hermiticity
    \eq{
     Q_P(\delta_{X_2}(P),\delta_{X_1}(P))
     =\overline{Q_P(\delta_{X_1}(P),\delta_{X_2}(P))}.
    }
    Hence, using $[X_i,P]=-\ii \delta_{X_i}(P)$ and linearity of $\tau$ on its domain,
    \eq{
     \tau\br{P[[X_1,P],[X_2,P]]}
     &=-\tau\br{P\delta_{X_1}(P) \delta_{X_2}(P)}
       +\tau\br{P\delta_{X_2}(P) \delta_{X_1}(P)}\\
     &=-Q_P(\delta_{X_1}(P),\delta_{X_2}(P))
       +Q_P(\delta_{X_2}(P),\delta_{X_1}(P))\\
     &=-2\ii\Im{Q_P(\delta_{X_1}(P),\delta_{X_2}(P))}.
    }
    Multiplication by $2\pi\ii$ proves the formula.
\end{proof}

Positivity of the tensor now limits how small the metric can be for a given Chern number. The inequality itself holds for any two directions.

\begin{prop}[Lower bound]\label{prop:qgt lower bound} 
    For two tangent operators $V,W$ at $P$ for which the tensor entries exist, define the Gram matrix
\eql{
 G_P(V,W):=
 \begin{bmatrix}
  g_P(V,V)
  & g_P(V,W) \\
  g_P(W,V)
  & g_P(W,W)
 \end{bmatrix}.
} Then
\eql{
 \det\br{G_P(V,W)}
 \geq \br{\Im{Q_P(V,W)}}^2\,.
}
\end{prop}
\begin{proof}
    The diagonal entries of $Q_P$ are real and the off-diagonal ones complex conjugates. Hence by Cauchy--Schwarz,
    \eq{
     \det\br{G_P(V,W)}
     &=Q_P(V,V)Q_P(W,W)
       -\br{g_P(V,W)}^2\\
     &\geq\left|Q_P(V,W)\right|^2
       -\br{g_P(V,W)}^2\\
     &=\br{\Im{Q_P(V,W)}}^2.
    }
    This applies in particular to $V=\delta_A(P)$ and $W=\delta_B(P)$ for possibly unbounded generators $A,B$ satisfying the preceding domain and commutator conditions.
\end{proof}

\begin{cor}[Topological lower bounds]\label{cor:qgt chern bounds}
In $d=2$, under the hypotheses of \cref{prop:qgt chern}, suppose all entries of $G_P(\delta_{X_1}(P),\delta_{X_2}(P))$ exist. Then
\eql{\label{eq:qgt chern bounds}
 \det\br{G_P(\delta_{X_1}(P),\delta_{X_2}(P))}
 &\geq\frac{\operatorname{Chern}(P)^2}{16\pi^2},\\
 \tr\br{G_P(\delta_{X_1}(P),\delta_{X_2}(P))}
 &\geq\frac{|\operatorname{Chern}(P)|}{2\pi}.
}
If $\operatorname{Chern}(P)\ne0$, this integrated $2\times2$ matrix is positive definite.
\end{cor}
\begin{proof}
Substituting
$\Im{Q_P(\delta_{X_1}(P),\delta_{X_2}(P))}
=\operatorname{Chern}(P)/(4\pi)$
into \cref{prop:qgt lower bound} gives the determinant estimate.
To pass from the determinant to the trace, note that for $v\in\RR^2$ the quadratic form of the Gram matrix is
$g_P(v_1\delta_{X_1}(P)+v_2\delta_{X_2}(P),v_1\delta_{X_1}(P)+v_2\delta_{X_2}(P))\geq0$.
Thus the two eigenvalues $\lambda_1,\lambda_2$ of the matrix are nonnegative and
\eq{
 \tr\br{G_P(\delta_{X_1}(P),\delta_{X_2}(P))}
 =\lambda_1+\lambda_2
 \geq2\sqrt{\lambda_1\lambda_2}
 =2\sqrt{\det\br{G_P(\delta_{X_1}(P),\delta_{X_2}(P))}},
}
which gives the second bound. If the determinant is strictly positive, both eigenvalues must be strictly positive as well.
\end{proof}

\subsection{Varying the tangent vectors}
In using $X_i$ we have assigned the coordinate $x_i$ to each of the orbitals at $x$. How much of the preceding calculation depends on this assignment? Let us add to $x_i$ a bounded real function of $x$ and $\alpha$. One could, for instance, make the same correction for all the orbitals at a given site and a different one at the next site. We shall see that of the two quantities compared in \cref{eq:qgt chern bounds} only the metric can change.

For the application to pairs it will be convenient to give also the normalization in which we average over the orbitals as well as over the sites.

\begin{prop}[Bounded coordinate corrections]\label{prop:qgt coordinate corrections}
Suppose \cref{ass:qgt locality} holds. For real functions
$\varphi_i\in\ell^\infty(\ZZ^d\times\{1,\ldots,N\})$, set
\eql{\label{eq:qgt corrected coordinates}
 Y_i^\varphi:=X_i+M_{\varphi_i},
 \qquad
 (y_i^\varphi)_a:=x_i+(\varphi_i)_a,
 \qquad a=(x,\alpha).
}
The operator $Y_i^\varphi$ is multiplication by $y_i^\varphi$ on $\operatorname{Dom}(X_i)$ and satisfies the domain and commutator conditions defining $Q_P$. Whenever the relevant QGT limits exist,
\eql{\label{eq:qgt corrected real space}
 2g_P(\delta_{Y_i^\varphi}(P),\delta_{Y_j^\varphi}(P))
 &=\tau\br{\delta_{Y_i^\varphi}(P) \delta_{Y_j^\varphi}(P)}\\
 &=\lim_{n\to\infty}\frac1{|\Lambda_n|}
   \sum_{\substack{a=(x,\alpha)\\x\in\Lambda_n}}
   \sum_b
   \br{(y_i^\varphi)_a-(y_i^\varphi)_b}
   \br{(y_j^\varphi)_a-(y_j^\varphi)_b}|P_{ab}|^2.
}
Accordingly,
\eql{\label{eq:qgt corrected normalization}
 G(Y_i^\varphi,Y_j^\varphi)
 &:=\frac1N\tau\br{\delta_{Y_i^\varphi}(P) \delta_{Y_j^\varphi}(P)}\\
 &=\frac{2}{N}\,g_P(\delta_{Y_i^\varphi}(P),\delta_{Y_j^\varphi}(P)).
}
In $d=2$, suppose the original Chern-pairing limit exists. Then the corrected pairing also exists and
\eql{\label{eq:qgt chern invariance}
 2\pi\ii\tau\br{P[[Y_1^\varphi,P],[Y_2^\varphi,P]]}
 =2\pi\ii\tau\br{P[[X_1,P],[X_2,P]]}
 =\operatorname{Chern}(P).
}
If the corrected QGT entry exists, this identity becomes
\eql{\label{eq:qgt corrected chern}
 4\pi\Im{Q_P(\delta_{Y_1^\varphi}(P),\delta_{Y_2^\varphi}(P))}
 =\operatorname{Chern}(P).
}
Consequently, the bounds in \eqref{eq:qgt chern bounds} hold with $X_i$ replaced by $Y_i^\varphi$ whenever all corrected metric entries exist.
\end{prop}
\begin{proof}
For the real part we repeat the proof of \cref{prop:qgt real space}, using for $y_i^\varphi$ the estimate
\eq{
 \left|(y_i^\varphi)_a-(y_i^\varphi)_b\right|
 \leq |x-y|_1+2\norm{\varphi_i}_\infty.
}
Hence $\delta_{Y_i^\varphi}(P)$ is again exponentially localized and, since $\operatorname{Dom}(Y_i^\varphi)=\operatorname{Dom}(X_i)$, boundedness and domain preservation follow as before. The calculation with the boundary commutator gives \eqref{eq:qgt corrected real space} and, upon dividing by $N$, \eqref{eq:qgt corrected normalization}.

We can now settle the question of norm differentiability. The unitary conjugate has kernel
\eq{
 \br{e^{\ii tY_i^\varphi}Pe^{-\ii tY_i^\varphi}}_{ab}
 =e^{\ii t\br{(y_i^\varphi)_a-(y_i^\varphi)_b}}P_{ab}.
}
For each order of differentiation in $t$ the kernel is bounded by a fixed power of $1+|x-y|_1$ times an exponentially decaying function. Schur's test applied to the Taylor remainder thus gives smoothness in operator norm, with first derivative $\delta_{Y_i^\varphi}(P)$ at zero.

For the Chern pairing we change one coordinate at a time. Thus, let $F$ be bounded and diagonal, $B$ either $X_j$ or $Y_j^\varphi$, and set $S:=[B,P]$. The relations
\eq{
 PSP=0,\qquad SP+PS=S
}
follow from $P^2=P$. Using them to separate off two commutators we find
\eq{
 P[[F,P],[B,P]]
 =-FS-[P,FSP]-[PS,FP].
}
Both commutators on the right are between bounded exponentially localized operators. The remaining term is even simpler since $F$ and $B$ are diagonal, whence
\eq{
 (FS)_{aa}=F_{aa}[B,P]_{aa}=0.
}
It follows from \cref{lem:qgt boundary} that
\eq{
 \lim_{n\to\infty}\tau_n\br{P[[F,P],[B,P]]}=0.
}
Only the mixed commutator was needed here, so we can dispense with the separate limits of the mixed entries of the tensor.

Now put $F_i:=M_{\varphi_i}$. Bilinearity of the commutator gives
\eq{
 &P[[Y_1^\varphi,P],[Y_2^\varphi,P]]
  -P[[X_1,P],[X_2,P]]\\
 &\qquad
  =P[[F_1,P],[Y_2^\varphi,P]]
   -P[[F_2,P],[X_1,P]].
}
The trace per unit volume of either term on the right vanishes by what we have just seen. This proves \eqref{eq:qgt chern invariance}. When the corresponding entry of the tensor exists we recover \eqref{eq:qgt corrected chern} as in \cref{prop:qgt chern}, and the bounds follow from \cref{prop:qgt lower bound} as in the proof of \cref{cor:qgt chern bounds}.
\end{proof}

How does a coordinate correction change the tangent operator at $P$? By linearity,
\eql{\label{eq:qgt affine tangent directions}
 \delta_{Y_i^\varphi}(P)=\delta_{X_i}(P)+\delta_{M_{\varphi_i}}(P).
}
As the corrections range over the bounded real functions, each of the tangent vectors associated with the $X_i$ varies in an affine family. Whenever the entries exist put
\eql{\label{eq:qgt corrected tensors}
 Q^\varphi_{ij}&:=Q_P(\delta_{Y_i^\varphi}(P),\delta_{Y_j^\varphi}(P)),\\
 g^\varphi_{ij}&:=g_P(\delta_{Y_i^\varphi}(P),\delta_{Y_j^\varphi}(P)),\notag\\
 \omega^\varphi_{ij}&:=\omega_P(\delta_{Y_i^\varphi}(P),\delta_{Y_j^\varphi}(P)).
}

In two dimensions we may thus vary the two tangent vectors independently of one another and yet, by \cref{eq:qgt corrected chern}, $\omega^\varphi_{12}=\operatorname{Chern}(P)/(4\pi)$ whenever the requisite limits exist. Can we choose the two vectors so as to saturate the determinant bound in \cref{eq:qgt chern bounds}?

\begin{defn}[Ideal geometry in two dimensions]\label{defn:qgt ideal spatial}
In the setting of \cref{prop:qgt coordinate corrections} let $d=2$ and suppose that the Chern pairing and all entries of $Q^\varphi$ exist. For $g^\varphi>0$ we call the geometry \emph{ideal} if
\eq{
 \det g^\varphi=\frac{\operatorname{Chern}(P)^2}{16\pi^2}.
}
\end{defn}

We explain in \cref{app:ideal} what is special about the plane spanned by the two vectors in this case. For the moment let us point out a somewhat surprising consequence of equality. Though it is the area of the parallelogram which we have minimized, it turns out that neither of its sides can be shortened by a bounded coordinate correction for which the corresponding squared length exists, cf.\ \cref{prop:qgt ideal implies minimal}.

Quite independently of whether we can saturate the bound, we may thus ask how short we can make each of the tangent vectors. This question makes sense in any dimension. In fact, up to a prefactor, the infimum of $g^\varphi_{ii}$ over the corrections admitted in \cref{sec:admissible corrections} will turn out to be just the $ii$ entry of the Drude tensor, cf.\ \cref{thm:minimal metric}.

\begin{defn}[Minimal geometry]\label{defn:qgt minimal geometry}
At $P$ consider the tangent vectors $\delta_{X_i}(P)$ and let a class of bounded real
coordinate corrections be given. We require of an admissible correction
that the geometric limits in question exist, and specify any further
requirements according to the variational problem at hand.
A correction $\varphi_i$ is \emph{minimal in direction $i$} when
\eql{\label{eq:qgt geometric minimum}
 g_P(\delta_{Y_i^\varphi}(P),\delta_{Y_i^\varphi}(P))
 =\inf_{\psi_i} g_P(\delta_{Y_i^\psi}(P),\delta_{Y_i^\psi}(P)),
}
where $\psi_i\in\ell^\infty(\ZZ^d\times\{1,\ldots,N\};\RR)$
ranges over the admissible corrections in direction $i$. A tuple $\varphi$ defines
\emph{minimal geometry} when it is minimal in each direction and its
mixed geometric limits exist. Multiplication by $2/N$ gives the
equivalent definition using $G$.
\end{defn}

%This is a variational definition using only the tangent tensor and
%the specified affine families of tangent directions. 
%It does not assume that a bounded minimizer exists. An infimum approached by
%bounded corrections is distinct from an attained minimal geometry.

To compute the response of the pair we shall assume the existence of certain current correlations for the $X_i$, cf.\ \cref{sec:geometry response}. Once these are given, we may vary each tangent vector over all bounded corrections for which its squared length exists. Even when we can make the squared length arbitrarily small, we may be unable to make it vanish by any bounded correction, as in \cref{sec:nonattainment}. If we do have a minimizer, how can we recognize it? Whenever we can vary the correction along a line the answer is particularly simple.

\begin{prop}[Orthogonality characterization of minimal geometry]
\label{prop:qgt minimal orthogonality}
Suppose the admissible corrections form a real affine family, with
admitted variations given by its associated real linear space, and
all mixed pairings used below exist. A correction is minimal in
direction $i$ precisely when
\eql{\label{eq:qgt geometric orthogonality}
 g_P\br{\delta_{Y_i^\varphi}(P),\delta_{M_\psi}(P)}=0
 \qquad\text{for every admitted variation }\psi.
}
Thus a minimal direction is $g_P$-orthogonal to every permitted
correction direction. For a simultaneously minimal tuple,
\eql{\label{eq:qgt minimal matrix increment}
 g^{\varphi+\psi}_{ij}
 =g^\varphi_{ij}
  +g_P\br{\delta_{M_{\psi_i}}(P),\delta_{M_{\psi_j}}(P)}.
}
In particular, on such a common admissible family, its metric matrix
is least in the positive-semidefinite order.
\end{prop}
\begin{proof}
Writing $W=\delta_{M_\psi}(P)$ we have
\eq{
 g_P(\delta_{Y_i^\varphi}(P)+sW,\delta_{Y_i^\varphi}(P)+sW)
 &=g_P(\delta_{Y_i^\varphi}(P),\delta_{Y_i^\varphi}(P))\\
 &\quad+2s g_P(\delta_{Y_i^\varphi}(P),W)+s^2g_P(W,W).
}
Since the coefficient of the quadratic term is nonnegative, the minimum along this line occurs at $s=0$ iff the linear term vanishes. Varying $\psi$ gives the first assertion. If this holds for every $i$, both cross terms drop out also in the expansion of a mixed entry, giving \cref{eq:qgt minimal matrix increment}. The matrix added on the right is a Gram matrix, hence positive semidefinite.
\end{proof}

Let us see what this orthogonality amounts to if $P$ commutes with translations. In this case it is natural to try corrections which assign to the orbital $\alpha$ the same coordinate relative to $x$ in every cell, i.e., $\varphi_i(x,\alpha)=u_\alpha$. Could one do better by varying $u$ from cell to cell?

\begin{prop}\label{prop:periodic attainment}
Suppose that $P$ is translation invariant and satisfies \cref{ass:qgt locality}. Put $w_{\alpha\beta}(z):=|P_{z\alpha,0\beta}|^2$. Then
\eql{\label{eq:cell quadratic}
 \inf_{\varphi_i}G(Y_i^\varphi,Y_i^\varphi)
 =\min_{u\in\RR^N}\frac1N\sum_{\alpha,\beta}\sum_{z\in\ZZ^d}
 w_{\alpha\beta}(z)(z_i+u_\alpha-u_\beta)^2,
}
where the infimum is over all bounded real corrections for which the limit on the left exists. A vector $u$ realizes the minimum iff
\eql{\label{eq:cell equations}
 \sum_{\beta,z}w_{\alpha\beta}(z)(z_i+u_\alpha-u_\beta)=0
 \qquad(\alpha=1,\ldots,N).
}
\end{prop}
\begin{proof}
For $\varphi_i(x,\alpha)=u_\alpha$ the sum over $x$ in \cref{eq:qgt corrected real space} cancels the volume in the denominator and we get precisely the expression on the right of \cref{eq:cell quadratic}. Being a nonnegative quadratic polynomial in finitely many variables, it attains its minimum. Differentiating w.r.t.\ $u_\alpha$ and using $w_{\alpha\beta}(z)=w_{\beta\alpha}(-z)$ gives \cref{eq:cell equations}.

Conversely, let $\varphi_i$ be any bounded real correction. We claim that even the lower limit of the box averages defining $G$ is bounded below by the minimum in \cref{eq:cell quadratic}. Along a sequence realizing this lower limit pass to a subsequence such that
\eq{
 \frac1{|\Lambda_n|}\sum_{x\in\Lambda_n}\varphi_i(x,\alpha)
 \longrightarrow u_\alpha\qquad(\alpha=1,\ldots,N).
}
For any fixed $z$ we get the same limit upon replacing $x$ by $x-z$, since the relative volume of the symmetric difference of the two boxes tends to zero. Thus by Jensen's inequality,
\eq{
 \liminf_n\frac1{|\Lambda_n|}\sum_{x\in\Lambda_n}
 \br{z_i+\varphi_i(x,\alpha)-\varphi_i(x-z,\beta)}^2
 \geq (z_i+u_\alpha-u_\beta)^2
}
along this subsequence. Multiplying by $w_{\alpha\beta}(z)/N$ and summing we obtain the claim by Fatou's lemma.
\end{proof}

What if $P$ does not commute with translations? Can we then
actually gain something by allowing the correction to depend
on $x$? We shall see in \cref{sec:orbital disorder} an example
in which the infimum over all bounded corrections is strictly
smaller than the minimum over corrections depending on the
orbital alone.

In \cref{sec:periodic minimality} we express the cell equations~\eqref{eq:cell equations} in terms of the pair Hamiltonian in momentum space. Let us first explain why the weights $|P_{ab}|^2$ in \cref{eq:qgt corrected real space} determine the motion of a pair.

\section{Pair transport in a flat band}\label{sec:pair transport}
How can a pair of electrons move if each is confined to a flat band? Consider two on-site pairs centered at different sites. They are of course orthogonal, but upon projecting both electrons onto the flat bands this need no longer be the case. We shall see that the resulting overlaps give precisely the hopping amplitudes of the pair, up to the strength and sign of the interaction.

\subsection{The pair Hamiltonian}\label{sec:model}
Let us first reinstate the spin. We would like to allow the flat band of a spin-up electron to have a nonzero Chern number in two dimensions and yet have a time-reversal invariant system. To this end we take the spin-down Hamiltonian to be the time reverse of the spin-up Hamiltonian. Starting with the one-particle space $\calH$ of \cref{sec:qgt} we thus have, successively,
\eql{\label{eq:spaces}
 \calH
 &=\ell^2(\ZZ^d)\otimes\CC^N_{\mathrm{internal}},\notag\\
 \widetilde{\calH}
 &=\calH\otimes\CC^2_{\mathrm{spin}},\notag\\
 \calH_2&=\bigwedge^2\widetilde{\calH}.
}
We use capital Latin letters for operators on $\calH$ and a tilde for their spinful counterparts on $\widetilde{\calH}$. For operators on $\calH_2$ and their compressions we use Fraktur letters. We denote the identity operator on any of these spaces by $\Id$, reserving $\mathbf{1}\in\ell^\infty(\ZZ^d\times\{1,\ldots,N\})$ for the constant function $\mathbf{1}_a=1$. Our inner products are conjugate-linear in the first entry and linear in the second.

Here $\CC^N_{\mathrm{internal}}$ accounts for the orbitals at a site and $\CC^2_{\mathrm{spin}}$ for the spin. Let $(\delta_x)_{x\in\ZZ^d}$, $(e_\alpha)_{\alpha=1}^N$ and $(s_\uparrow,s_\downarrow)$ be the canonical orthonormal bases of $\ell^2(\ZZ^d)$, $\CC^N_{\mathrm{internal}}$ and $\CC^2_{\mathrm{spin}}$, respectively. With $a=(x,\alpha)$ and $\delta_a:=\delta_x\otimes e_\alpha$ as before, the canonical basis of $\widetilde{\calH}$ is $(\delta_a\otimes s_\sigma)_{a,\sigma}$ with $\sigma\in\{\uparrow,\downarrow\}$. We abbreviate $\sum_a=\sum_{x\in\ZZ^d}\sum_{\alpha=1}^N$ and normalize exterior products so that $u\wedge v$ has norm one for $u,v$ orthonormal.

For the factorization of the interaction we shall use the following convention for a bounded operator $Y$ between Hilbert spaces,
\eq{
 |Y|=(Y^*Y)^{1/2},\qquad |Y|^2=Y^*Y,\qquad |Y^*|^2=YY^*.
}

Let $H_0$ be the Hamiltonian of a spin-up electron on $\calH$.
\begin{defn}[Flat-band] $H_0$ is said to have a flat band iff it has an eigenvalue of infinite multiplicity.   
\end{defn}

We assume $H_0$ has a flat band at zero energy.

Thus, with $P=\chi_{\Set{0}}(H_0)$ the corresponding spectral projection, we have $H_0P=0$. We write $P_{ab}=\ip{\delta_a}{P\delta_b}$. We would like a spin-down electron to see the time reverse of this Hamiltonian. To this end let $C_{\mathrm{conj}}$ denote complex conjugation in the basis $(\delta_a)_a$ and put
\eql{\label{eq:orbital conjugation}
 \overline H_0=C_{\mathrm{conj}}H_0C_{\mathrm{conj}},
 \qquad \overline P=C_{\mathrm{conj}}PC_{\mathrm{conj}}\,.
}
Throughout, the bar refers to conjugation in this basis. In the ordered basis $(s_\uparrow,s_\downarrow)$ we identify $\widetilde{\calH}$ with $\calH\oplus\calH$, the column $\binom{f_\uparrow}{f_\downarrow}$ standing for $f_\uparrow\otimes s_\uparrow+f_\downarrow\otimes s_\downarrow$. The spin-conserving Hamiltonian and the projection onto the flat band are then
\eql{\label{eq:free pair}
 \widetilde H_0
 &=\begin{pmatrix}H_0&0\\0&\overline H_0\end{pmatrix},
 \qquad
 \widetilde P
 =\begin{pmatrix}P&0\\0&\overline P\end{pmatrix}\,.
}
To check time-reversal invariance explicitly, recall that for spin $1/2$ time reversal is implemented by the antiunitary
\eql{\label{eq:spinful time reversal}
 \widetilde T
 &=\begin{pmatrix}0&-C_{\mathrm{conj}}\\C_{\mathrm{conj}}&0\end{pmatrix},
 \qquad
 \widetilde T\binom{f_\uparrow}{f_\downarrow}
 =\binom{-C_{\mathrm{conj}}f_\downarrow}{C_{\mathrm{conj}}f_\uparrow}.
}
The blocks $C_{\mathrm{conj}}$ are antilinear and satisfy $C_{\mathrm{conj}}^2=\Id$, so
\eq{
 \widetilde T^2
 =\begin{pmatrix}-C_{\mathrm{conj}}^2&0\\0&-C_{\mathrm{conj}}^2\end{pmatrix}
 =-\Id_{\widetilde{\calH}}.
}
Moreover, $C_{\mathrm{conj}}\overline H_0=H_0C_{\mathrm{conj}}$ and $C_{\mathrm{conj}}H_0=\overline H_0C_{\mathrm{conj}}$, hence
\eq{
 \widetilde T\widetilde H_0
 &=\begin{pmatrix}0&-C_{\mathrm{conj}}\overline H_0\\C_{\mathrm{conj}}H_0&0\end{pmatrix}\\
 &=\begin{pmatrix}0&-H_0C_{\mathrm{conj}}\\\overline H_0C_{\mathrm{conj}}&0\end{pmatrix}
 =\widetilde H_0\widetilde T.
}
For unbounded $H_0$ these identities hold on the respective domains, with $\widetilde T$ preserving $\operatorname{Dom}(\widetilde H_0)=\operatorname{Dom}(H_0)\oplus C_{\mathrm{conj}}\operatorname{Dom}(H_0)$. Likewise $\widetilde T\widetilde P=\widetilde P\widetilde T$. Thus the one-electron problem is time-reversal invariant. Both spins carry charge $-e$.

On $\calH_2$ the free Hamiltonian of the two electrons and the projection onto the subspace in which both are in their respective flat bands are given by
\eql{
\mathfrak{H}_0&=d\Gamma_2(\widetilde H_0),\qquad
 \mathfrak{P} =\bigwedge^2\widetilde P.
}
Here
\eq{
 d\Gamma_2(\widetilde A)(u\wedge v)
 &=(\widetilde A u)\wedge v+u\wedge(\widetilde A v),\\
 \mathfrak{P}(u\wedge v)&=(\widetilde P u)\wedge(\widetilde P v).
}
The second equality holds for all $u,v\in\widetilde{\calH}$. Since $H_0P=0$ and $\overline H_0\overline P=0$, we have $\mathfrak{H}_0\mathfrak{P} =0$.

We now let the electrons attract one another when they occupy the same orbital at the same site. The corresponding pair and the projection onto all such pairs are given by
\eql{\label{eq:onsite pair}
 \chi_a&=(\delta_a\otimes s_\uparrow)\wedge(\delta_a\otimes s_\downarrow)\in\calH_2,\notag\\
 \mathfrak{Q} &=\sum_a\chi_a\otimes\chi_a^\ast
}
where orthonormality of the $\chi_a$ makes $\mathfrak{Q}$ an orthogonal projection on $\calH_2$. With $\mu>0$ the strength of the attraction, the two-body Hamiltonian is
\eql{\label{eq:two-body-hamiltonian}
 \mathfrak{H}=\mathfrak{H}_0-\mu\mathfrak{Q}\,.
}
Since $\mathfrak{H}_0\mathfrak{P}=0$, upon compression to the flat bands we are left with the interaction alone,
\eql{\label{eq:effective-two-body-Hamiltonian}
 \mathfrak{H}_\flat =\mathfrak{P}  \mathfrak{H}\mathfrak{P} \big|_{\operatorname{im}(\mathfrak{P}) }
 =-\mu\mathfrak{P}  \mathfrak{Q} \mathfrak{P} \big|_{\operatorname{im}(\mathfrak{P}) }\,.
}

\begin{rem}[Projection onto the flat bands]\label{rem:microscopic}
How well can we hope to describe the motion of the two electrons by replacing $\mathfrak{H}$ by $\mathfrak{H}_\flat$? Suppose, for instance, that $H_0\ge\Delta P^\perp$, where $P^\perp=\Id-P$ and $\Delta>0$. Then $\mathfrak{H}_0\ge\Delta\mathfrak{P}^\perp$, with $\mathfrak{P}^\perp=\Id-\mathfrak{P}$. At energy $z<0$ and for $\mu<\Delta$, eliminating the component of the wave function in $\im\mathfrak{P}^\perp$ gives a correction to $\mathfrak{H}_\flat$ of norm at most $\mu^2/(\Delta-\mu-z)$. Indeed, the two off-diagonal blocks of the interaction each have norm at most $\mu$, and the complementary block of $\mathfrak{H}-z$ is bounded below by $\Delta-\mu-z$.

For transport there are two further difficulties. If the ground state of the projected problem is degenerate, even a small correction may decide which state we should use in computing the response. Moreover, to extract the Drude coefficient we shall have to average the response over arbitrarily long times. How to justify the projection in this generality remains open. In \cref{sec:microscopic} we shall compare the two Drude tensors exactly in the special case $H_0=\Delta P^\perp$.
\end{rem}

What would we gain by interchanging the two projections, i.e., by considering $\mathfrak{Q}\mathfrak{P}\mathfrak{Q}$ on $\im\mathfrak{Q}$? One amplitude per orbital per site specifies a vector in this space, so we are back on the one-particle space $\calH$.

For a periodic system Herzog-Arbeitman et al.~\cite{HerzogArbeitmanEtAl2022} carry out the reduction at fixed pair momentum by reversing the order of two factors (Eqs.~(D40)--(D41) of arXiv:2209.00007). Here we adapt the direct argument with the two projections that Graf communicated to us \cite{GrafPrivateCommunication} for real $P$. Using $P$ and $\overline P$ for the two spins allows us to treat complex $P$ without assuming translation invariance.

To make this identification explicit, consider the isometry
\eql{\label{eq:lattice identification}
 \iota:\calH\longrightarrow\calH_2,
 \qquad \iota\delta_a:=\chi_a.
}
Thus $\iota f=\sum_a f_a\chi_a$ for $f\in\calH$, and $\iota^*$ extracts the on-site pair amplitudes of a two-electron state,
\eq{
 (\iota^*\Psi)_a=\ip{\chi_a}{\Psi},
 \qquad \Psi\in\calH_2.
}
In particular,
\eql{\label{eq:inclusion identities}
 \iota^*\iota=\Id_{\calH},
 \qquad \iota\iota^*=\mathfrak{Q}.
}
Let us now project both electrons in $\iota f$ onto their respective flat bands. Denoting the resulting vector by $Af$, we put
\eql{\label{eq:pair factorization}
 A&:=\mathfrak{P}\iota:
 \calH
 \longrightarrow\operatorname{im}(\mathfrak{P}),\notag\\
 H_\flat &:=-\mu|A|^2=-\mu \iota^*\mathfrak{P}\iota.
}
Notice that $H_\flat$ acts on the same space as $H_0$, with $A\delta_a=\mathfrak{P}\chi_a$. Since $\iota\iota^*=\mathfrak{Q}$, the original compression reads
\eql{\mathfrak{H}_\flat=-\mu|A^*|^2\,.}
The factorization suffices to compare the two dynamics.

\begin{prop}[Exact dynamical intertwining]\label{prop:intertwining}
The operators in \cref{eq:pair factorization} satisfy
\eql{\label{eq:intertwining}
 \mathfrak{H}_\flat A=AH_\flat \,.
}
Their nonzero spectral parts are unitarily equivalent. More precisely, if $A=S|A|$ is the polar decomposition, then $S$ is unitary from $(\ker A)^\perp$ onto $\overline{\operatorname{im}(A)}$ and intertwines the restrictions of $H_\flat $ and $\mathfrak{H}_\flat $ to these spaces.
\end{prop}
\begin{proof}
The identity is $|A^*|^2A=A|A|^2$. By polar decomposition $|A^*|^2=S|A|^2S^*$ on $\overline{\operatorname{im}(A)}$. Its orthogonal complement in $\operatorname{im}(\mathfrak{P}) $ is annihilated by $\mathfrak{H}_\flat $, whence the last assertion.
\end{proof}
To be concrete, let $f\in\calH$ with $Af\ne0$. Projecting the on-site pair $\iota f$ onto the flat bands and normalizing gives $\Psi_f(0):=Af/\norm{Af}$. By \cref{eq:intertwining} we may evolve the amplitudes $f$ on $\calH$ and project at the end,
\eql{\label{eq:projected evolution}
 \Psi_f(t):=\ee^{-\ii t\mathfrak{H}_\flat}\Psi_f(0)
 =\frac{A\ee^{-\ii tH_\flat}f}{\norm{Af}}\,.
}
% In particular, for the transition amplitudes between projected on-site pairs one finds
% \eql{\label{eq:transition amplitudes}
%  \ip{\mathfrak{P} \chi_a}{e^{-\ii t\mathfrak{H}_\flat }\mathfrak{P} \chi_b}
%  =\ip{\delta_a}{|A|^2e^{-\ii tH_\flat }\delta_b}.
% }
% The extra factor $|A|^2$ is just the Gram operator of these pairs, which have ceased in general to be orthonormal upon projection. Likewise, given $H_\flat f=Ef$ with $E<0$ and $\norm f=1$, we have to normalize the corresponding eigenvector as $\sqrt{\mu/(-E)}Af$.

What, then, are the hopping amplitudes of $H_\flat$? By \cref{eq:pair factorization} we need the overlaps of the projected pairs. The formula for the inner product of exterior products gives
\eql{\label{eq:time reversed overlap}
 \ip{\chi_a}{\mathfrak{P} \chi_b}
 =\det\begin{pmatrix}P_{ab}&0\\0&\overline{P_{ab}}\end{pmatrix}
 =|P_{ab}|^2.
}
Spin conservation by $\widetilde P$ accounts for the zeros, and time reversal for the complex conjugation. Thus
\eql{\label{eq:weight kernel}
 (H_\flat)_{ab}=\ip{\delta_a}{H_\flat \delta_b}=-\mu |P_{ab}|^2,\qquad
 |P_{ab}|^2=|P_{ba}|^2\ge0.
}
In particular $H_\flat$ is real symmetric. For the same hopping weights in the periodic case see Eq.~(E13) and the discussion following it in arXiv:2209.00007~\cite{HerzogArbeitmanEtAl2022}.

\begin{rem}[Spin Chern numbers]\label{rem:TR partners}
In two dimensions one might wonder which Chern number could play a role in this time-reversal invariant problem. For the pairing of \cref{prop:qgt chern} we have $\operatorname{Chern}(\overline P)=-\operatorname{Chern}(P)$ whenever these numbers are defined, whence $\operatorname{Chern}(\widetilde P)=0$. It is the spin-up projection from which we compute the quantum geometric tensor and $\operatorname{Chern}(P)$ throughout. For this spin-conserving time-reversal invariant model see also \cite{PeottaTorma2015,HerzogArbeitmanEtAl2022}.
\end{rem}

\subsection{The electric field and the initial state}\label{sec:bulk}
What becomes of the position of the pair upon interchanging the two projections? On $\calH_2$ the center of mass is
\eql{\label{eq:physical COM}
 \mathfrak{X}_i=\frac12 d\Gamma_2(X_i\otimes\Id_{\CC^2_{\mathrm{spin}}}).
}
For an on-site pair the question of which position to use is immaterial, since $\mathfrak{X}_i\iota=\iota X_i$. A uniform electric field couples to the full system through $-q_{\mathrm{pair}}E_i(t)\mathfrak{X}_i$, where $q_{\mathrm{pair}}=-2e$ and $e>0$.

Having replaced $\mathfrak{H}_\flat$ on $\im\mathfrak{P}$ by $H_\flat$ on $\calH$, it is tempting to compute the response using $X_i$. Why should we be allowed to do so? Indeed, whereas the Hamiltonians intertwine via $A$, for the positions we find
\eq{
 \mathfrak{P}\mathfrak{X}_i\mathfrak{P}A-AX_i
 =\mathfrak{P}[\mathfrak{X}_i,\mathfrak{P}]\iota
}
which need not vanish. We shall nevertheless proceed in this way and justify the choice a posteriori in \cref{thm:projected Drude}, where we show that the two prescriptions yield the same symmetric Drude tensor.

Assume for the moment only the locality of $P$ in \cref{ass:qgt locality}. For a locally integrable electric field $E:[0,\infty)\to\RR^d$ put
\eql{\label{eq:field coupling}
 H_\lambda(t)=H_\flat-\lambda q_{\mathrm{pair}}\sum_j E_j(t)X_j.
}
Given an initial density matrix $\rho_0$, we are interested in the expectation of the charge current
$J_i=\ii q_{\mathrm{pair}}[H_\flat,X_i]$ to first order in $\lambda$. Writing
\eq{
 \alpha_t(C):=e^{\ii tH_\flat}Ce^{-\ii tH_\flat}
}
for the unperturbed Heisenberg evolution, we claim that
\eql{\label{eq:linear response}
 \left.\frac{\dif}{\dif\lambda}\right|_{\lambda=0}\tr\br{\rho_\lambda(t)J_i}
 =\ii q_{\mathrm{pair}}\sum_j\int_0^t E_j(s)
 \tr\br{\rho_0[\alpha_t(J_i),\alpha_s(X_j)]}\,\dif s,
}
where $\rho_\lambda(t)$ is the evolution of $\rho_0$ under \cref{eq:field coupling}.

How do we justify the Kubo formula \cref{eq:linear response} in view of the unbounded perturbation in \cref{eq:field coupling}? Let us first solve for the evolution due to the field alone. Put
\eq{
 B(t)=\int_0^t E(s)\,\dif s,\qquad
 W_\lambda(t)=e^{\ii\lambda q_{\mathrm{pair}}B(t)\cdot X}.
}
Writing the propagator from $0$ to $t$ as $U_\lambda(t)=W_\lambda(t)V_\lambda(t)$, we are left with
\eql{\label{eq:field gauge}
 \ii\partial_t V_\lambda(t)=K_\lambda(t)V_\lambda(t),\qquad
 K_\lambda(t)=W_\lambda(t)^*H_\flat W_\lambda(t),\qquad V_\lambda(0)=\Id.
}
By locality $H_\flat$ and its successive commutators with the $X_j$ are bounded. Since $W_\lambda(t)$ commutes with the positions, $K_\lambda(t)$ acts boundedly also on $\bigcap_j\operatorname{Dom}(X_j)$ with its graph norm, uniformly on compact time intervals. Iterating the integral equation for $V_\lambda$ shows that it preserves this domain, on which $U_\lambda(t)$ solves the Schr\"odinger equation almost everywhere in $t$. With $\rho_\lambda(t)=U_\lambda(t)\rho_0 U_\lambda(t)^*$ we thus have, in the weak sense,
\eq{
 \ii\partial_t\rho_\lambda(t)=[H_\lambda(t),\rho_\lambda(t)],
 \qquad \rho_\lambda(0)=\rho_0.
}

We must conjugate the current as well. For $C=H_\flat,J_i$ we have in operator norm, uniformly for $s$ in a compact interval,
\eq{
 W_\lambda(s)^* C W_\lambda(s)
 =C-\lambda q_{\mathrm{pair}}\sum_j B_j(s)\delta_{X_j}(C)+O(\lambda^2),
}
by the boundedness of the first two commutators of $C$ with position. Fix $t$ and put
\eq{
 F_j(s)=\ii q_{\mathrm{pair}}[\alpha_t(J_i),\alpha_s(X_j)].
}
Here $\alpha_s(X_j)=X_j-\int_0^s\alpha_r(\delta_{X_j}H_\flat)\,\dif r$ on $\operatorname{Dom}(X_j)$, and $[\alpha_t(J_i),X_j]$ is bounded by Duhamel's formula. Thus $F_j$ is norm differentiable, with
\eq{
 F_j(t)&=-q_{\mathrm{pair}}\alpha_t(\delta_{X_j}J_i),\\
 F_j'(s)&=\ii q_{\mathrm{pair}}[\alpha_s(\delta_{X_j}H_\flat),\alpha_t(J_i)].
}
By Duhamel's formula applied to \cref{eq:field gauge},
\eq{
 \left.\frac{\dif}{\dif\lambda}\right|_{\lambda=0}
 e^{\ii tH_\flat}V_\lambda(t)
 =\ii q_{\mathrm{pair}}\sum_j\int_0^t
 B_j(s)\alpha_s(\delta_{X_j}H_\flat)\,\dif s.
}
Thus, differentiating the conjugated current and the two propagators and then integrating by parts, we get
\eq{
 \left.\frac{\dif}{\dif\lambda}\right|_{\lambda=0}U_\lambda(t)^*J_iU_\lambda(t)
 &=\sum_j\left(B_j(t)F_j(t)-\int_0^t B_j(s)F_j'(s)\,\dif s\right)\\
 &=\sum_j\int_0^t E_j(s)F_j(s)\,\dif s.
}
Taking the expectation in $\rho_0$ gives \cref{eq:linear response}. Since the differentiation was in operator norm, the error estimate is uniform in the initial density matrix. We shall use this fact for a sequence of initial states at fixed time.

Which initial density matrix $\rho_0$ should we use in \cref{eq:linear response}? At zero temperature we would like to start with a ground state of $H_\flat$. There is, however, the difficulty that the bottom of its spectrum need not be an eigenvalue. We shall therefore construct a Weyl sequence.

%In which state should we put the pair before turning on the field? Suppose we assign equal amplitudes to all the on-site pairs. For this to give a generalized eigenstate we need the sum of each row of the pair Hamiltonian to be the same. In view of the special form of its kernel this amounts to a condition on the diagonal of the one-particle projection alone.

Suppose we give the pair the same amplitude at every site and on every orbital. Though $\mathbf{1}\notin\calH$, we can still apply $H_\flat$ to it. Indeed, since $P$ is an orthogonal projection,
\eq{
 \sum_b|P_{ab}|^2=(P^2)_{aa}=P_{aa}\le1.
}
Hence $H_\flat$ naturally extends to a bounded operator on
$\ell^\infty(\ZZ^d\times\{1,\ldots,N\})$.

\begin{assumption}[Locality and uniform pairing]\label{ass:local UPC}
The projection $P$ satisfies \cref{ass:qgt locality}. In addition,
the constant function $\mathbf{1}$ is an eigenfunction of $H_\flat$
on $\ell^\infty(\ZZ^d\times\{1,\ldots,N\})$.
\end{assumption}

What does the second part of this assumption amount to in terms of the original
one-particle projection $P$? Since
\eq{
 (H_\flat\mathbf{1})_a=-\mu\sum_b|P_{ab}|^2=-\mu P_{aa},
}
we see that it is equivalent to requiring that $a\mapsto P_{aa}$
be constant. Denoting its common value by $\nu$, we thus have
\eql{\label{eq:locality UPC}
 P_{aa}=\nu\qquad
 \br{a\in\ZZ^d\times\{1,\ldots,N\}},
 \qquad 0<\nu\le1,
}
and $H_\flat\mathbf{1}=-\mu\nu\mathbf{1}$.
In particular, for every $f\in\ell^\infty(\ZZ^d\times\{1,\ldots,N\})$ the sum below converges absolutely and
\eql{\label{eq:bounded function extension}
 (H_\flat f)_a=-\mu\sum_b |P_{ab}|^2f_b,
 \qquad
 \norm{H_\flat f}_\infty\le \mu\nu\norm f_\infty.
}

Shifting the energy by the common absolute row sum we recognize a $|P_{ab}|^2$-weighted discrete Laplacian,
\eql{\label{eq:shifted pair operator}
 (\br{H_\flat+\mu\nu\Id} f)_a=\mu\sum_b |P_{ab}|^2(f_a-f_b).
}
On $\calH$ the Schur bound gives $H_\flat\ge-\mu\nu\Id$. Does the energy $-\mu\nu$ belong to the spectrum? Let us cut off $\mathbf{1}$ to the boxes $\Lambda_n$ of \cref{sec:qgt} and normalize,
\eql{\label{eq:coherent boxes}
 \Omega_n=\frac1{\sqrt{N|\Lambda_n|}}
 \sum_{a\in\Lambda_n\times\{1,\ldots,N\}}\delta_a.
}
We claim that $(\Omega_n)_n$ is a singular Weyl sequence for $H_\flat$ at $-\mu\nu$, i.e.,
\eql{\label{eq:approximate ground}
 \norm{\Omega_n}=1,\qquad
 \Omega_n\rightharpoonup0,\qquad
 \norm{\br{H_\flat+\mu\nu\Id}\Omega_n}\longrightarrow0.
}
Each fixed coordinate of $\Omega_n$ tends to zero, which in view of the normalization and density of the finitely supported vectors implies weak convergence to zero in $\calH$. As for the last assertion, in the quadratic form of $\br{H_\flat+\mu\nu\Id}$ on $\Omega_n$ only bonds crossing the boundary of $\Lambda_n$ contribute. Upon division by the volume their contribution vanishes by locality. It thus suffices to use $\br{H_\flat+\mu\nu\Id}^2\le\norm{\br{H_\flat+\mu\nu\Id}}\,\br{H_\flat+\mu\nu\Id}$ to obtain the last limit in \cref{eq:approximate ground}. By Weyl's criterion $-\mu\nu\in\sigma_{\mathrm{ess}}(H_\flat)$. No subsequence can converge in norm, since the weak limit is zero and the norms are all one.

Combining this observation with the factorization $H_\flat=-\mu|A|^2$ and the row sum bound we have
\eql{\label{eq:pair spectral bounds}
 \sigma(H_\flat)\subset[-\mu\nu,0],\qquad
 \min\sigma(H_\flat)=-\mu\nu\in\sigma_{\mathrm{ess}}(H_\flat).
}
There may be gaps in this interval. To go back to the two-electron problem recall from \cref{prop:intertwining} that $H_\flat$ and $\mathfrak{H}_\flat$ are unitarily equivalent away from zero. At zero we can exhibit two infinite-dimensional spaces of states annihilated by $\mathfrak{H}_\flat$ simply by putting both electrons in their respective flat bands with both spins up or both spins down. Consequently
\eql{\label{eq:physical pair spectrum}
 \sigma(\mathfrak{H}_\flat)=\sigma(H_\flat)\cup\{0\},\qquad
 -\mu\nu\in\sigma_{\mathrm{ess}}(\mathfrak{H}_\flat).
}

Can the bottom of the spectrum be an eigenvalue as well? To answer this, join two distinct labels $a,b$ by an edge if $P_{ab}\ne0$. By symmetry and the row sum identity we have for $f\in\ell^2(\ZZ^d\times\{1,\ldots,N\})$,
\eql{\label{eq:lattice ground form}
 \ip f{\br{H_\flat+\mu\nu\Id}f}
 =\frac\mu2\sum_{a,b}|P_{ab}|^2|f_a-f_b|^2.
}
Thus $H_\flat f=-\mu\nu f$ iff $f$ is constant on each connected component, the constant necessarily being zero on any infinite component by square summability. Denoting by $\mathbf{1}_C$ the indicator of a finite component $C$ we find
\eql{\label{eq:ground graph criterion}
 \ker\br{H_\flat+\mu\nu\Id}
 =\overline{\operatorname{span}}
 \left\{|C|^{-1/2}\mathbf{1}_C:
 C\text{ is a finite connected component}\right\}.
}
In particular $-\mu\nu$ is an eigenvalue iff there is at least one finite component, its multiplicity being the number of such components. For a connected infinite graph there is thus no ground state vector in $\ell^2(\ZZ^d\times\{1,\ldots,N\})$. By \cref{prop:intertwining} the multiplicity is the same for $\mathfrak{H}_\flat$, a normalized ground state $f$ corresponding to the normalized two-electron state $\nu^{-1/2}Af$.

Whether or not the bottom of the spectrum is an eigenvalue, we shall use the same prescription for $\rho_0$. We take the rank-one density matrices associated with the equal-amplitude vectors of \cref{eq:coherent boxes},
\eql{\label{eq:coherent density matrices}
 R_n=\Omega_n\otimes\Omega_n^*,\qquad
 R_n\ge0,\qquad \tr R_n=1.
}
We take the thermodynamic limit at the level of expectations. That is, for a bounded observable $C$ we write, whenever the ordinary limit exists,
\eql{\label{eq:coherent state}
 \omega_0(C)
 :=\lim_{n\to\infty}\tr(R_nC)
 =\lim_{n\to\infty}\ip{\Omega_n}{C\Omega_n}.
}
These matrices become stationary in the limit. Indeed by the Weyl sequence estimate,
\eql{\label{eq:density approximate stationarity}
 \norm{[H_\flat,R_n]}_1
 \le2\norm{\br{H_\flat+\mu\nu\Id}\Omega_n}
 \longrightarrow0,
}
where $\norm{\cdot}_1$ denotes the trace norm. Hence for fixed $t$ the change in $R_n$ upon conjugating by $e^{-\ii tH_\flat}$ goes to zero in trace norm. In particular the limiting expectations are stationary, with $\omega_0(\Id)=1$ and $\omega_0(H_\flat)=-\mu\nu$. Throughout we first take the thermodynamic limit, keeping times and positive regularization parameters fixed, and only subsequently take the long-time or zero-frequency limit.

In comparing $\omega_0$ with the trace per unit volume it is worth noting that all the matrix elements within the box enter the former. Indeed,
\eq{
 \tr(R_nC)
 =\frac1{N|\Lambda_n|}
 \sum_{a,b\in\Lambda_n\times\{1,\ldots,N\}}C_{ab},
}
whereas
\eq{
 \frac1N\tau(C)
 =\lim_{n\to\infty}\frac1{N|\Lambda_n|}
 \sum_{a\in\Lambda_n\times\{1,\ldots,N\}}C_{aa}.
}

For multiplication by a bounded function $f$ the two averages therefore agree whenever either exists,
\eq{
 \lim_{n\to\infty}\tr(R_nM_f)
 =\lim_{n\to\infty}\frac1{N|\Lambda_n|}
   \sum_{a\in\Lambda_n\times\{1,\ldots,N\}}f_a
 =\frac1N\tau(M_f).
}

\subsection{The response to an electric impulse}\label{sec:response}
Let us return to \cref{eq:linear response} and take $\rho_0=R_n$. What is the current at time $t$ due to a unit impulse in direction $j$ at time $s$? Since $R_n$ is only approximately stationary, we cannot yet set $s=0$. Reading off the coefficient of $E_j(s)$ we find, for $t,s\ge0$,
\eql{\label{eq:finite density Kubo}
 \sigma^{(n)}_{ij}(t,s)
 =\ii q_{\mathrm{pair}}\chi_{\{t\ge s\}}
 \tr\br{R_n[\alpha_t(J_i),\alpha_s(X_j)]}.
}
To keep track of the decay needed when commuting with position and when restricting to boxes we use the norms
\eq{
 \norm C_{\mathrm{s},r}
 =\sum_{z\in\ZZ^d}(1+|z|)^r\sup_x\norm{C_{x,x-z}}.
}
By exponential locality these are finite for $P$ and $H_\flat $ for every $r\ge0$. In particular the first two commutators with position are bounded, and we shall use the same summability to estimate boundary terms below.
For fixed $t,s$ the commutator extends to a bounded operator by locality. Writing
\eq{
 [\alpha_t(J_i),\alpha_s(X_j)]
 =\alpha_s\br{[\alpha_{t-s}(J_i),X_j]},
}
we see that by asymptotic stationarity of $R_n$ only the time difference $t-s$ survives the thermodynamic limit. It thus suffices to consider
\eql{\label{eq:Kubo}
 \sigma^{H_\flat}_{ij}(t)
 &=\lim_{n\to\infty}\sigma^{(n)}_{ij}(t,0)\notag\\
 &=\ii q_{\mathrm{pair}}\chi_{\{t\ge0\}}
 \lim_{n\to\infty}\tr\br{R_n[\alpha_t(J_i),X_j]}.
}
On a fixed time interval the commutator in \cref{eq:finite density Kubo} is uniformly bounded for $0\le s\le t$, independently of $n$. Hence, once the limits in \cref{eq:Kubo} exist, we can pass to the limit under the integral in \cref{eq:linear response}. The limiting first variation of the current is
\eq{
 \delta\omega(J_i(t))
 =\sum_j\int_0^t\sigma^{H_\flat}_{ij}(t-s)E_j(s)\,\dif s.
}
Writing $\delta_Y(C)=\ii[Y,C]$ as before, we shall mostly use the equivalent expression in which only bounded operators occur under the trace,
\eql{\label{eq:bounded Kubo}
 \sigma^{H_\flat}_{ij}(t)
 &=-q_{\mathrm{pair}}\chi_{\{t\ge0\}}
 \lim_{n\to\infty}\tr\br{R_n\delta_{X_j}\br{\alpha_t(J_i)}}\notag\\
 &=-q_{\mathrm{pair}}\chi_{\{t\ge0\}}
 \omega_0\br{\delta_{X_j}\br{\alpha_t(J_i)}}.
}
As in \cref{eq:coherent state}, the limit implicit in $\omega_0$ is an ordinary one. Its existence under the assumptions below will follow in the proof of \cref{thm:response}.

How much of the response to an impulse persists at arbitrarily late times? To allow for oscillations we take a Cesàro average in time, defining the Drude tensor by
\eql{\label{eq:Drude definition}
 \calD^{H_\flat}_{ij}
 :=\lim_{T\to\infty}\frac1T\int_0^T
 \sigma^{H_\flat}_{ij}(t)\,\dif t.
}
The thermodynamic limit $n\to\infty$ precedes $T\to\infty$. At fixed $T>0$ we may, however, integrate the expectation in the box state before passing to the thermodynamic limit,
\eq{
 \calD^{H_\flat}_{ij}
 =\lim_{T\to\infty}\lim_{n\to\infty}
 \frac1T\int_0^T \sigma^{(n)}_{ij}(t,0)\,\dif t.
}
Indeed the commutator in \cref{eq:bounded Kubo} grows at most linearly in $|t|$, uniformly in $n$, so that we may use dominated convergence on $[0,T]$. To relate this convention to the weight of the delta function at zero frequency, we use the regularized Fourier transform, with $\eta>0$,
\eq{
 \int_0^\infty e^{(\ii\omega-\eta)t}\sigma(t)\,\dif t.
}
Thus a constant term $\calD^{H_\flat}$ in the response gives $\ii\calD^{H_\flat}/(\omega+\ii0)$, i.e., a contribution of $\pi\calD^{H_\flat}\delta(\omega)$ to the real part of the conductivity. Equivalently, a nonzero Drude coefficient gives rise to a term $\calD^{H_\flat}/\eta$ in the regularized DC response.

To compute the response we shall need the current applied to the initial state. Let us first apply it to $\mathbf{1}$ and only afterwards cut off to $\Lambda_n$. This brings us back to the Laplacian in \cref{eq:shifted pair operator}, now applied to the unbounded coordinate function $x_i(a)=x_i$ for $a=(x,\alpha)$. Since only differences enter, we may put $b_i:=\br{H_\flat+\mu\nu\Id}x_i$, i.e.,
\eql{\label{eq:b definition}
 (b_i)_a
 =\mu\sum_{b=(y,\beta)}|P_{ab}|^2(x_i-y_i),
 \qquad a=(x,\alpha).
}
By exponential locality the sum is uniformly bounded in $a$. Since $H_\flat\mathbf{1}=-\mu\nu\mathbf{1}$, we have
\eq{
 [H_\flat,X_i]\mathbf{1}
 &=H_\flat x_i+\mu\nu x_i=b_i,\\
 J_i\mathbf{1}&=\ii q_{\mathrm{pair}}b_i.
}
Thus $b_i$ is, up to the factor $\ii q_{\mathrm{pair}}$, the current applied to the generalized ground state. The identities are understood pointwise through the kernel sums.

As with the state itself we now cut off the result. For each $i\in\{1,\ldots,d\}$ the vectors
\eql{\label{eq:finite current vectors}
 b_{i,n}=M_{b_i}\Omega_n
}
belong to $\calH$. We could equally well have applied the current after cutting off the state, in the sense that
\eql{\label{eq:current on ground}
 \norm{J_i\Omega_n-\ii q_{\mathrm{pair}}b_{i,n}}\longrightarrow0.
}
Indeed the difference involves only bonds crossing the boundary of $\Lambda_n$ and tends to zero by locality.

\subsection{The quantum metric and the response formula}\label{sec:geometry response}
How much of the initial response survives the Cesàro average? We shall express the change in the response since the impulse in terms of the current at two different times. To this end we make the following assumption.

\begin{assumption}[Current correlation limits]\label{ass:coherent limit}
For every fixed $t$ and all $i,j$, the ordinary limit
\eq{
 \lim_{n\to\infty}\tr\bigl(R_nJ_j\alpha_t(J_i)\bigr)
}
exists.
\end{assumption}

Using \cref{eq:current on ground} and the approximate ground state property of $\Omega_n$ to evolve the state itself we obtain, for fixed $t$,
\eql{\label{eq:cutoff evolution}
 \lim_{n\to\infty}\tr\bigl(R_nJ_j\alpha_t(J_i)\bigr)
 =q_{\mathrm{pair}}^2\lim_{n\to\infty}
 \ip{b_{j,n}}{e^{\ii t\br{H_\flat+\mu\nu\Id}}b_{i,n}}.
}
By \cref{ass:coherent limit} the limit on the left exists. Since the spectrum of $\br{H_\flat+\mu\nu\Id}$ lies in $[0,\mu\nu]$ and the $b_{i,n}$ are uniformly bounded in norm, uniform approximation by linear combinations of exponentials shows that
\eql{\label{eq:current spectral limits}
 \lim_{n\to\infty}
 \ip{b_{i,n}}{F\br{H_\flat+\mu\nu\Id}b_{j,n}}
}
exists for every continuous $F:[0,\mu\nu]\to\CC$. Here the functional calculus is throughout that on $\calH$.

Let us first compute the response immediately after the impulse. By \cref{eq:bounded Kubo},
\eql{\label{eq:initial contact}
 \sigma^{H_\flat}_{ij}(0^+)
 =-q_{\mathrm{pair}}\omega_0(\delta_{X_j}J_i)
 =q_{\mathrm{pair}}^2
 \omega_0(\delta_{X_j}\delta_{X_i}H_\flat ).
}

How can a trace per unit volume enter an expectation in the equal-amplitude state? Recall that $\tau(\Id)=N$, whereas in $G$ we averaged over the orbitals as well. Using \cref{eq:qgt corrected normalization} with zero correction we write $G_{ij}:=G(X_i,X_j)$.

\begin{assumption}[Geometric limits]\label{ass:trace limits}
For all $i,j$, the ordinary limits defining
\eq{
 Q_P(\delta_{X_i}(P),\delta_{X_j}(P))
 =\tau\bigl(P\delta_{X_i}(P)\delta_{X_j}(P)\bigr)
}
exist.
\end{assumption}
It follows from \cref{prop:qgt real space} that $\tau(\delta_{X_i}(P)\delta_{X_j}(P))$ exists as well and that
\eq{
 G_{ij}=\frac1N\tau\bigl(\delta_{X_i}(P)\delta_{X_j}(P)\bigr)
 =\frac{2}{N}\,g_P(\delta_{X_i}(P),\delta_{X_j}(P)).
}

In the metric we commute each of two copies of the one-particle projection with position. In \cref{eq:initial contact} both commutators act on the pair Hamiltonian, whose kernel already contains the absolute square of the projection kernel. In fact, for $a=(x,\alpha)$ and $b=(y,\beta)$ the two identities
\eq{
 (\delta_{X_i}(P)\delta_{X_j}(P))_{aa}
 &=\sum_{b=(y,\beta)}|P_{ab}|^2(x_i-y_i)(x_j-y_j),\\
 (\delta_{X_j}\delta_{X_i}H_\flat)_{ab}
 &=\mu|P_{ab}|^2(x_i-y_i)(x_j-y_j)
}
show that summing the second line over the column index gives, up to the interaction strength, just the diagonal entry entering $\tau$ in the first line. In the box state the column index too is restricted to the box, but the boundary error vanishes by locality. Hence
\eql{\label{eq:initial trace response}
 \sigma^{H_\flat}_{ij}(0^+)
 =\mu q_{\mathrm{pair}}^2G_{ij}
 =\frac{2\mu q_{\mathrm{pair}}^2}{N}
   g_P(\delta_{X_i}(P),\delta_{X_j}(P)).
}
Thus the quantum metric gives the initial response. To see what becomes of it at later times we shall use the spectral representation of the current correlations in \cref{eq:cutoff evolution}.

At fixed time we encountered only continuous functions of the excitation energy. In taking the Cesàro average and letting $T\to\infty$ we shall have to divide by that energy, and we have assumed no gap above the pair ground state. Why should the resulting integral be finite? Here we use the fact that the current function is itself the weighted Laplacian of a coordinate. Summation by parts will bring us back to the quantum metric.

For this purpose we need to know that, as in \cref{eq:current on ground}, we may interchange the cutoff and the application of the Laplacian up to an error tending to zero. We give this estimate together with the summation by parts formula for bounded functions $f,g\in\ell^\infty(\ZZ^d\times\{1,\ldots,N\})$, represented on $\calH$ by $M_f\Omega_n$ and $M_g\Omega_n$.

\begin{lem}\label{lem:Dirichlet}
For every bounded function $f$,
\eql{\label{eq:cutoff operator}
 \norm{\br{H_\flat+\mu\nu\Id}M_f\Omega_n
       -M_{\br{H_\flat+\mu\nu\Id}f}\Omega_n}
 \longrightarrow0.
}
For bounded $f,g$, if either of the following limits exists, both exist and
\eql{\label{eq:Dirichlet form}
 &\lim_{n\to\infty}
 \ip{M_f\Omega_n}{\br{H_\flat+\mu\nu\Id}M_g\Omega_n}\notag\\
 &\qquad=\frac\mu2\lim_{n\to\infty}\frac1{N|\Lambda_n|}
 \sum_{a\in\Lambda_n\times\{1,\ldots,N\}}\sum_b
 |P_{ab}|^2(\overline{f_a}-\overline{f_b})(g_a-g_b).
}
\end{lem}
\begin{proof}
As before, only terms crossing the boundary of $\Lambda_n$ enter the difference in \cref{eq:cutoff operator}, whence its norm tends to zero by locality. To get \cref{eq:Dirichlet form} we would like to interchange $a$ and $b$ and average the two expressions. The only difficulty is that just one of the indices is restricted to the box. The resulting error is bounded by a constant times
\eq{
 \frac{\norm f_\infty\norm g_\infty}{N|\Lambda_n|}
 \sum_{\substack{a\in\Lambda_n\times\{1,\ldots,N\}\\
                 b\notin\Lambda_n\times\{1,\ldots,N\}}}|P_{ab}|^2,
}
which tends to zero.
\end{proof}

We shall also want to undo the action of the Laplacian on bounded functions. Since we are at the bottom of the spectrum we first shift by $\epsilon>0$. The point of doing so is that the very same series
\eql{\label{eq:bounded resolvent}
 \br{H_\flat+\mu\nu\Id+\epsilon\Id}^{-1}
 =\frac1{\mu\nu+\epsilon}
 \sum_{m=0}^\infty
 \br{\frac{-H_\flat}{\mu\nu+\epsilon}}^m
}
converges in both the $\ell^2$ and $\ell^\infty$ operator norms, with $\ell^\infty$ operator norm at most $\epsilon^{-1}$. Applying \cref{eq:cutoff operator} to the resolvent acting on the function and then applying the Hilbert space resolvent, we find for fixed $\epsilon>0$,
\eql{\label{eq:cutoff resolvent}
 \norm{
 \br{H_\flat+\mu\nu\Id+\epsilon\Id}^{-1}M_f\Omega_n
 -M_{\br{H_\flat+\mu\nu\Id+\epsilon\Id}^{-1}f}\Omega_n}
 \longrightarrow0.
}

We can now estimate the contribution of the small excitation energies.

\begin{lem}[Inverse-energy bound]\label{lem:energy bound}
The ordered limits
\eql{\label{eq:relaxation matrix}
 r_{ij}:=\lim_{\epsilon\downarrow0}\lim_{n\to\infty}
 \ip{b_{i,n}}{
 \br{H_\flat+\mu\nu\Id+\epsilon\Id}^{-1}b_{j,n}}
}
exist and define a real symmetric positive-semidefinite matrix. For each coordinate $i$,
\eql{\label{eq:energy bound}
 0\le r_{ii}\le\frac{\mu G_{ii}}2.
}
\end{lem}
\begin{proof}
We first estimate a diagonal entry. Fix $i$ and $\epsilon>0$ and apply the regularized inverse to the current function, i.e., put
\eq{
 f_\epsilon=\br{H_\flat+\mu\nu\Id+\epsilon\Id}^{-1}b_i
 \in\ell^\infty(\ZZ^d\times\{1,\ldots,N\};\RR).
}
We use here the resolvent on bounded functions and its relation to the Hilbert space resolvent established in \cref{eq:bounded resolvent,eq:cutoff resolvent}. Writing the current as a sum of differences and summing by parts as above gives
\eq{
 &\lim_{n\to\infty}\ip{M_{f_\epsilon}\Omega_n}{b_{i,n}}\\
 &\quad=\frac\mu2\lim_{n\to\infty}\frac1{N|\Lambda_n|}
 \sum_{a\in\Lambda_n\times\{1,\ldots,N\}}\sum_b
 |P_{ab}|^2(f_{\epsilon,a}-f_{\epsilon,b})
 (x_i(a)-x_i(b)).
}
The limit on the left exists by \cref{ass:coherent limit} and the cutoff estimate. Applying Cauchy--Schwarz to the edge sum we get a Dirichlet form in one factor and the metric in the other, cf.\ \cref{eq:Dirichlet form,eq:qgt corrected real space}. More explicitly, if we denote the left hand side by
\eq{
 a_\epsilon=\lim_{n\to\infty}
 \ip{b_{i,n}}{\br{H_\flat+\mu\nu\Id+\epsilon\Id}^{-1}b_{i,n}},
}
then
\eq{
 a_\epsilon^2
 &\le\frac{\mu G_{ii}}2
 \lim_{n\to\infty}
 \ip{b_{i,n}}{
 \frac{\br{H_\flat+\mu\nu\Id}}
      {\br{H_\flat+\mu\nu\Id+\epsilon\Id}^{2}}
 b_{i,n}}\\
 &\le\frac{\mu G_{ii}}2a_\epsilon.
}
Thus $0\le a_\epsilon\le\mu G_{ii}/2$. Monotonicity as $\epsilon\downarrow0$ gives existence of the limit and \cref{eq:energy bound}. Applying the same argument to real linear combinations of coordinates and polarizing gives all the limits $r_{ij}$ and the matrix inequality
\eq{
 0\le 2(r_{ij})_{i,j=1}^d\le\mu(G_{ij})_{i,j=1}^d.
}
Finally, both the kernel of $H_\flat$ and the functions $b_i$ are real.
\end{proof}

We are now in a position to compute the response, including its Cesàro average.

\begin{thm}[Response formula]\label{thm:response}
Under \cref{ass:local UPC}, \ref{ass:coherent limit}, and \ref{ass:trace limits}, for $t\ge0$,
\eql{\label{eq:response formula}
 \sigma^{H_\flat}_{ij}(t)
 =q_{\mathrm{pair}}^2
 \left(\mu G_{ij}
 -2\lim_{n\to\infty}
 \ip{b_{i,n}}{
 \frac{\Id-\cos(t\br{H_\flat+\mu\nu\Id})}
      {\br{H_\flat+\mu\nu\Id}}b_{j,n}}\right).
}
The quotient is defined continuously at zero. The Drude tensor exists and is
\eql{\label{eq:Drude formula}
 \calD^{H_\flat}_{ij}
 =q_{\mathrm{pair}}^2\br{\mu G_{ij}-2r_{ij}}.
}
It is real, symmetric, and positive semidefinite.
\end{thm}
\begin{proof}
Let us first separate off the response at time zero. To this end we commute the position derivation through the Heisenberg evolution. By Duhamel's formula,
\eql{\label{eq:Duhamel derivation}
 \delta_{X_j}(\alpha_t(J_i))
 =\alpha_t(\delta_{X_j}J_i)
 -\frac{\ii}{q_{\mathrm{pair}}}\int_0^t
 \alpha_s\bigl([J_j,\alpha_{t-s}(J_i)]\bigr)\,\dif s.
}
By asymptotic stationarity the first term has limiting expectation $-\mu q_{\mathrm{pair}}G_{ij}$, as computed above. In the second term the commutator picks out the imaginary part of the current correlation. Indeed by \cref{eq:cutoff evolution} and reality of $H_\flat$ and $b_i$,
\eq{
 \lim_{n\to\infty}\tr\bigl(R_n[J_j,\alpha_s(J_i)]\bigr)
 =2\ii q_{\mathrm{pair}}^2\lim_{n\to\infty}
 \ip{b_{j,n}}{\sin\!\br{s\br{H_\flat+\mu\nu\Id}}b_{i,n}}.
}
On any finite time interval the operators in the integrand are uniformly bounded. We may thus take the limit under the integral in \cref{eq:Duhamel derivation}, dropping the outer time evolution by asymptotic stationarity. Multiplying by $-q_{\mathrm{pair}}$ as in \cref{eq:bounded Kubo} and integrating the sine we get \cref{eq:response formula}.

We next take the Cesàro average. For $T>0$ and $\lambda>0$ put
\eq{
 F_T(\lambda):=\frac1T\int_0^T\frac{1-\cos(t\lambda)}{\lambda}\,\dif t
 =\frac1\lambda\br{1-\frac{\sin(T\lambda)}{T\lambda}},
}
with $F_T(0):=0$ by continuity. For fixed $T$ we may pass the thermodynamic limit through the integral since the integrand defining $F_T$ is bounded on $[0,T]\times[0,\mu\nu]$. Thus by the spectral theorem on $\calH$,
\eql{\label{eq:regularized Drude}
 \frac1T\int_0^T \sigma^{H_\flat}_{ij}(t)\,\dif t
 =q_{\mathrm{pair}}^2
 \left(\mu G_{ij}
 -2\lim_{n\to\infty}
 \ip{b_{i,n}}{F_T\br{H_\flat+\mu\nu\Id}b_{j,n}}\right).
}
It remains to compare the two regularizations of the inverse energy. For each $i$ the spectral measures of $b_{i,n}$ converge weakly on $[0,\mu\nu]$ by \cref{ass:coherent limit} and the approximation argument above. By the inverse-energy bound the limiting measure gives no mass to zero and integrates $\lambda^{-1}$ to $r_{ii}$. Since
\eq{
 0\le F_T(\lambda)\le\frac2\lambda,\qquad \lim_{T\to\infty}F_T(\lambda)=\frac1\lambda
 \qquad(\lambda>0),
}
dominated convergence gives the same limit $r_{ii}$ as $T\to\infty$. Applying the argument to sums and differences of coordinates and polarizing gives \cref{eq:Drude formula}. Positivity is just the matrix inequality of \cref{lem:energy bound}.
\end{proof}

For $t=0$ we recover from \cref{eq:response formula} the full metric in \cref{eq:initial trace response}. What we lose upon taking the Cesàro average is given by the second term in \cref{eq:Drude formula}, due to the current excitations above the reference state. In particular, in the sense of quadratic forms,
\eq{
 0\le\calD^{H_\flat}\le \mu q_{\mathrm{pair}}^2G.
}
Can one recover the Drude coefficient by making this upper bound as small as possible?

\subsection{The minimal metric and a topological bound on the Drude tensor}\label{sec:minimality}\label{sec:admissible corrections}
Let us go back to the variational problem of \cref{defn:qgt minimal geometry}. By \cref{eq:Drude formula} what we would like to subtract from $\mu G_{ii}$ is $2r_{ii}$. Can we account for this entire term by a judicious choice of the coordinate $Y_i^\varphi=X_i+M_{\varphi_i}$?

There is a slight difficulty in trying to apply \cref{thm:response} a second time, now with $Y_i^\varphi$ in place of $X_i$. Why should the current correlations for the new coordinate have a thermodynamic limit? For the minimization we can dispense with this question altogether. We shall complete the square before taking the box limit.

We fix $i$ and admit every bounded real function $\varphi_i$ of both the site and the orbital for which $G(Y_i^\varphi,Y_i^\varphi)$ exists. There is no common bound on the supremum norms of these functions. By the boundary calculation of \cref{prop:qgt coordinate corrections} the existence of this one limit already gives
\eq{
 Q_P(\delta_{Y_i^\varphi}(P),\delta_{Y_i^\varphi}(P))
 =\frac N2G(Y_i^\varphi,Y_i^\varphi).
}

The real-space formula, the lower bound and the invariance of the Chern pairing proved in \cref{eq:qgt corrected real space,prop:qgt lower bound,prop:qgt coordinate corrections} apply here. Incidentally, since the coordinates are real and diagonal we also have by complex conjugation
\eq{
 Q_{\overline P}(\delta_Y(\overline P),\delta_Z(\overline P))
 =\overline{Q_P(\delta_Y(P),\delta_Z(P))}.
}
Thus the two spins have the same metric even though their Chern pairings have opposite signs, cf.\ \cref{rem:TR partners}.

For brevity put $L:=H_\flat+\mu\nu\Id$. Applying this Laplacian to the corrected coordinate we obtain for the current function and its box vector, respectively,
\eq{
 b_i^{\varphi_i}=b_i+L\varphi_i,\qquad
 b_{i,n}^{\varphi_i}=M_{b_i^{\varphi_i}}\Omega_n.
}

\begin{thm}[Minimal metric]\label{thm:minimal metric}
Under \cref{ass:local UPC,ass:coherent limit,ass:trace limits},
\eql{\label{eq:minimal metric theorem}
 \calD^{H_\flat}_{ii}
 &=\mu q_{\mathrm{pair}}^2\inf_{\varphi_i} G(Y_i^\varphi,Y_i^\varphi)\notag\\
 &=\frac{2\mu q_{\mathrm{pair}}^2}{N}\inf_{\varphi_i}
 g_P(\delta_{Y_i^\varphi}(P),\delta_{Y_i^\varphi}(P)),
}
where the infima are over all bounded real $\varphi_i$ for which the indicated metric entry exists. For a bounded real $\varphi_i$ the metric limit exists and equals the infimum if and only if
\eql{\label{eq:minimality condition}
 \lim_{n\to\infty}\norm{b_{i,n}^{\varphi_i}}^2
 =\lim_{n\to\infty}\frac1{N|\Lambda_n|}
 \sum_{a\in\Lambda_n\times\{1,\ldots,N\}}
 \left|(b_i)_a+(L\varphi_i)_a\right|^2=0.
}
\end{thm}
\begin{proof}
For the moment let $\varphi_i$ be any bounded real function. Write $p_n=M_{\varphi_i}\Omega_n$ and denote the box average entering the metric by
\eq{
 G_n^\varphi=\frac1{N|\Lambda_n|}
 \sum_{a\in\Lambda_n\times\{1,\ldots,N\}}\sum_b
 |P_{ab}|^2\br{(y_i^\varphi)_a-(y_i^\varphi)_b}^2.
}
Expanding the square and interchanging $a$ and $b$ in half of the terms as in \cref{lem:Dirichlet}, we get
\eql{\label{eq:metric expansion}
 \mu G_n^\varphi
 =\mu G_n^0+4\Re{\ip{p_n}{b_{i,n}}}+2\ip{p_n}{Lp_n}+o(1).
}
In the mixed term the boundary estimate costs us one extra power of the length of the bond, which we can afford by locality. Also, by \cref{eq:cutoff operator},
\eq{
 b_{i,n}^{\varphi_i}=b_{i,n}+Lp_n+o(1)
}
in the norm of $\calH$.

To complete the square we would like to invert $L$. As in \cref{lem:energy bound} let us first add $\epsilon\Id$ to $L$, with $\epsilon>0$, and put $S_\epsilon=(L+\epsilon\Id)^{-1}$. We find
\eql{\label{eq:box square}
 \mu G_n^\varphi+2\epsilon\norm{p_n}^2
 &=\mu G_n^0-2\ip{b_{i,n}}{S_\epsilon b_{i,n}}\notag\\
 &\quad+2\norm{S_\epsilon^{1/2}
   \br{b_{i,n}^{\varphi_i}+\epsilon p_n}}^2+o(1).
}
To see this, use $b_{i,n}^{\varphi_i}+\epsilon p_n=b_{i,n}+S_\epsilon^{-1}p_n+o(1)$ and expand the square on the right. Here the error tends to zero as $n\to\infty$ at fixed $\epsilon$. Since $\norm{p_n}\le\norm{\varphi_i}_\infty$, we may drop the square on the right, take the lower limit in $n$ and then send $\epsilon$ to zero. By \cref{eq:Drude formula} this gives
\eql{\label{eq:metric lower limit}
 \mu\liminf_{n\to\infty} G_n^\varphi
 \ge\frac{\calD^{H_\flat}_{ii}}{q_{\mathrm{pair}}^2}.
}

How nearly can we achieve equality? The square in \cref{eq:box square} suggests solving $(L+\epsilon\Id)\varphi_i=-b_i$ on the whole lattice. Thus put
\eql{\label{eq:regularized corrector}
 \varphi_{i,\epsilon}=-S_\epsilon b_i,\qquad
 \norm{\varphi_{i,\epsilon}}_\infty\le\epsilon^{-1}\norm{b_i}_\infty,
}
using the inverse on bounded functions of \cref{eq:bounded resolvent}. Write $\varphi_\epsilon=(\varphi_{1,\epsilon},\ldots,\varphi_{d,\epsilon})$. Now $b_i^{\varphi_{i,\epsilon}}=-\epsilon\varphi_{i,\epsilon}$, so that the square vanishes identically. Moreover \cref{eq:cutoff resolvent} gives $p_n=-S_\epsilon b_{i,n}+o(1)$. Thus by \cref{eq:current spectral limits} the metric limit exists and
\eq{
 \mu G(Y_i^{\varphi_\epsilon},Y_i^{\varphi_\epsilon})
 =\mu G_{ii}-2\lim_{n\to\infty}
 \ip{b_{i,n}}{\br{S_\epsilon+\epsilon S_\epsilon^2}b_{i,n}}.
}
Dropping the contribution of $\epsilon S_\epsilon^2$ gives an upper bound which tends to $\calD^{H_\flat}_{ii}/q_{\mathrm{pair}}^2$. Together with \cref{eq:metric lower limit} this proves \cref{eq:minimal metric theorem}.

Finally suppose \cref{eq:minimality condition} holds. At fixed $\epsilon$ we then have $\norm{S_\epsilon^{1/2}\br{b_{i,n}^{\varphi_i}+\epsilon p_n}}^2\le\epsilon\norm{p_n}^2+o(1)$ since $\epsilon S_\epsilon\le\Id$. Taking the upper limit and then sending $\epsilon$ to zero we obtain the reverse of \cref{eq:metric lower limit} with the upper limit on the left. In particular the metric limit exists.

Conversely, suppose the metric tends to the minimum. In \cref{eq:box square} use $S_\epsilon\ge(\mu\nu+\epsilon)^{-1}\Id$ and recall that $\lim_n\ip{b_{i,n}}{S_\epsilon b_{i,n}}\le r_{ii}$. By \cref{eq:Drude formula},
\eq{
 \limsup_{n\to\infty}\norm{b_{i,n}^{\varphi_i}+\epsilon p_n}^2
 \le(\mu\nu+\epsilon)\epsilon\norm{\varphi_i}_\infty^2.
}
Letting $\epsilon\downarrow0$ gives \cref{eq:minimality condition}.
\end{proof}

In terms of the generalized ground state we may write the expression whose mean square occurs in \cref{eq:minimality condition} as
\eq{
 [H_\flat,Y_i^\varphi]\mathbf{1}
 =b_i+\br{H_\flat+\mu\nu\Id}\varphi_i
} so that it suffices to choose $\varphi$ for which the commutator annihilates $\mathbf{1}$ pointwise. Here its action on $\mathbf{1}$ is given by the absolutely convergent kernel sum. In other words, a sufficient condition for minimality is the harmonic-coordinate equation
$\br{H_\flat+\mu\nu\Id}\varphi_i=-b_i$. The theorem only asks that the error in this equation vanish in box mean square. For translation-invariant $P$ and a correction repeated in every cell, vanishing in box mean square is equivalent to vanishing pointwise. We give the momentum-space form of this condition in \cref{sec:periodic minimality}.

To see how the same expression enters the orthogonality condition of \cref{prop:qgt minimal orthogonality}, let us compute the first variation. For a bounded real variation $\psi$ suppose the metric limits exist along $\varphi_i+s\psi$. The box averages are quadratic polynomials in $s$, so their coefficients converge as well. Reading off the linear term as in \cref{eq:metric expansion} we get
\eql{\label{eq:Euler variation}
 &\left.\frac{\dif}{\dif s}\mu G(Y_i^\varphi+sM_\psi,Y_i^\varphi+sM_\psi)\right|_{s=0}\notag\\
 &\qquad=4\lim_{n\to\infty}\frac1{N|\Lambda_n|}
 \sum_{a\in\Lambda_n\times\{1,\ldots,N\}}\psi_a (b_i^{\varphi_i})_a.
}

The bound on the corrections in \cref{eq:regularized corrector} deteriorates as $\epsilon\downarrow0$. As we shall see in \cref{sec:nonattainment}, a bounded minimizer may indeed fail to exist. Suppose for the moment that we have found one and use the corresponding coordinate both to couple the electric field and to measure the current. By \cref{eq:current on ground} applied to $Y_i^\varphi$ and \cref{eq:minimality condition} the corrected current applied to $\Omega_n$ tends to zero in norm. Its autocorrelation therefore has limit zero at every fixed time, and the entire spectral term drops out of the response. Thus for $t>0$,
\eq{
 \sigma^{H_\flat,Y^\varphi}_{ii}(t)
 =\mu q_{\mathrm{pair}}^2G(Y_i^\varphi,Y_i^\varphi)
 =\calD^{H_\flat}_{ii}.
}
Subtracting the equations for two bounded minimizers we see that their difference $\psi$ satisfies
\eq{
 \lim_{n\to\infty}\frac1{N|\Lambda_n|}
 \sum_{a\in\Lambda_n\times\{1,\ldots,N\}}
 \left|\bigl(\br{H_\flat+\mu\nu\Id}\psi\bigr)_a\right|^2=0.
}

What if we make a correction which does not minimize the metric? To compute the response at a given time we shall once again need a limit of current correlations. We shall see that the resulting change in the response disappears upon averaging in time.

\begin{prop}[Bounded polarization invariance]\label{prop:polarization}
Under the hypotheses of \cref{thm:minimal metric} let $\varphi_i$ be a bounded real correction for which $G(Y_i^\varphi,Y_i^\varphi)$ exists. Suppose also that the limit in \cref{ass:coherent limit} exists for $j=i$ with $X_i$ replaced by $Y_i^\varphi$. Then using $Y_i^\varphi$ both in the coupling to the field and in the current gives
\eq{
 \calD^{H_\flat,Y^\varphi}_{ii}=\calD^{H_\flat}_{ii}.
}
\end{prop}
\begin{proof}
By \cref{lem:energy bound} applied to the corrected coordinate,
\eql{\label{eq:corrected relaxation}
 r_i[\varphi_i]:=\lim_{\epsilon\downarrow0}\lim_{n\to\infty}
 \ip{b_{i,n}^{\varphi_i}}{S_\epsilon b_{i,n}^{\varphi_i}}<\infty,
 \qquad S_\epsilon=(L+\epsilon\Id)^{-1}.
}
Let us now retain the square in \cref{eq:box square}. Since
$\norm{\epsilon S_\epsilon^{1/2}p_n}\le\sqrt\epsilon\norm{\varphi_i}_\infty$,
the upper limit in $n$ of the absolute change in the squared norm upon omitting $\epsilon p_n$ is bounded by
\eq{
 2\sqrt{\epsilon r_i[\varphi_i]}\,\norm{\varphi_i}_\infty
 +\epsilon\norm{\varphi_i}_\infty^2.
}
Hence, taking $n\to\infty$ and then $\epsilon\downarrow0$, we obtain
\eql{\label{eq:completed square}
 \mu G(Y_i^\varphi,Y_i^\varphi)
 =\frac{\calD^{H_\flat}_{ii}}{q_{\mathrm{pair}}^2}+2r_i[\varphi_i].
}
The last term is precisely what we subtract from the left hand side in computing $\calD^{H_\flat,Y^\varphi}_{ii}/q_{\mathrm{pair}}^2$ by \cref{thm:response}.
\end{proof}

So far we have varied one coordinate at a time. Can we approach the infima in all directions simultaneously? Choose $\varphi_{i,\epsilon}$ as in \cref{eq:regularized corrector} with the same $\epsilon$ for all $i$. Since the current function for $X_i+X_j$ is $b_i+b_j$, the correction prescribed by \cref{eq:regularized corrector} for this sum is just $\varphi_{i,\epsilon}+\varphi_{j,\epsilon}$. Applying the proof of \cref{thm:minimal metric} in these three directions and polarizing, we find that the mixed metric entries exist for each $\epsilon>0$ and
\eq{
 \lim_{\epsilon\downarrow0}\mu G(Y_i^{\varphi_\epsilon},Y_j^{\varphi_\epsilon})
 =\frac{\calD^{H_\flat}_{ij}}{q_{\mathrm{pair}}^2}.
}
In two dimensions the mixed metric entry gives the real part of the corresponding entry of the quantum geometric tensor up to the factor $N/2$. Its imaginary part has a limit by \cref{eq:qgt chern invariance}. Thus the full entry exists at each fixed $\epsilon$.

The Chern numbers of the two spin sectors add up to zero. What can we nevertheless infer about the motion of the pair from the Chern number of one of them? Were we to use only the trace bound in \cref{cor:qgt chern bounds}, we would leave open the possibility that the pair conducts in just one direction.

\begin{thm}[Topological lower bound on the Drude tensor]\label{thm:topological Drude bound}
Let $d=2$ and suppose that \cref{ass:local UPC,ass:coherent limit,ass:trace limits} hold. Then
\eql{\label{eq:Drude determinant bound}
 \det\calD^{H_\flat}
 \geq\left(\frac{\mu q_{\mathrm{pair}}^2}{2\pi N}\operatorname{Chern}(P)\right)^2.
}
In particular, if $\operatorname{Chern}(P)\ne0$, the longitudinal Drude coefficient is strictly positive in every direction, even if the infimum in \cref{eq:minimal metric theorem} is not attained.
\end{thm}
\begin{proof}
Writing $G_\epsilon:=\bigl(G(Y_i^{\varphi_\epsilon},Y_j^{\varphi_\epsilon})\bigr)_{i,j=1}^2$, we have just seen that
\eq{
 \calD^{H_\flat}=\lim_{\epsilon\downarrow0}\mu q_{\mathrm{pair}}^2 G_\epsilon.
}
By \cref{prop:qgt coordinate corrections} the Chern number entering \cref{eq:qgt chern bounds} is the same for all $\epsilon>0$. Recalling the factor $2/N$ in \cref{eq:qgt corrected normalization}, we thus have
\eq{
 \det G_\epsilon
 \geq\left(\frac{2}{N}\right)^2\frac{\operatorname{Chern}(P)^2}{16\pi^2}.
}
Multiplying by $\mu^2 q_{\mathrm{pair}}^4$ and taking $\epsilon\downarrow0$ gives \cref{eq:Drude determinant bound}. Since $\calD^{H_\flat}$ is positive semidefinite by \cref{thm:response}, a nonzero determinant implies positive definiteness.
\end{proof}

Comparing the arithmetic and geometric means of the two eigenvalues we obtain, in particular,
\eql{\label{eq:bulk Drude bound}
 \operatorname{tr}_{\RR^2}\calD^{H_\flat}
 \geq\frac{\mu q_{\mathrm{pair}}^2}{\pi N}|\operatorname{Chern}(P)|.
}

\subsection{Examples without a bounded minimizer}\label{sec:nonattainment}
Suppose the pair can hop only within finite intervals. Since the metric involves differences of coordinates across bonds, we could make it vanish by taking the corrected coordinate to be constant on each interval, say equal to its left endpoint. If the intervals are arbitrarily long, this requires an unbounded correction. On the other hand, if long intervals are rare we lose very little by leaving the coordinate unchanged on them. Let us implement this idea with a finite-range projection.

\begin{example}[Failure of a bounded minimizing correction]
\label{example:block nonattainment}
Take $\calH$ with $d=1$, $N=2$ and $i=1$, and drop the index on the single correction $\varphi$, so that $Y_1^\varphi=X_1+M_\varphi$. A convenient way of producing the desired partition of $\ZZ$ into finite intervals is to cut each bond independently with probability $1/2$. We shall fix a realization below. Almost surely the number of intervals of length $\ell$ per lattice site converges to
\[
 \rho_\ell=2^{-\ell-1},
 \qquad
 \sum_{\ell>\ell_0}\ell\rho_\ell=\frac{\ell_0+2}{2^{\ell_0+1}}.
\]
The second equality gives the asymptotic fraction of sites belonging to intervals longer than $\ell_0$.

We need to connect the two ends of each interval by hops of bounded range, while retaining both the projection property and uniform pairing. To this end, on $B=\{r,\ldots,r+\ell-1\}$ let $U_{0,B}$ be the direct sum of rotations by $\pi/4$ on the successive pairs $(r,r+1),(r+2,r+3),\ldots$, leaving an unpaired endpoint fixed. Do the same for $U_{1,B}$ with the pairing shifted by one, i.e., on $(r+1,r+2),(r+3,r+4),\ldots$. Put
\[
 O_B=U_{0,B}U_{1,B},\qquad O=\bigoplus_B O_B,
 \qquad P=\frac12\begin{pmatrix}\Id&O\\ O^*&\Id\end{pmatrix}.
\]
Here the matrix refers to the two orbitals. By orthogonality of $O$ we have $P=P^*=P^2$ and by construction
\[
 P_{n\alpha,n\alpha}=\frac12,
 \qquad P_{n\alpha,m\beta}=0\quad\text{if }|n-m|>2.
\]
Thus $H_0=\Id-P$ has an isolated flat band at zero and satisfies uniform pairing with $\nu=1/2$.

The connected components of the graph with weights $|P_{n\alpha,m\beta}|^2$ are precisely $B\times\{1,2\}$. Indeed $(O_B)_{nn}$ and $(O_B)_{n,n+1}$ have absolute square at least $1/4$ whenever their indices lie in the interval. We can thus change orbitals at a given site and pass from the first orbital to the second at the next site, using edges of weight at least $1/16$.

Given a cutoff $\ell_0\ge1$, let us make the coordinate constant on each interval of length at most that cutoff. We shall use the same correction for both orbitals at a site, setting
\[
 \varphi^{(\ell_0)}_{n,\alpha}=
 \begin{cases}r-n,&n\in B=[r,r+\ell-1],\quad\ell\le\ell_0,\\
 0,&|B|>\ell_0.
 \end{cases}
\]
so that $\varphi^{(\ell_0)}\in\ell^\infty(\ZZ\times\{1,2\};\RR)$ with supremum norm at most $\ell_0-1$.

Fix a realization for which the interval frequencies and the ordinary box limits in the current and metric formulas exist. This is possible with probability one since the coefficients of $P$, the corrections $\varphi^{(\ell_0)}$ and their translates are bounded measurable functions of the cuts. The ergodic theorem applies simultaneously to the countably many finite sums and products in the kernel expressions. Polynomial approximation of the dynamics and regularized resolvents gives the requisite limits, first at rational parameters and then by norm continuity at every fixed parameter.

Now $y^{(\ell_0)}_{n,\alpha}=n+\varphi^{(\ell_0)}_{n,\alpha}$, the function by which $Y_1^{\varphi^{(\ell_0)}}$ multiplies, is constant on every interval of length at most $\ell_0$. Only the longer intervals contribute to the metric, and there the coordinate is still $n$. Since the hopping range is at most two and $\sum_b |P_{ab}|^2=1/2$, the sum of the weighted squared differences at each such vertex is at most $2$. Recalling the normalization of $G$ per orbital in \cref{eq:qgt corrected normalization} we get
\begin{align*}
 0\le G\bigl(Y_1^{\varphi^{(\ell_0)}},Y_1^{\varphi^{(\ell_0)}}\bigr)
 &\le 2\sum_{\ell>\ell_0}\ell\rho_\ell\\
 &=\frac{\ell_0+2}{2^{\ell_0}}\longrightarrow0.
\end{align*}
Consequently,
\[
 \inf_\varphi G(Y_1^\varphi,Y_1^\varphi)=0,
\]
where the infimum is over bounded real corrections for which the metric limit exists.

Could some bounded correction, possibly different for the two orbitals, achieve this value? Given $\varphi\in\ell^\infty(\ZZ\times\{1,2\};\RR)$ with $\norm\varphi_\infty\le M$, write $y_{n,\alpha}=n+\varphi_{n,\alpha}$ and fix just one integer $\ell>2M+1$. On every interval $B=[r,r+\ell-1]$ of length $\ell$ the two ends remain separated, since
\[
 y_{r+\ell-1,1}-y_{r,1}\ge\ell-1-2M>0.
\]
Telescope this difference along the path
\[
 (r,1),(r+1,2),(r+1,1),(r+2,2),(r+2,1),\ldots,
 (r+\ell-1,2),(r+\ell-1,1)
\]
of $2(\ell-1)$ edges, each of weight at least $1/16$. By Cauchy--Schwarz, counting both orientations of each edge,
\[
 \sum_{u,v\in B\times\{1,2\}}|P_{uv}|^2(y_u-y_v)^2
 \ge\frac{(\ell-1-2M)^2}{16(\ell-1)}.
\]
Since even this one length occurs with positive density, we find
\[
 G(Y_1^\varphi,Y_1^\varphi)\ge
 \frac{\rho_\ell(\ell-1-2M)^2}{32(\ell-1)}>0.
\]
In fact this estimate holds for the lower limit of the finite-volume metric for every $\varphi\in\ell^\infty(\ZZ\times\{1,2\};\RR)$. Thus no bounded correction attains the infimum. In particular no bounded correction can satisfy \cref{eq:minimality condition}.
\end{example}

\begin{rem}\label{rem:unbounded block corrector}
If we dispense with the cutoff altogether, the resulting correction $\varphi:\ZZ\times\{1,2\}\to\RR$, given by $\varphi_{n,\alpha}=\min B-n$ for $n\in B$, solves the harmonic-coordinate equation pointwise. Though unbounded, it has finite box mean square since
\[
 \lim_{n\to\infty}\frac1{2|\Lambda_n|}
 \sum_{a\in\Lambda_n\times\{1,2\}}|\varphi_a|^2
 =\sum_{\ell\ge1}\rho_\ell\sum_{j=0}^{\ell-1}j^2<\infty.
\]
The bounded cutoffs $\varphi^{(\ell_0)}$ converge to it in box mean square as $\ell_0\to\infty$. In this example the pair graph is reducible, all its connected components being finite, and we have $\calD^{H_\flat}=0$ even though $G(X_1,X_1)>0$.
\end{rem}

One might attribute the failure of attainment to the vanishing of the Drude coefficient. By taking a direct sum with a periodic Chern projection we can separate these two issues, albeit still with a reducible pair graph.

\begin{example}[Nonattainment with a nonzero spin Chern number]
\label{example:chern nonattainment}
We shall use the periodic two-orbital projection $P_{\mathrm C}$ constructed below in \cref{eq:chern concrete projection}. It is exponentially localized, has diagonal $1/2$ and $\operatorname{Chern}(P_{\mathrm C})=1$. For the other summand repeat the projection $P_{\mathrm b}$ of the preceding example on each horizontal row of $\ZZ^2$, with the very same partition on every row, i.e.,
\eq{
 (P_{\mathrm d})_{(n,m),\alpha;(n',m'),\beta}
 =(P_{\mathrm b})_{n\alpha,n'\beta}\,\delta_{mm'}.
}
We can thus arrange for uniform pairing in the direct sum by taking
\eql{\label{eq:chern nonattainment projection}
 P=P_{\mathrm C}\oplus P_{\mathrm d}
 \quad\text{on }\calH,\qquad d=2,\quad N=4.
}
The resulting projection is exponentially localized and has diagonal $1/2$. We again take $H_0=\Id-P$, with a flat band at zero separated by a gap of one, and $\overline P$ for the time-reversed spin sector.

For the first coordinate take a correction depending only on the orbital in the Chern block, i.e., $(\varphi_1)_{x,\alpha}=c_\alpha$ with $c\in\RR^2$, and in the other block repeat the preceding bounded cutoffs on every row. The ordinary limits over squares exist by periodicity in the first block and by the one-dimensional limits in the second. The same reasoning gives the uncorrected current and geometric limits.

Since the second summand has no hopping in the vertical direction, $[X_2,P_{\mathrm d}]=0$ and hence by additivity of the trace per cell
\eq{
 \operatorname{Chern}(P)=4\pi\Im{Q_P(\delta_{X_1}(P),\delta_{X_2}(P))}
     =\operatorname{Chern}(P_{\mathrm C})+\operatorname{Chern}(P_{\mathrm d})=1.
}
In fact the Chern density of the second summand vanishes identically. For spin down the Chern number is $-1$.

In adding the metrics we have to take account of the normalization. Write $G_{\mathrm C}$ and $G_{\mathrm d}$ for the forms normalized per orbital in the respective two-orbital spaces and $Y_{i,\mathrm C}^\varphi$, $Y_{i,\mathrm d}^\varphi$ for the restrictions of $Y_i^\varphi$ to the two blocks, with corrections $\varphi_{i,\mathrm C}$ and $\varphi_{i,\mathrm d}$. Whenever the separate limits exist we have
\eql{\label{eq:chern direct sum metric}
 G(Y_1^\varphi,Y_1^\varphi)
 &=\frac12G_{\mathrm C}(Y_{1,\mathrm C}^\varphi,Y_{1,\mathrm C}^\varphi)\notag\\
 &\quad+\frac12G_{\mathrm d}(Y_{1,\mathrm d}^\varphi,Y_{1,\mathrm d}^\varphi).
}
The decomposition holds already in each finite box. Thus we may use lower limits for the two summands whenever we know only that the full metric has a limit.

Let $g_{\mathrm C}$ be the minimum in the Chern block over corrections depending only on the orbital. Using a minimizer provided by \cref{prop:periodic attainment} in this block and the bounded cutoffs in the other we approach $g_{\mathrm C}/2$. The point of \cref{prop:periodic attainment} here is that even by varying the correction from cell to cell we cannot lower the contribution of the Chern block. In the other block, if $\norm{\varphi_{1,\mathrm d}}_\infty\le M$ and $\ell>2M+1$, the path argument on each row gives
\eq{
 G_{\mathrm d}(Y_{1,\mathrm d}^\varphi,Y_{1,\mathrm d}^\varphi)
 \ge\frac{\rho_\ell(\ell-1-2M)^2}{32(\ell-1)}>0.
}
Even if the correction varies from row to row the bound is uniform in the row, so it survives the lower limit over squares. Hence
\eq{
 \inf_{\varphi_1} G(Y_1^\varphi,Y_1^\varphi)
 =\frac12g_{\mathrm C},
 \qquad
 G(Y_1^\varphi,Y_1^\varphi)>\frac12g_{\mathrm C}.
}
The strict inequality holds for each bounded real correction for which the metric limit exists.

It remains to see that $g_{\mathrm C}>0$. Choose periodic minimizers $\varphi_*=(\varphi_{1,*},\varphi_{2,*})$ for both directions in the Chern block and denote the corresponding tensor by $Q_{P_{\mathrm C}}^{\min}$ with the convention of \cref{eq:qgt derivation tensor}. There are two orbitals in this block, so that by \cref{eq:qgt corrected normalization} we have $G_{\mathrm C}=\Re Q_{P_{\mathrm C}}$ on these directions. Recalling invariance of the Chern pairing under bounded coordinate corrections we obtain
\eq{
 \Re{(Q_{P_{\mathrm C}}^{\min})_{ij}}
 &=G_{\mathrm C}(Y_{i,\mathrm C}^{\varphi_*},Y_{j,\mathrm C}^{\varphi_*}),\\
 \Im{(Q_{P_{\mathrm C}}^{\min})_{12}}&=\frac1{4\pi}.
}
By positivity of the tensor,
\eq{
 \det\bigl(G_{\mathrm C}(Y_{i,\mathrm C}^{\varphi_*},Y_{j,\mathrm C}^{\varphi_*})\bigr)_{i,j=1}^2
 \ge\frac1{16\pi^2}>0,
}
so that $g_{\mathrm C}=G_{\mathrm C}(Y_{1,\mathrm C}^{\varphi_*},Y_{1,\mathrm C}^{\varphi_*})>0$. Thus for this reducible graph the full $11$ Drude coefficient is strictly positive even though no bounded correction minimizes the metric.
\end{example}

\subsection{The effect of projection on the Drude tensor}\label{sec:microscopic}
Let us return to the question raised in \cref{rem:microscopic}. Suppose that the one-electron Hamiltonian has just two energies,
\eql{\label{eq:two flat bands}
 H_0=\Delta P^\perp,\qquad \Delta>0.
}
How does the Drude tensor of the pair depend on the separation $\Delta$ of the two bands?

In the auxiliary problem we gave all on-site pairs equal amplitudes. How should we choose the two-electron state before projection? If $\mathfrak{H}\Psi=-u\Psi$ with $u>0$, then, writing $f=\iota^*\Psi$ for the on-site amplitudes, we have
\eq{
 \Psi=\mu(\mathfrak{H}_0+u)^{-1}\iota f,\qquad
 f=\mu\iota^*(\mathfrak{H}_0+u)^{-1}\iota f.
}
Let us try $f=\mathbf{1}$ in the second equation, in the same sense as in \cref{sec:bulk}. The free two-electron energies are $0,\Delta,2\Delta$, according as neither, one or both of the electrons occupy the upper band. Upon compression by $\iota$ the corresponding spectral projections have row sums $\nu,0,1-\nu$, respectively, as we verify in \cref{app:microscopic}. Thus the second equation holds pointwise for $f=\mathbf{1}$ precisely when
\eql{\label{eq:two band binding}
 1=\mu\left(\frac{\nu}{u}+\frac{1-\nu}{2\Delta+u}\right).
}
With $u$ the unique positive solution let us therefore put
\eql{\label{eq:microscopic state}
 \Phi_n=(\mathfrak{H}_0+u)^{-1}\iota\Omega_n,\qquad
 \Psi_n=\frac{\Phi_n}{\norm{\Phi_n}}.
}
Since $\mathfrak{P}\Phi_n=u^{-1}A\Omega_n$, projecting and normalizing gives precisely the state $A\Omega_n/\norm{A\Omega_n}$ used in \cref{sec:projected response}.

In the full problem we couple the field to the center of mass $\mathfrak{X}_i$ of \cref{eq:physical COM}, and in the projected problem to $\mathfrak{T}_i=\mathfrak{P}\mathfrak{X}_i\mathfrak{P}$. In each case we use the same position in defining the current and take the box limit before the Cesàro average, cf.\ \cref{eq:Kubo,eq:Drude definition}. We denote the resulting symmetric tensors, obtained by polarizing the longitudinal coefficients, by $\operatorname{Sym}\calD^{\mathfrak{H},\mathfrak{X}}$ and $\operatorname{Sym}\calD^{\mathfrak{H}_\flat,\mathfrak{T}}$, respectively.

\begin{prop}[Drude tensor for two flat bands]\label{prop:microscopic Drude}
Assume \cref{eq:two flat bands} and \cref{ass:local UPC,ass:coherent limit,ass:trace limits}. Then $\min\sigma(\mathfrak{H})=-u$ and $(\Psi_n)_n$ is a singular Weyl sequence at $-u$. For the states specified above,
\eql{\label{eq:microscopic Drude}
 \operatorname{Sym}\calD^{\mathfrak{H},\mathfrak{X}}
 =\frac{2\Delta^2}{(\Delta+u)(2\Delta+2u-\mu)}
 \operatorname{Sym}\calD^{\mathfrak{H}_\flat,\mathfrak{T}}.
}
\end{prop}

In particular, for $\nu=1/2$, as in \cref{sec:disorder}, the factor in \cref{eq:microscopic Drude} reduces to
\eq{
 1-\frac{\mu}{\sqrt{4\Delta^2+\mu^2}}.
}
Thus at weak coupling the relative correction tends to zero. At strong coupling, by \cref{eq:projected Drude}, the same minimal metric still enters the answer, with $\mu$ replaced to leading order by $2\Delta^2/\mu$.

The calculation in \cref{app:microscopic} relates the response of $\mathfrak{H}$ directly to that of the auxiliary operator $H_\flat$. It remains to compare the latter with the response of $\mathfrak{H}_\flat$.

\subsection{Reversing projections and the projected response}\label{sec:projected response}
Let us return to the question raised in \cref{sec:bulk}. By \cref{prop:intertwining} we may evolve the amplitudes of an on-site pair and project afterwards. Can we also couple the electric field to the position of the on-site pair before projecting?

On $\calH_{\mathrm p}:=\im\mathfrak{P}$ we use the compressed center of mass $\mathfrak{T}_i=\mathfrak{P}\mathfrak{X}_i\mathfrak{P}$ both in the coupling to the field and in defining the current. As in \cref{eq:projected evolution} we project the initial state and normalize, i.e., put
\eql{\label{eq:physical density matrices}
 u_n=\frac{A\Omega_n}{\norm{A\Omega_n}},\qquad
 \mathfrak{R}_n=u_n\otimes u_n^*
 =\frac{AR_nA^*}{\tr(AR_nA^*)}.
}
Indeed, writing $L=H_\flat+\mu\nu\Id$ and $\mathfrak{L}=\mathfrak{H}_\flat+\mu\nu\Id$, we have
\eq{
 A^*A=\nu\Id-L/\mu,\qquad
 \mathfrak{L}A=AL,
}
so that $\norm{A\Omega_n}^2\to\nu$ and $\mathfrak{L}u_n\to0$ by \cref{eq:approximate ground}.

\begin{thm}[Drude weight of the projected two-electron system]\label{thm:projected Drude}
Suppose that \cref{ass:local UPC,ass:coherent limit,ass:trace limits} hold. Then the longitudinal response of the projected two-electron system in the states \cref{eq:physical density matrices} has a thermodynamic limit at each fixed time. Its Cesàro average agrees in every direction with that of the auxiliary pair Hamiltonian. In particular,
\eql{\label{eq:projected Drude}
 \calD^{\mathfrak{H}_\flat,\mathfrak{T}}_{ii}
 =\calD^{H_\flat}_{ii}
 =\mu q_{\mathrm{pair}}^2\inf_{\varphi_i}G(Y_i^\varphi,Y_i^\varphi),
}
with the infimum as in \cref{thm:minimal metric}.
\end{thm}

\begin{proof}
Fix a direction $\xi\in\RR^d$. Write $X$ for multiplication by $\xi\cdot x$ on its natural domain, $\mathfrak{X}$ for the corresponding component of the center of mass and $\mathfrak{T}=\mathfrak{P}\mathfrak{X}\mathfrak{P}$ on $\calH_{\mathrm p}$. Denote by $\sigma_{\mathrm a}(t)$ and $\sigma_{\mathrm p}(t)$ the responses of \cref{eq:Kubo} in this direction for $(H_\flat,X,R_n)$ and $(\mathfrak{H}_\flat,\mathfrak{T},\mathfrak{R}_n)$, respectively. We shall compute their difference at time $t$.

The difficulty is that $\mathfrak{T}A-AX$ need not vanish. On which vectors do we actually need to compare the positions? Recall that to compute the current correlation it sufficed to apply the current to $\Omega_n$. Let us therefore see what becomes of the difference on this vector.

Denote by $\mathfrak{E}_j$ the projection onto the space in which exactly $j$ electrons are outside the flat band, i.e., the spectral projection of $d\Gamma_2(\Id-\widetilde P)$ at $j$, $j=0,1,2$. Thus $\mathfrak{E}_0=\mathfrak{P}$. Since $2\mathfrak{P}+\mathfrak{E}_1$ counts the electrons in the flat band, its compression to on-site pairs is diagonal with entries $2P_{aa}=2\nu$. Consequently
\eql{\label{eq:one outside}
 \iota^*\mathfrak{E}_1\iota=2(\nu\Id-A^*A)=\frac2\mu L,\qquad
 \norm{\mathfrak{E}_1\iota\Omega_n}^2
 =\frac2\mu\ip{\Omega_n}{L\Omega_n}\longrightarrow0.
}
Each of the two terms in the center of mass acts on just one electron, whence $\mathfrak{P}\mathfrak{X}\mathfrak{E}_2=0$. Moreover $\mathfrak{P}\mathfrak{X}\mathfrak{E}_1=-\mathfrak{P}[\mathfrak{X},\mathfrak{P}]\mathfrak{E}_1$ is bounded by locality. Recalling $\mathfrak{X}\iota=\iota X$ we thus find
\eql{\label{eq:positions on boxes}
 (\mathfrak{T}A-AX)\Omega_n
 =-\mathfrak{P}\mathfrak{X}\mathfrak{E}_1\iota\Omega_n\longrightarrow0.
}

To compute the commutators on the two spaces at once, put
\eql{\label{eq:factorization-relative-orbit}
 A(s)=e^{\ii s\mathfrak{T}}Ae^{-\ii sX}.
}
Here $\mathfrak{T}$ is self-adjoint on $\calH_{\mathrm p}\cap\operatorname{Dom}(\mathfrak{X})$. Indeed, deleting the off-diagonal blocks of $\mathfrak{X}$ w.r.t.\ $\mathfrak{P}$ amounts to a bounded self-adjoint perturbation by the commutator estimate just used. The subspace $\calH_{\mathrm p}$ reduces the resulting operator.

The map $s\mapsto A(s)$ is smooth in norm. To see this, observe that for $C=\mathfrak{P}\mathfrak{B}\iota$ we have on $\operatorname{Dom}(X)$
\eq{
 \mathfrak{T}C-CX=\mathfrak{P}[\mathfrak{X},\mathfrak{P}\mathfrak{B}]\iota
}
whenever the bounded operator $\mathfrak{B}$ preserves $\operatorname{Dom}(\mathfrak{X})$. Starting with $\mathfrak{B}=\Id$, we may iterate this calculation since all successive commutators of $\mathfrak{P}$ with $\mathfrak{X}$ are bounded by locality. At each step the next bounded commutator gives norm continuity of the conjugated operator by integration. In particular $A'\Omega_n=o(1)$ by \cref{eq:positions on boxes}, where primes denote derivatives at zero.

By construction,
\eq{
 e^{\ii sX}H_\flat e^{-\ii sX}&=-\mu A(s)^*A(s),\\
 e^{\ii s\mathfrak{T}}\mathfrak{H}_\flat e^{-\ii s\mathfrak{T}}&=-\mu A(s)A(s)^*.
}
The derivation of \cref{eq:linear response} thus applies also to the coupling $-\lambda q_{\mathrm{pair}}E(t)\mathfrak{T}$ with scalar field profile $E$. Differentiating the two factorizations once and using $A^*u_n=\sqrt\nu\,\Omega_n+o(1)$, we get
\eq{
 v_n:=H_\flat'\Omega_n&=-\mu\sqrt\nu\,(A')^*u_n+o(1),\\
 \mathfrak{H}_\flat'u_n&=-\mu A(A')^*u_n+o(1)
 =\frac1{\sqrt\nu}Av_n+o(1).
}
Up to the factor $-q_{\mathrm{pair}}$ these are the two currents applied to the respective initial states.

Let $\rho$ be the weak limit of the spectral measures of $L$ in $v_n$. It exists by \cref{eq:current on ground,eq:current spectral limits}, since $v_n=-\ii\sum_i\xi_i b_{i,n}+o(1)$. For every continuous $f$ on $[0,\mu\nu]$, intertwining gives
\eq{
 \ip{\mathfrak{H}_\flat'u_n}{f(\mathfrak{L})\mathfrak{H}_\flat'u_n}
 &=\frac1\nu\ip{v_n}{A^*A f(L)v_n}+o(1)\\
 &\longrightarrow\int\br{1-\frac{\lambda}{\mu\nu}}f(\lambda)\,\dif\rho(\lambda).
}
In particular, the projected current has no limiting spectral weight at $\lambda=\mu\nu$, i.e., at zero energy of $\mathfrak{H}_\flat$. How does the factor $1-\lambda/(\mu\nu)$ affect the response? We still have to compare the initial values. Differentiating the two factorizations a second time we find
\eq{
 \ip{\Omega_n}{H_\flat''\Omega_n}
 &=-2\mu\Re{\ip{A\Omega_n}{A''\Omega_n}}+o(1),\\
 \ip{u_n}{\mathfrak{H}_\flat''u_n}
 &=-2\mu\Re{\ip{A\Omega_n}{A''\Omega_n}}
   -2\mu\norm{(A')^*u_n}^2+o(1).
}
Here we have used $A'\Omega_n\to0$ in the first line and $A^*u_n=\sqrt\nu\,\Omega_n+o(1)$ in the second. Subtracting and recalling the formula for $v_n$ we obtain
\eq{
 \lim_{n\to\infty}\br{\ip{u_n}{\mathfrak{H}_\flat''u_n}
  -\ip{\Omega_n}{H_\flat''\Omega_n}}
 =-\frac2{\mu\nu}\int\dif\rho(\lambda).
}

Since $\mathfrak{L}u_n\to0$, we may drop the outer time evolution in \cref{eq:Duhamel derivation} at each fixed time just as in the proof of \cref{thm:response}. In the spectral term of \cref{eq:response formula} we now integrate $(1-\cos(t\lambda))/\lambda$ against $\br{1-\lambda/(\mu\nu)}\dif\rho(\lambda)$ in place of $\dif\rho(\lambda)$. Together with the change in initial value this gives existence of $\sigma_{\mathrm p}(t)$ and, for $t\ge0$,
\eql{\label{eq:projected transient}
 \sigma_{\mathrm p}(t)-\sigma_{\mathrm a}(t)
 &=-\frac{2q_{\mathrm{pair}}^2}{\mu\nu}
 \left(\int\dif\rho(\lambda)-\int(1-\cos(t\lambda))\,\dif\rho(\lambda)\right)\notag\\
 &=-\frac{2q_{\mathrm{pair}}^2}{\mu\nu}\int\cos(t\lambda)\,\dif\rho(\lambda).
}
But $\rho$ has no atom at zero by \cref{lem:energy bound}. The Cesàro average of the last integral therefore vanishes by dominated convergence. This proves equality in every direction and hence, by polarization, equality of the symmetric tensors. The last equality in \cref{eq:projected Drude} is \cref{thm:minimal metric}.
\end{proof}

Throughout this comparison we used only the projection onto the flat band. The energies of the remaining one-electron states enter when we pass to the full Hamiltonian in \cref{app:microscopic}.

\section{The translation-invariant case}\label{sec:periodic}
\subsection{The periodic description}
\label{sec:Bloch tensor}\label{app:bloch}\label{sec:bloch metric}
Suppose now that $P$ commutes with translations. Since a translation
changes $X_i$ by an additive constant, the tangent vector $\ii[X_i,P]$
of \cref{sec:qgt} also commutes with translations. How is its symbol
related to the Bloch projection $\hat P(k)$, and what becomes of the
trace per unit volume in \cref{eq:qgt derivation tensor}?

\begin{lem}\label{prop:qgt periodic}
    Let $\TT^d=\RR^d/(2\pi\ZZ)^d$ be equipped with normalized Haar measure $\dif^dk/(2\pi)^d$.
    Suppose that $P$ satisfies \cref{ass:qgt locality} and is translation invariant, i.e.,
    \eql{
     P_{x,y}=P_{x+z,y+z}\qquad(x,y,z\in\ZZ^d)
    }
    in the position basis of $\ell^2(\ZZ^d)$. Then the unitary Fourier series
    \eql{
     \calF:\ell^2(\ZZ^d)\to L^2(\TT^d)
    }
    partially diagonalizes $P$. More precisely, there exists a real analytic symbol
    \eql{
     \hat P:\TT^d\to\Mat_N(\CC)
    }
    such that
    \eql{
     \calF P\calF^\ast=M_{\hat P},
    }
    where $\calF$ acts componentwise on the internal factor $\CC^N$ and $M_f$ is multiplication by $f$.

    For $i,j\in\{1,\ldots,d\}$ put
    \eql{
     q_{ij}(k):=\tr_{\CC^N}\br{
       \hat P(k)\br{\partial_{k_i}\hat P(k)}
       \br{\partial_{k_j}\hat P(k)}
      },
     \qquad
     g_{ij}(k):=\Re{q_{ij}(k)}.
    }
    Then
    \eql{\label{eq:Bloch QGT}
     Q_P(\delta_{X_i}(P),\delta_{X_j}(P))
     =\frac1{(2\pi)^d}\int_{\TT^d}q_{ij}(k)\,\dif^dk.
    }

    Let $r:=\operatorname{rank}\hat P(k)$, which is independent of $k$. The $d\times d$ matrix $g(k):=(g_{ij}(k))_{i,j=1}^d$ is the pullback of the canonical K\"ahler metric on the complex Grassmannian $\Gras{r}{\CC^N}$ under $k\mapsto\im\hat P(k)$, with normalization
    \eql{
     g_{ij}(k)=\frac12\tr_{\CC^N}\br{
       \br{\partial_{k_i}\hat P(k)}
       \br{\partial_{k_j}\hat P(k)}
      }.
    }
    This pullback is positive semidefinite. It is positive definite at $k$ precisely when the differential of $k\mapsto\im\hat P(k)$ is injective.

    The canonical metric on the Grassmannian is also called its Fubini--Study metric: it is the pullback of the projective Fubini--Study metric through the Pl\"ucker embedding
    \eql{
     \Gras{r}{\CC^N}
     \longrightarrow
     \mathbb{P}\br{\bigwedge\nolimits^r\CC^N},
     \qquad
     E\longmapsto\bigwedge\nolimits^r E.
    }
    When $r=1$, this recovers the Fubini--Study metric on $\CC\mathrm{P}^{N-1}$.

    For $r\geq1$, the normalized projections $\rho(k):=\hat P(k)/r$ are density matrices. With the standard Bures normalization, the pullback of the Bures metric under $k\mapsto\rho(k)$ is
    \eql{
     g^{\mathrm{Bures}}_{ij}(k)
     =\frac1{2r}\tr_{\CC^N}\br{
       \br{\partial_{k_i}\hat P(k)}
       \br{\partial_{k_j}\hat P(k)}
      }
     =\frac1r\,g_{ij}(k).
    }
\end{lem}
\begin{proof}
    We use the Fourier convention
    \eq{
     (\calF f)(k)=\sum_{x\in\ZZ^d}e^{-\ii k\cdot x}f_x,
    }
    initially for finitely supported $f$, and let $\calF$ act componentwise on $\CC^N$. With normalized Haar measure this extends to a unitary. Since $P_{x,y}=P_{x-y,0}$, we have
    \eq{
     (\calF Pf)(k)=\hat P(k)(\calF f)(k),
    }
    where
    \eql{\label{eq:Fourier convention}
     \hat P(k)=\sum_{z\in\ZZ^d}e^{-\ii k\cdot z}P_{z,0}.
    }
    By \cref{ass:qgt locality} the series converges absolutely and locally uniformly in a complex neighborhood of $\TT^d$. Thus $\hat P$ is real analytic and we may differentiate the series term by term. Since $P=P^\ast=P^2$, $\hat P(k)$ is an orthogonal projection for every $k$.

    Let $C$ be a bounded translation-invariant operator with symbol $\hat C$. Fourier transformation gives
    \eq{
     \ip{\delta_x\otimes e_\alpha}{C(\delta_x\otimes e_\alpha)}
     =\frac1{(2\pi)^d}\int_{\TT^d}
       \ip{e_\alpha}{\hat C(k)e_\alpha}\,\dif^dk.
    }
    This expression is independent of $x$. Summing over the spatial cutoff and the internal basis, and dividing by the number of spatial sites, therefore gives
    \eq{
     \tau(C)=\frac1{(2\pi)^d}\int_{\TT^d}
       \tr_{\CC^N}\br{\hat C(k)}\,\dif^dk.
    }
    Since $\calF X_i\calF^\ast=\ii\partial_{k_i}$ on smooth functions, we have
    \eq{
     \calF\delta_{X_i}(P)\calF^\ast
     =-M_{\partial_{k_i}\hat P}.
    }
    In particular these commutators are bounded, and
    \eq{
     \calF\br{P\delta_{X_i}(P)\delta_{X_j}(P)}\calF^\ast
     =M_{\hat P(\partial_{k_i}\hat P)(\partial_{k_j}\hat P)}.
    }
    Taking the trace per unit volume gives \cref{eq:Bloch QGT}.

    The rank $r$ is constant because $\hat P$ is continuous and $\TT^d$ is connected. Locally choose a $C^1$ orthonormal frame $V(k):\CC^r\to\CC^N$ for $\im\hat P(k)$, so that
    \eq{
     V^\ast V=\Id_r,\qquad \hat P=VV^\ast.
    }
    Differentiating $\hat PV=V$ gives
    \eq{
     (\partial_{k_i}\hat P)V
     =(\Id_N-\hat P)\partial_{k_i}V.
    }
    Consequently,
    \eq{
     q_{ij}(k)
     =\tr_{\CC^r}\br{
       (\partial_{k_i}V)^\ast
       (\Id_N-\hat P)
       \partial_{k_j}V
      }.
    }
    The real part is the canonical metric on $\Gras{r}{\CC^N}$ evaluated on the derivatives of $k\mapsto\im\hat P(k)$. Differentiating $\hat P^2=\hat P$ also shows that $\partial_{k_i}\hat P$ is off-diagonal with respect to $\hat P$. Taking the matrix trace of the product of two such derivatives gives
    \eq{
     \tr_{\CC^N}\br{
       (\partial_{k_i}\hat P)(\partial_{k_j}\hat P)
      }
     =q_{ij}(k)+q_{ji}(k)
     =2g_{ij}(k).
    }
    For $v\in\RR^d$, set
    $\dot P:=\sum_i v_i\partial_{k_i}\hat P(k)$. Then
    \eq{
     \sum_{i,j}v_i g_{ij}(k)v_j
     =\frac12\tr_{\CC^N}\br{\dot P^2}
     =\frac12\HSn{\dot P}^2.
    }
    This proves positive semidefiniteness. Under the identification of the Grassmannian with the rank-$r$ orthogonal projections, $\dot P$ is the differential of $k\mapsto\im\hat P(k)$ applied to $v$. Thus $g(k)$ is positive definite precisely when this differential is injective.

    To identify the Pl\"ucker metric, first suppose $r\geq1$. Write the local frame as $V=(u_1,\ldots,u_r)$ and form the unit vector
    \eq{
     w:=u_1\wedge\cdots\wedge u_r
     \in\bigwedge\nolimits^r\CC^N.
    }
    Its projective class is the image of $\im\hat P$ under the Pl\"ucker embedding. Put
    \eq{
     z_{i,m}:=(\Id_N-\hat P)\partial_{k_i}u_m.
    }
    Differentiating the wedge product and separating the component parallel to $w$ gives
    \eq{
     \partial_{k_i}w-w\ip{w}{\partial_{k_i}w}
     =\sum_{m=1}^r
       u_1\wedge\cdots\wedge z_{i,m}
       \wedge\cdots\wedge u_r.
    }
    Each summand is orthogonal to $w$. Summands with different replacement indices are mutually orthogonal, since every $z_{i,m}$ belongs to $(\im\hat P)^\perp$. Therefore
    \eq{
     &\ip{\partial_{k_i}w}{\partial_{k_j}w}
      -\ip{\partial_{k_i}w}{w}
       \ip{w}{\partial_{k_j}w}\\
     &\qquad
      =\sum_{m=1}^r\ip{z_{i,m}}{z_{j,m}}
      =\tr_{\CC^r}\br{
        (\partial_{k_i}V)^\ast
        (\Id_N-\hat P)
        \partial_{k_j}V
       }
      =q_{ij}(k).
    }
    Taking the real part identifies $g$ with the pullback of the projective Fubini--Study metric. For $r=1$, this is its usual expression on $\CC\mathrm{P}^{N-1}$. A change of local orthonormal frame multiplies $w$ by the determinant of a unitary matrix, so its projective class and the resulting metric are independent of the frame. When $r=0$, the projection is identically zero and the Pl\"ucker image is the constant line $\bigwedge^0\CC^N=\CC$; both pullbacks vanish.

    Finally, assume $r\geq1$ and set $\rho=\hat P/r$. In an orthonormal eigenbasis of $\rho$, the Bures quadratic form is
    \eq{
     g^{\mathrm{Bures}}_\rho(\dot\rho,\dot\rho)
     =\frac12
       \sum_{\lambda_m+\lambda_n>0}
       \frac{|\dot\rho_{mn}|^2}{\lambda_m+\lambda_n},
    }
    where $\lambda_m$ are the eigenvalues of $\rho$. These eigenvalues are $1/r$ on $\im\hat P$ and zero on its orthogonal complement. Since $\dot\rho=\dot P/r$ and $\dot P$ has only off-diagonal blocks between these two subspaces, every contributing denominator equals $1/r$. Hence
    \eq{
     g^{\mathrm{Bures}}_\rho(\dot\rho,\dot\rho)
     =\frac1{2r}\tr_{\CC^N}\br{\dot P^2}
     =\frac1r\sum_{i,j}v_i g_{ij}(k)v_j.
    }
    Polarization proves
    $g^{\mathrm{Bures}}_{ij}(k)=g_{ij}(k)/r$.
\end{proof}

With the normalization of \cref{eq:qgt corrected normalization} we obtain from \cref{prop:qgt periodic}
\eql{\label{eq:periodic G}
 G_{ij}
 &=\frac{2}{N(2\pi)^d}\int_{\TT^d}g_{ij}(k)\,\dif^dk\notag\\
 &=\frac{1}{N(2\pi)^d}\int_{\TT^d}
 \tr_{\CC^N}\br{(\partial_{k_i}\hat P(k))(\partial_{k_j}\hat P(k))}\,\dif^dk.
}
In two dimensions the imaginary part gives, with the orientation of \cref{prop:qgt chern},
\eql{\label{eq:Chern normalization}
 \operatorname{Chern}(P)&=\frac1{2\pi}\int_{\TT^2}\Omega_{12}(k)\,\dif^2k,\notag\\
 \Omega_{12}(k)&:=-\ii\tr_{\CC^N}\br{\hat P(k)[\partial_{k_1}\hat P(k),\partial_{k_2}\hat P(k)]}
 =2\Im{q_{12}(k)}.
}

How does one vary the tangent vectors in this representation? In minimizing their lengths it suffices by \cref{prop:periodic attainment} to take $\varphi_i(x,\alpha)=\varphi_{i,\alpha}$. Put $t_\alpha=(\varphi_{1,\alpha},\ldots,\varphi_{d,\alpha})$ and $T=(t_1,\ldots,t_N)$. If in the Fourier series for $f_\alpha$ we use $x+t_\alpha$ in place of $x$, we obtain
\eql{\label{eq:frame change}
 \calF_T&=M_{\hat W}^\ast\calF,\qquad
 \hat W(k)=\diag\bigl(e^{\ii k\cdot t_1},\ldots,e^{\ii k\cdot t_N}\bigr),\notag\\
 \hat P^T(k)&=\hat W(k)^\ast\hat P(k)\hat W(k).
}
With this convention it is $Y_i^\varphi$ which becomes $\ii\partial_{k_i}$, whence
\eql{\label{eq:periodic commutator}
 \calF_T\delta_{Y_i^\varphi}(P)\calF_T^\ast
 &=-M_{\partial_{k_i}\hat P^T},\notag\\
 G(Y_i^\varphi,Y_j^\varphi)&=\frac{2}{N(2\pi)^d}\int_{\TT^d}g^T_{ij}(k)\,\dif^dk,
}
where $g^T$ is computed with $\hat P^T$. For nonintegral $t_\alpha$ we regard $\hat P^T$ as a function on $\RR^d$. Translation by a reciprocal lattice vector conjugates it by a constant diagonal unitary, so the traces are still periodic. It is the frame of the ambient $\CC^N$ which we have changed. A change of basis in $\im\hat P(k)$ would of course leave $\hat P(k)$ itself unchanged. Cf.\ \cite{FruchartEtAl2014} for the choice of trivialization of the Bloch bundle.

Using the same $T$ for the two spins preserves the relation
\eql{\label{eq:Bloch time reversal}
 \hat P_\downarrow^T(k)=\overline{\hat P_\uparrow^T(-k)},
}
since $\hat W(-k)=\overline{\hat W(k)}$.

\subsection{The minimality condition in momentum space}\label{sec:periodic minimality}
How can we recognize a minimizing orbital frame $T$ from the motion of the pair? The weights $w_{\alpha\beta}(z)$ in the cell equations~\eqref{eq:cell equations} are, up to a factor, the hopping amplitudes of the pair. Differentiating with respect to momentum will supply the displacement $z_i$.

A simultaneous translation of both electrons by $z$ takes $\chi_{x,\alpha}$ to $\chi_{x+z,\alpha}$. Thus the variable $q$ dual to $x$ in the representation of \cref{sec:model} is the total momentum of the pair. By \cref{eq:weight kernel} and Parseval's identity,
\eql{\label{eq:Bloch convolution}
 (\hat H_\flat(q))_{\alpha\beta}
 &=-\mu\sum_z e^{-\ii q\cdot z}w_{\alpha\beta}(z)\notag\\
 &=-\frac{\mu}{(2\pi)^d}\int_{\TT^d}\hat P_{\alpha\beta}(k+q)
              \overline{\hat P_{\alpha\beta}(k)}\,\dif^dk.
}
The matrix $-\hat H_\flat(q)/\mu$ is the pairing Hamiltonian $h(q)$ of Huhtinen et al.~\cite{HuhtinenEtAl2022}, Eq.~(32). As in their Eq.~(33), the same convolution holds in the frame $T$ with $\hat P^T$ and
\eq{
 \hat H_\flat^T(q)=\hat W(q)^\ast \hat H_\flat(q)\hat W(q).
}
Indeed, $\hat W(k+q)=\hat W(k)\hat W(q)$, so the phases at momentum $k$ cancel in the convolution. In the sum over $z$ the only change is the replacement of $z$ in the exponential by $z+t_\alpha-t_\beta$.

In a note communicated to us privately, Gian Michele Graf~\cite{GrafPrivateCommunication} approached the minimality condition \eqref{eq:periodic minimality} below by first asking which orbital phases satisfy this multiplication law. A continuous phase for orbital $\alpha$ that is multiplicative under addition of momenta is a character of $\RR^d$. It must therefore have the form $e^{\ii k\cdot t_\alpha}$, giving precisely the orbital shifts in \cref{eq:frame change}.

Assume now also uniform pairing, cf.\ \cref{ass:local UPC}. Then $N\nu=\tau(P)=\operatorname{rank}\hat P(k)=r$. At $q=0$ we have $\hat H_\flat^T(0)=\hat H_\flat(0)$ for every $T$ and
\eql{\label{eq:periodic ground}
 \hat H_\flat(0)v_0=-\mu\nu v_0,\qquad v_0=\frac1{\sqrt N}(1,\ldots,1)^T.
}
For this use of uniform pairing see Eq.~(E10) of arXiv:2209.00007~\cite{HerzogArbeitmanEtAl2022}.
The first derivative, however, may depend on $T$. Applying it to $v_0$ we find
\eql{\label{eq:row sum derivative}
 \bigl((\partial_{q_i}\hat H_\flat^T)(0)v_0\bigr)_\alpha
 =\frac{\ii\mu}{\sqrt N}\sum_{\beta,z}w_{\alpha\beta}(z)
 (z_i+\varphi_{i,\alpha}-\varphi_{i,\beta}).
}
In our notation the condition given by Huhtinen et al.\ immediately after Eq.~(37) of~\cite{HuhtinenEtAl2022} reads
\eql{\label{eq:periodic minimality}
 (\partial_{q_i}\hat H_\flat^T)(0)v_0=0\qquad(i=1,\ldots,d).
}
Since $v_0$ is constant, this is their row-sum condition, Eqs.~(40)--(41). At zero momentum uniform pairing fixes each row sum at $-\mu\nu$ and minimality requires its first derivatives to vanish.

What if the competing corrections vary from cell to cell? The sum in \cref{eq:row sum derivative} is the left side of the cell equation~\eqref{eq:cell equations}. Hence by \cref{prop:periodic attainment} a periodic frame $T$ satisfies \cref{eq:periodic minimality} if and only if it minimizes the metric among \emph{all} admissible bounded corrections.

We can also recover \cref{eq:periodic minimality} directly from the general criterion \cref{eq:minimality condition}. For a correction repeated in every cell, the mean square reduces to an average over a single cell. With
\eql{\label{eq:cell Laplacian}
 L_0:=\hat H_\flat(0)+\mu\nu\Id,\qquad
 (b_i)_\alpha=\mu\sum_{\beta,z}z_iw_{\alpha\beta}(z),
}
this average is, by \cref{eq:row sum derivative},
\eq{
 \frac1N\norm{L_0\varphi_i+b_i}^2
 =\norm{(\partial_{q_i}\hat H_\flat^T)(0)v_0}^2.
}
The cell equation $L_0\varphi_i=-b_i$ is solvable by \cref{prop:periodic attainment}. Its solutions are
\eql{\label{eq:periodic minimizer}
 \varphi_i=-L_0^+b_i+u,\qquad u\in\ker L_0,
}
where $L_0^+$ is the Moore--Penrose inverse and $u$ is real. For a simple zero eigenvalue the only freedom is the choice of origin. Requiring $\varphi_i\perp v_0$ then gives $u=0$ and $L_0^+$ acts on $v_0^\perp$ as the reduced resolvent. This is the orbital shift of Eq.~(38) in~\cite{HuhtinenEtAl2022}, written using the pseudoinverse in Eq.~(E28) of arXiv:2209.00007~\cite{HerzogArbeitmanEtAl2022}.

Tam and Peotta~\cite{TamPeotta2024} obtain the same linear system by minimizing the trace of the integrated metric and relate it to the row sums of the pair Hamiltonian. To compare with their Eqs.~(87)--(90) and~(94), note that
\eq{
 \frac{\ii}{(2\pi)^d}\int_{\TT^d}[\hat P(k),\partial_{k_i}\hat P(k)]_{\alpha\alpha}\,\dif^dk
 =-\frac2\mu(b_i)_\alpha
}
by integration by parts and \cref{eq:Fourier convention}. Thus their $R$ and $s_i$ are $L_0/\mu$ and $-2b_i/\mu$, respectively. Their equation $R\widetilde b_i=s_i/2$ for the natural orbital positions becomes $L_0\varphi_i=-b_i$.

\subsection{The Drude tensor and the inverse mass}\label{app:pair mass}
The state in which we computed the electric response singles out precisely the vector $v_0$ in the fiber at $q=0$. Indeed, for any translation-invariant $B$ with continuous symbol $\hat B$, \cref{eq:coherent state} gives
\eq{
 \omega_0(B)=\lim_{n\to\infty}\tr(R_nB)=\ip{v_0}{\hat B(0)v_0}.
}
To see this, observe that $(\calF\Omega_n)(q)=|\Lambda_n|^{-1/2}\sum_{x\in\Lambda_n}e^{-\ii q\cdot x}v_0$ and that the modulus squared of the scalar factor is an approximate identity at zero.

Taking $B=J_j\alpha_t(J_i)$ we obtain \cref{ass:coherent limit}, since the pair Hamiltonian and the currents have continuous symbols by locality. The geometric limits of \cref{ass:trace limits} were computed in \cref{prop:qgt periodic}. Thus under uniform pairing we can apply \cref{thm:projected Drude}.

Denote by $E(q)$ the lowest eigenvalue of $\hat H_\flat(q)$. By \cref{eq:pair spectral bounds,eq:periodic ground} it has a minimum $E(0)=-\mu\nu$. The inverse mass of the pair is the Hessian of $E$ at zero. Since $\hat H_\flat^T(q)$ and $\hat H_\flat(q)$ are unitarily equivalent, we may compute this Hessian in any minimizing frame from \cref{sec:periodic minimality}.

\begin{cor}\label{cor:periodic mass}
Suppose $-\mu\nu$ is a simple eigenvalue of $\hat H_\flat(0)$. Then, in units in which $\hbar=1$,
\eql{\label{eq:mass Drude}
 \br{\operatorname{Sym}\calD^{\mathfrak{H}_\flat,\mathfrak{T}}}_{ij}
 =\calD^{H_\flat}_{ij}
 =q_{\mathrm{pair}}^2\,\partial_{q_i}\partial_{q_j}E(0)
 =q_{\mathrm{pair}}^2(m_{\mathrm{pair}}^{-1})_{ij}.
}
\end{cor}
\begin{proof}
Choose a minimizing frame $T_*$ and a smooth normalized eigenvector $v(q)$ of $\hat H_\flat^{T_*}(q)$ for $E(q)$ near zero, with $v(0)=v_0$. By the Hellmann--Feynman formula,
\eq{
 \partial_{q_i}E(q)=\ip{v(q)}{(\partial_{q_i}\hat H_\flat^{T_*})(q)v(q)}.
}
Differentiating w.r.t.\ $q_j$ and setting $q=0$ we obtain
\eql{\label{eq:actual Hessian}
 \partial_{q_j}\partial_{q_i}E(0)
 =\ip{v_0}{(\partial_{q_j}\partial_{q_i}\hat H_\flat^{T_*})(0)v_0},
}
since both terms involving $\partial_{q_j}v(0)$ vanish by \cref{eq:periodic minimality}. Thus to second order in $q$ we may keep the vector $v_0$ in computing the energy. By \cref{eq:Bloch convolution},
\eql{\label{eq:frozen energy}
 \ip{v_0}{\hat H_\flat^{T_*}(q)v_0}
 =-\frac{\mu}{N(2\pi)^d}\int_{\TT^d}
 \tr_{\CC^N}\br{\hat P^{T_*}(k+q)\hat P^{T_*}(k)}\,\dif^dk.
}
Differentiating twice and integrating by parts in $k$ we obtain
\eql{
 \partial_{q_i}\partial_{q_j}E(0)
 &=\frac{\mu}{N(2\pi)^d}\int_{\TT^d}
   \tr_{\CC^N}\br{(\partial_{k_i}\hat P^{T_*}(k))(\partial_{k_j}\hat P^{T_*}(k))}\,\dif^dk
    \label{eq:minimal periodic metric}\\
 &=\frac{2\mu}{N(2\pi)^d}\int_{\TT^d}g^{T_*}_{ij}(k)\,\dif^dk
 =\mu G(Y_i^{\varphi_*},Y_j^{\varphi_*}),\label{eq:periodic summary}
}
where $\varphi_*$ is the correction defining $T_*$. The trace is periodic so the boundary terms cancel.

For $i=j$ the assertion now follows from \cref{prop:periodic attainment,thm:projected Drude}. For the direction $e_i+e_j$ we need only add the two equations \cref{eq:cell equations}, so that $\varphi_{i,*}+\varphi_{j,*}$ is again minimizing. The mixed entries follow by polarization.
\end{proof}
The expression for the inverse mass in \cref{eq:periodic summary} is that of Eq.~(39) in \cite{HuhtinenEtAl2022}, with $|U|=\mu$ and $n_\phi=1/N$. Simplicity entered only in differentiating the lowest pair band. The identification of the Drude tensor with the minimal metric holds also in the degenerate case.

\section{A disordered flat Chern band}\label{sec:disorder}
Can one give an example in which we actually gain something by allowing the corrections to depend on $x$? In the examples of \cref{sec:nonattainment} the pair graph broke up into components. Here we would like to keep the graph connected and, moreover, to see the effect of disorder on the Drude tensor. It is convenient to do this in two dimensions since we can then make sure, by choosing the Chern number appropriately, that some of the response survives.

\subsection{A flat Chern band with uniform pairing}
\label{subsec:chern concrete}
Let us first supply the one-particle projection used in \cref{example:chern nonattainment}. We need a flat band of nonzero Chern number for which both orbitals have the same weight on average. For this we use the two-band Chern model of \cite{QiWuZhang2006} in a suitable orbital basis. Denote by $S_1,S_2,S_3$ the Pauli matrices on $\CC^2_{\mathrm{internal}}$ and put
\eq{
 d(k)=(\sin k_1,\sin k_2,1+\cos k_1+\cos k_2),
 \qquad \widehat d(k)=\frac{d(k)}{|d(k)|}.
}
We take the lower-band projection and make a constant change of basis,
\eql{\label{eq:chern concrete projection}
 \hat P_0(k)&=\frac12\Bigl(\Id-\sum_{j=1}^3\widehat d_j(k)S_j\Bigr),
 \qquad
 F=\frac1{\sqrt2}\begin{pmatrix}1&1\\1&-1\end{pmatrix},\notag\\
 \hat P(k)&=F^*\hat P_0(k)F.
}
Both projections have rank one. The elementary identity
\eq{
 |d(k)|^2=1+2(1+\cos k_1)(1+\cos k_2)\ge1
}
shows that they extend analytically to a complex neighborhood of the real Brillouin torus, whence exponential decay of their real-space kernels.

With our sign convention for the curvature,
\eq{
 -\ii\tr_{\CC^2}\br{\hat P_0[\partial_{k_1}\hat P_0,\partial_{k_2}\hat P_0]}
 =-\frac12\widehat d\cdot
 (\partial_{k_1}\widehat d\times\partial_{k_2}\widehat d).
}
The north pole has three preimages under $\widehat d$, namely $(0,0),(\pi,0),(0,\pi)$, of local degrees $+1,-1,-1$, respectively. Hence $\deg\widehat d=-1$ and $\operatorname{Chern}(P_0)=+1$. Of course constant unitary conjugation leaves the Chern number unchanged, so that $\operatorname{Chern}(P)=+1$ as well.

The reason for the particular choice of $F$ is that $F^*S_1F=S_3$, so that the part of the projection which distinguishes the two diagonal entries is odd in the first momentum coordinate. Explicitly,
\eq{
 \hat P_{11}(k)=\frac12\left(1-\frac{\sin k_1}{|d(k)|}\right),
 \qquad
 \hat P_{22}(k)=\frac12\left(1+\frac{\sin k_1}{|d(k)|}\right).
}
Upon integration the odd terms drop out and we get $P_{aa}=1/2$ in real space for either orbital in every cell, as desired for uniform pairing with $\nu=1/2$. For any $\Delta>0$ the Hamiltonian
\eq{
 \hat H_0(k)=\Delta\bigl(\Id-\hat P(k)\bigr)
}
has an exactly flat band at zero, a gap $\Delta$ and an exponentially localized kernel. Taking the time reverse for the other spin gives
\eq{
 \hat P_\downarrow(k)=\overline{\hat P(-k)},
 \qquad \operatorname{Chern}(P_\downarrow)=-1,
}
so the Chern numbers of the two nontrivial spin sectors cancel.

We take the on-site interaction diagonal in the orbital basis in which the projection is $P=F^*P_0F$.

\subsection{What happens upon adding a random potential?}\label{sec:scalar disorder}
The first thing one might try is to add to this Hamiltonian a random on-site potential. Let $V_\omega$ be multiplication by independent random variables, one per site and orbital, uniformly distributed on $[-1,1]$. For $W\geq0$ one has, almost surely,
\eql{\label{eq:anderson spectrum}
 \sigma\br{\Delta(\Id-P)+W V_\omega}
 =[-W,W]\cup[\Delta-W,\Delta+W].
}
Indeed, the inclusion from left to right follows by the norm bound. Conversely, fix $v\in[-1,1]$. In arbitrarily large boxes one can find the potential arbitrarily close to the constant $v$ on both orbitals, almost surely. To see this, try disjoint translates of any given box. The probability of success in each trial, however small, is positive. A finitely supported approximate eigenvector of the unperturbed operator, translated into such a box, gives an approximate eigenvector at the energy shifted by $Wv$. It suffices to do this for a countable dense set of $v$'s.

Thus the gap closes at $W=\Delta/2$, whereas the lower band has already acquired a width for arbitrarily small $W>0$. What is the significance of this value of $W$ for localization? The argument just given says nothing about the spectral type. For $W$ sufficiently large Anderson localization follows from the fractional moment method of \cite{AizenmanMolchanov1993}. Indeed the hopping matrix elements decay exponentially and the independent variables have bounded density. The large disorder estimate gives no reason to identify its threshold with the closing of the gap.

For $0\leq W<\Delta/2$ let $P(W)$ be the projection onto the lower spectral island. Its Chern number remains one. Indeed, on any compact subinterval the Riesz formula gives norm continuity of $P(W)$ and of its position commutators. The kernels decay exponentially by the resolvent estimate in the gap. By ergodicity the traces per unit volume exist almost surely, first for a countable dense set of $W$'s and then by continuity throughout the subinterval. Thus the integer in \cref{prop:qgt chern} varies continuously.

Why not flatten this island once more and apply \cref{thm:projected Drude}? There remains the matter of uniform pairing. Differentiating at $W=0$ gives
\eq{
 P'(0)&=-\Delta^{-1}\br{P^\perp V_\omega P+PV_\omega P^\perp},\\
 P'(0)_{aa}&=-\frac2\Delta\left(P_{aa}V_\omega(a)
              -\sum_b|P_{ab}|^2 V_\omega(b)\right).
}
The coefficient of $V_\omega(a)$ in the last expression is $-1/(2\Delta)$, whereas in $P'(0)_{bb}$ for $b\ne a$ it is nonnegative. Already to first order the diagonal entries thus differ almost surely. There is a more immediate difficulty if we refrain from flattening. The compression of the kinetic energy to the lower island is no longer a scalar and would itself enter the current.

The effect of this type of disorder on a nearly flat band of nonzero Chern number was studied in \cite{LauEtAl2022}. See in particular Fig.~5 there for the bandwidth, gap and Chern number in a disordered Kane--Mele model. For a weak disorder calculation see \cite{KolarEtAl2026}. The distinction between disorder which preserves the flat band and disorder which lifts its degeneracy has also been investigated on the kagome lattice in \cite{KimKim2026}. The transport quantity considered in these works is the superfluid weight at finite density. Let us see what we can say about a single pair.

\subsection{Randomly mixing the two orbitals}\label{sec:orbital disorder}
Why did we make the same change of basis $F$ at every site in \cref{eq:chern concrete projection}? All we used for uniform pairing was that the two columns of $F$ have components of equal modulus. Let us therefore take for the columns at $x$
\eq{
 u_{x,s}=\frac1{\sqrt2}\binom{1}{s e^{\ii\theta_x}},
 \qquad s=\pm1,
 \qquad U_x=(u_{x,+},u_{x,-}).
}
Independently at every site we leave $\theta_x=0$ with probability $1-p$ and otherwise choose it uniformly on $[-\pi,\pi]$. Denoting by $U_\omega$ multiplication by $U_x$, put
\eql{\label{eq:random rotation}
 P_\omega=U_\omega^*P_0 U_\omega,\qquad
 H_{0,\omega}=\Delta(\Id-P_\omega).
}
Here $P_0$ is the projection \emph{before} the change of basis in \cref{eq:chern concrete projection}. Thus $p=0$ recovers precisely $P$. We take the time reverse for the other spin.

Have we done anything at all? Writing $V_x=F^*U_x$ we have merely conjugated the clean one-electron Hamiltonian by a unitary commuting with position. But we have left the attraction $-\mu\mathfrak{Q}$ unchanged. Upon rotating the two spins by $V_x$ and $\overline{V_x}$, respectively, a pair on a single orbital generally acquires components on two different orbitals. Thus the rotation need not preserve $\im\mathfrak{Q}$. With $K_z=(P_0)_{z,0}$ the bond weights entering the pair problem are now
\eql{\label{eq:random weights}
 (W_\omega)_{xs,yt}
 :=|(P_\omega)_{xs,yt}|^2
 =|u_{x,s}^* K_{x-y}u_{y,t}|^2,
 \qquad H_{\flat,\omega}=-\mu W_\omega .
}
The disorder is in the matrix elements of the hopping. The one-electron spectrum still consists of $0$ and $\Delta$.

Write $n=\widehat d$, $m=\int n_3\,\dif\bar k$, where all momentum integrals below are over $\TT^2$ with $\dif\bar k=\dif^2k/(2\pi)^2$. Since $K_0=(\Id-mS_3)/2$, we have $(P_\omega)_{xs,xs}=1/2$ for every realization. Moreover $m>0$. Indeed $\int|(\sin k_1,\sin k_2,t+\cos k_1+\cos k_2)|\,\dif\bar k$ is even and strictly convex in $t$, with derivative $m$ at $t=1$. Thus the two orbitals at each site are joined by an edge of weight $m^2/4$. Between neighboring sites the sum of the four weights is $\tr(K_zK_z^*)>0$ for $z=\pm e_i$, since the $S_i$ coefficient of $K_{e_i}$ is proportional to $\int\sin^2 k_i/|d(k)|\,\dif\bar k$. This proves connectedness.

Since $U_\omega$ commutes with position, it drops out of the trace over the two orbitals at each site in the quantum geometric tensor. In particular, for every realization,
\eql{\label{eq:random fixed geometry}
 \operatorname{Chern}(P_\omega)=1,\qquad G_{ij}=g\delta_{ij},\qquad
 g=\frac14\int|\partial_{k_1} n|^2\,\dif\bar k .
}
Here we used the reflection and rotation symmetries of $d$ in \cref{eq:periodic G}. We thus know the initial response of $H_{\flat,\omega}$ before drawing a single random variable. How much of it persists?

\paragraph{The thermodynamic state.}
For clarity let us check that \cref{thm:projected Drude} applies almost surely. For a translation covariant random operator $B_\omega$ with uniformly exponentially decaying kernel, the ergodic theorem gives
\eq{
 \lim_{l\to\infty}\tr(R_lB_\omega)
 =\frac12\EE\sum_{s,y,t}(B_\omega)_{0s,yt}.
}
Indeed we may remove the cutoff on the second index at a cost tending to zero by the boundary estimate of \cref{lem:Dirichlet}. The remaining average is over translates of the sum on the right. For the trace per unit volume one applies the same argument to the diagonal, omitting the factor $1/2$.

This gives the geometric limits in \cref{ass:trace limits} and takes care of products of the pair Hamiltonian and its position commutators. To obtain \cref{ass:coherent limit} we need only approximate the fixed-time propagators by polynomials in operator norm. For each $p$ we can take a common event of probability one by first considering rational times and then using norm continuity. We include also the averages for the finitely many bounded covariant functions used below and their products. In particular the tensor
\eq{
 D(p):=\frac1{\mu q_{\mathrm{pair}}^2}\calD^{H_{\flat,\omega}}
}
is almost surely deterministic. By \cref{thm:projected Drude} it also gives the symmetric response of the projected two electrons, in the same units.

\subsection{What is gained by a site-dependent correction?}
There is a simplification in computing $b_i$. In \cref{eq:b definition} we sum over both orbitals at the other end of each bond. Their basis drops out by completeness, whence
\eq{
 \frac1\mu(b_i)_{x,s}=u_{x,s}^*B_i u_{x,s},\qquad
 B_i:=\sum_z z_i K_z K_z^*
 =\ii\int(\partial_{k_i}\hat P_0)\hat P_0\,\dif\bar k
 =\frac14\int(n\times\partial_{k_i}n)\cdot S\,\dif\bar k .
}
For the last equality use the Pauli multiplication rule and integrate the derivative of $n$. By parity $B_1=cS_2$ and $B_2=-cS_1$, with
\eql{\label{eq:random c}
 c=\frac14\int\frac{1+(1+\cos k_2)\cos k_1}{|d(k)|^2}\,\dif\bar k>0 .
}
Indeed, writing $a=1+\cos k_2$, the average of the integrand over $k_1$ is $1/2+(1/2-a)/\sqrt{1+4a}$, positive for $0\leq a<2$. Thus, although the pair can hop arbitrarily far, the current applied to the constant function depends on the angle at just one site,
\eql{\label{eq:random current}
 b_i=\mu c h_i,\qquad
 (h_1,h_2)_{x,s}=s(\sin\theta_x,-\cos\theta_x).
}

Set $L_\omega=\Id/2-W_\omega$. For bounded real covariant functions write $(f,g)_{\rm av}=\frac12\EE\sum_s f_{0,s}g_{0,s}$. For such a correction, taking the box limit in \cref{eq:metric expansion} gives
\eql{\label{eq:random expansion}
 G(Y_i^\varphi,Y_i^\varphi)
 =g+4c(\varphi_i,h_i)_{\rm av}+2(\varphi_i,L_\omega\varphi_i)_{\rm av}.
}
For the first direction the linear term vanishes for \emph{every} correction depending only on $s$, since $\EE\sin\theta_x=0$. The best one can then do is $g$. On the other hand, taking $\varphi_1=-2c h_1$ and using $0\leq L_\omega\leq\Id/2$ and $(h_1,h_1)_{\rm av}=p/2$ gives
\eql{\label{eq:random strict direction}
 D_{11}(p)\leq g-2pc^2<g=D_{11}(0)\qquad (p>0).
}
The operator bound in the averaged form follows by cutting off as in \cref{lem:Dirichlet} and using \cref{eq:pair spectral bounds}. Thus no choice of two orbital positions, repeated throughout the lattice, suffices for the variational problem.

Could we have lost in one direction just what we gained in the other? Put
\eq{
 a_1=\int n_1^2\,\dif\bar k,\qquad
 \kappa=\frac{1-a_1}{2},\qquad
 v=\int(n_3-m)^2\,\dif\bar k,\qquad
 \kappa_p=\kappa-\frac{p(2-p)}8v .
}
\begin{prop}[Disorder and the trace of the Drude tensor]\label{prop:random trace}
For the family \cref{eq:random rotation}, and $0<p\leq1$,
\eql{\label{eq:random trace}
 \frac1{2\pi}\leq\tr D(p)
 \leq 2g-\frac{2c^2}{\kappa_p}
 <2g-\frac{2c^2}{\kappa}=\tr D(0).
}
\end{prop}
\begin{proof}
The lower bound is \cref{eq:bulk Drude bound}. For the upper bound take $\varphi_i=-t h_i$ in both directions, with the same $t\in\RR$. Since $h_1^2+h_2^2=1$ pointwise, the sum of the two right hand sides of \cref{eq:random expansion} is
\eq{
 2g-4ct+2t^2\sum_i(h_i,L_\omega h_i)_{\rm av}.
}
We claim that the sum multiplying $2t^2$ is $\kappa_p$. The only distinction to be made in the calculation is whether the two ends of the bond are at the same site.

Indeed, set $e_x=(\cos\theta_x,\sin\theta_x)^T$ and $M_x=\sum_s s u_{x,s}u_{x,s}^*=e_{x,1}S_1+e_{x,2}S_2$. By \cref{eq:random weights,eq:random current},
\eq{
 \sum_i(h_i,W_\omega h_i)_{\rm av}
 =\frac12\sum_z\EE\bigl[(e_0\cdot e_{-z})\tr(M_0 K_z M_{-z} K_z^*)\bigr].
}
Write $T=\EE(e_0e_0^T)=\diag(1-p/2,p/2)$ and let $C_z$ have entries $\tr(S_jK_zS_lK_z^*)$, $j,l=1,2$. The expectation under the sum is $\tr(T^2 C_z)$ for $z\ne0$ by independence, and $\tr(T C_0)$ for $z=0$. Now
\eq{
 C_0=\frac{1-m^2}2\Id_2,\qquad
 \sum_z(C_z)_{jl}=\int\tr_{\CC^2}\br{S_j\hat P_0 S_l\hat P_0}\,\dif\bar k
 =\int n_jn_l\,\dif\bar k=a_1\delta_{jl},
}
by Parseval and the fact that $\hat P_0(k)$ has rank one. Since $1-m^2-2a_1=v$, this gives
\eq{
 \sum_i(h_i,L_\omega h_i)_{\rm av}
 =\frac12-\frac12\br{a_1\tr(T^2)+\frac{1-m^2}2(1-\tr(T^2))}
 =\kappa_p .
}
This number is positive already by the edge between the two orbitals at each site. Minimization in $t$ gives $t=c/\kappa_p$. For $p=0$ we have $h_1=0$ and $h_2(x,s)=-s$. The latter spans the orthogonal complement of the constants in the two-dimensional cell and is thus an eigenvector of $L_\omega$ restricted to cell-periodic functions, i.e., of $L_0/\mu$ in the notation of \cref{eq:cell Laplacian}. Its eigenvalue is $\kappa$ by the calculation just made. Our trial correction solves the harmonic-coordinate equation exactly in this case. Finally $v>0$ since $n_3$ is nonconstant.
\end{proof}

What if we allow the two electrons to occupy the upper band? Since $\nu=1/2$ and $\Delta$ is the same for all $p$, the factor in \cref{eq:microscopic Drude} is independent of $p$. Thus for the states of \cref{eq:microscopic state} the strict decrease of the trace relative to the clean system persists for the full two-electron Hamiltonian.

When $p=1$, rotation of the lattice by a quarter turn, accompanied by adding $\pi/2$ to the angles, preserves the law of the hopping amplitudes. Indeed the corresponding rotation of $n$ is implemented by $e^{-\ii\pi S_3/4}$. Hence $D(1)$ is a multiple of the identity. In particular both its diagonal entries are at least $1/(4\pi)$.

\subsection{The cell calculation for a random sample}\label{sec:random computation}
How close is the trial correction to the optimum? We can answer this for a finite sample by repeating it periodically. For a square of side $\ell$ we draw the angles at its $\ell^2$ sites and repeat them on $\ZZ^2$. For $x,y$ in the square set
\eq{
 (W_\ell)_{xs,yt}
 =\sum_{z\equiv x-y\bmod\ell}|u_{x,s}^* K_z u_{y,t}|^2,
 \qquad L_\ell=\Id/2-W_\ell.
}
It matters here that we square before summing. Two hops to different translates of the same orbital enter the real-space metric separately. Likewise, the displacement in \cref{eq:b definition} is the full displacement $z$, even for a hop across the boundary. We can use \cref{eq:random current} unchanged.

Write $(\cdot,\cdot)_\ell$ for the inner product divided by $2\ell^2$. As in \cref{sec:periodic minimality}, we solve the cell equations on the orthogonal complement of the constants. Using \cref{eq:periodic minimizer} gives
\eql{\label{eq:simulation formula}
 D^{(\ell)}_{ij}=g\delta_{ij}-2c^2(h_i,L_\ell^+h_j)_\ell .
}
Here the coordinates are still measured in units of the original lattice spacing. One can also obtain \cref{eq:simulation formula} directly from \cref{eq:random expansion} with cell averages, by minimizing and polarizing. In particular there is no boundary twist to differentiate numerically.

\begin{table}[htbp]
\centering
\renewcommand{\arraystretch}{1.17}
\begin{tabular}{c@{\qquad}cc@{\qquad}ccc@{\qquad}c}
\hline
 &\multicolumn{2}{c}{$\ell=64$}&\multicolumn{3}{c}{$\tr D^{(\ell)}$}&\\
$p$ & $D_{11}$ & $D_{22}$ & $\ell=16$ & $\ell=32$ & $\ell=64$ & $2g-2c^2/\kappa_p$\\
\hline
$0$ & $0.11341$ & $0.06810$ & $0.18150$ & $0.18150$ & $0.18150$ & $0.18150$\\
$0.25$ & $0.10605$ & $0.07235$ & $0.17843$ & $0.17838$ & $0.17840$ & $0.17963$\\
$0.5$ & $0.09924$ & $0.07696$ & $0.17625$ & $0.17622$ & $0.17620$ & $0.17820$\\
$0.75$ & $0.09301$ & $0.08189$ & $0.17491$ & $0.17492$ & $0.17491$ & $0.17730$\\
$1$ & $0.08721$ & $0.08726$ & $0.17450$ & $0.17447$ & $0.17447$ & $0.17699$\\
\hline
\end{tabular}
\caption{Drude coefficients in units of $\mu q_{\mathrm{pair}}^2$. For each $p>0$ and each period we averaged over 128 independent samples. The last column is the trial value in infinite volume. The row $p=0$ is the clean system.}\label{tab:disorder}
\end{table}

For \cref{tab:disorder} we used a uniform $128\times128$ mesh in momentum space to Fourier transform $P_0$ and to compute $g=0.113408$, $c=0.092668$ and $\kappa=0.379039$ (rounded). We summed the resulting Fourier coefficients in \cref{eq:random weights} after taking the modulus squared, folding the displacements $z\in\{-64,\ldots,63\}^2$ into the cell. We solved $L_\ell f_i=h_i$ by preconditioned conjugate gradients, with relative residual below $3\cdot10^{-12}$ for each nonzero right hand side. Doubling the momentum mesh in each direction for the first four samples at each $p>0$ and $\ell=64$ changed the entries by less than $10^{-10}$. The estimated standard errors of the means in the two directional columns and the three trace columns were below $2.6\cdot10^{-5}$ and $3.6\cdot10^{-5}$, respectively. These refer only to sampling.

At $p=1$ the trace for period $64$ is about $0.17447$, compared with $0.18150$ in the clean system. The second direction has in fact gained some of what the first lost. The strict decrease of the trace in infinite volume follows from \cref{prop:random trace} independently of the computation. Convergence of the periodic approximations as $\ell\to\infty$ would require a separate argument.

\paragraph{Does the spectral gap play a role?}
In this example we can even close the gap without changing the projected response. Let $\xi_x$ be independent and uniform on $(0,1)$, independently of the angles, and replace $H_{0,\omega}$ by
\eq{
 \Delta P_\omega^\perp M_\xi P_\omega^\perp.
}
Since every $\xi_x$ is strictly positive almost surely, the kernel is still precisely $\im P_\omega$. Yet almost surely there are arbitrarily large boxes in which all $\xi_x$ are arbitrarily small. In a box of radius $R$ with $\xi_y\leq\eta$ throughout, the unit vector $\sqrt2 P_\omega^\perp\delta_{x,s}$ at its center $x$ has energy at most $\Delta(\eta+C e^{-\gamma R})$ by uniform exponential locality, for some $C,\gamma>0$. Thus the gap above zero has disappeared. Here we have deliberately compressed the random potential to the complementary subspace. The projected Drude tensor is therefore unchanged. The comparison with the full system in \cref{prop:microscopic Drude} relied on the complementary subspace having a single energy and does not apply here.

\appendix
\section{The differential geometry of the quantum geometric tensor}\label[appendix]{app:geometry}
In \cref{sec:qgt} we spoke of the length of a tangent vector at a projection. A rotation of two orbitals at a single site may well change the projection, yet the corresponding tangent vector, being of finite rank, has length zero. In what space, then, are we measuring lengths? And what is special about the plane spanned by the two spatial tangent vectors when the determinant bound is saturated?

For the latter question it suffices to consider the two vectors and their images under the complex structure of the Grassmannian. After dividing out the null directions we shall see that equality means that the plane is a complex line, provided the metric on it is positive definite. We shall then show why, in this case, neither vector can be shortened by varying the coordinates.

\subsection{The tangent space and its null directions}\label{app:tangents}
\begin{defn}[The projection manifold]
The Grassmannian of projections with infinite-dimensional image and kernel is
\eql{\label{eq:qgt infinite Grassmannian}
 \Gras{\infty,\infty}{\calH}
 :=\Set{P\in\BLO{\calH}\mid P=P^*=P^2,\quad
       \dim\im P=\dim\ker P=\infty}.
}
We give it the operator-norm topology. The usual graph charts make it a smooth real Banach manifold. For $\norm{Q-P}<1$ the space $\im Q$ is the graph of a bounded operator from $\im P$ to $\ker P$. We take the adjoint of this operator as the local coordinate of $Q$ at $P$.
\end{defn}
We have singled out this component for definiteness. The following calculation applies to all ranks and coranks, including the trivial projections.

A particularly simple way of varying a projection while preserving its rank and corank is to conjugate it by a one-parameter group of unitaries. Infinitesimally this accounts for all the variations.

\begin{prop}[Tangent operators and commutator derivations]
\label{prop:qgt tangent bundle}
We use the shorthand notation $\delta_A(P)\equiv\ii[A,P]$ for $A=A^\ast\in\calB(\calH)$. The tangent space at $P$ and the tangent bundle are
\eql{\label{eq:qgt tangent bundle}
 T_P\Gras{\infty,\infty}{\calH}
 &=\Set{\delta_A(P)\mid A=A^\ast\in\calB(\calH)},\\
 T\Gras{\infty,\infty}{\calH}
 &=\Set{(P,\delta_A(P))\mid P\in\Gras{\infty,\infty}{\calH},\quad
                         A=A^\ast\in\calB(\calH)}.
}
The bundle projection sends $(P,\delta_A(P))$ to $P$. 
\end{prop}
\begin{proof}
Given $P\in\Gras{\infty,\infty}{\calH}$ and
$A=A^\ast\in\calB(\calH)$, the curve
\eq{
 P(t):=e^{\ii tA}Pe^{-\ii tA}
}
in $\Gras{\infty,\infty}{\calH}$ is smooth in the operator norm, with
\eq{
 P(0)=P,\qquad \dot P(0)=\ii[A,P]=\delta_A(P).
}
Thus $\delta_A(P)\in T_P\Gras{\infty,\infty}{\calH}$.

For the converse we have to recover a generator from a given
$V\in T_P\Gras{\infty,\infty}{\calH}$. Let $P(t)$ be a smooth curve in $\Gras{\infty,\infty}{\calH}$ with $P(0)=P$ and $\dot P(0)=V$. Differentiating $P(t)^*=P(t)$ and $P(t)^2=P(t)$ at $t=0$ we find
\eq{
 V^*=V,\qquad PV+VP=V.
}
In particular the tangent vector is off-diagonal w.r.t.\ the projection. Multiplying the second identity on both sides by $P$ gives $PVP=0$, whence
\eq{
 [P,[P,V]]=PV+VP-2PVP=V.
}
Since $\ii[P,V]$ is bounded and self-adjoint, the identity
\eq{
 V=\ii[\ii[P,V],P]
}
gives the desired representation of $V$, and hence also the description of the tangent bundle and its projection.
\end{proof}

The particular choice of generator in this proof is worth keeping in mind. The map assigning it to the tangent vector is the canonical complex structure on the Grassmannian, with the sign convention
\eql{\label{eq:qgt ambient complex structure}
 \calJ_PV:=\ii[P,V],\qquad \calJ_P^2V=-V.
}
Indeed, in the graph chart above the coordinate of $V$ is $PV P^\perp$ and that of $\calJ_PV$ is $\ii PV P^\perp$. Using the graph operator itself as coordinate gives $-\calJ_P$.

On the real tangent space $Q_P$ is a complex-valued bilinear form. To discuss its positivity we extend it sesquilinearly to the complexification, where we allow complex linear combinations of tangent operators. The complex structure $\calJ_P$ in \cref{eq:qgt ambient complex structure} acts on the real tangent space itself, so $\calJ_P V$ is again self-adjoint. To compare the two operations observe that
\eq{
 (\calJ_PV)P=-\ii VP.
}
On any real linear subspace $E$ of tangent vectors at $P$
on which all mixed limits exist, we extend $Q_P$ sesquilinearly
to the complexification $E_{\CC}=E+\ii E$ by
\eq{
 Q_P(V,W):=\tau(PV^*WP),
}
conjugate-linearly in $V$ and linearly in $W$.

\begin{prop}\label{prop:qgt hermitian}
The quantum geometric tensor $Q_P$ is a positive semidefinite
Hermitian form on $E_{\CC}$. In particular, for all
$V,W\in E_{\CC}$,
\eq{
 Q_P(V,W)&=\overline{Q_P(W,V)},\\
 Q_P(V,V)&\geq0,\\
 |Q_P(V,W)|^2&\leq Q_P(V,V)Q_P(W,W).
}
Consequently, $g_P$ is a positive semidefinite symmetric
bilinear form and $\omega_P$ is an alternating bilinear form
on $E$.
\end{prop}

\begin{proof}
Since $C_L$ is a finite-rank orthogonal projection,
\eq{
 \tau_L(PV^*WP)
 &=\frac1{v_L}\tr(C_LPV^*WPC_L)\\
 &=\frac1{v_L}\HSip{VPC_L}{WPC_L}.
}
Hermitian symmetry, positivity and Cauchy--Schwarz for the Hilbert--Schmidt inner product persist as $L\to\infty$. Taking real and imaginary parts gives the assertions for $g_P$ and $\omega_P$, respectively.
\end{proof}

The complex structure introduced above relates the two forms as follows.

\begin{prop}[Complex compatibility of the ambient tensor]
\label{prop:qgt ambient compatibility}
Whenever the relevant limits exist, the real tangent operators satisfy
\eql{\label{eq:qgt ambient compatibility}
 Q_P(V,\calJ_PW)&=-\ii Q_P(V,W),\\
 g_P(V,\calJ_PW)&=\omega_P(V,W),\qquad
 g_P(\calJ_PV,\calJ_PW)=g_P(V,W).
}
\end{prop}
\begin{proof}
By off-diagonality $PV\calJ_PW=-\ii PVW$ and $P(\calJ_PV)(\calJ_PW)=PVW$. Thus the corresponding limits with $\calJ_P$ inserted exist as well, and taking real parts gives the remaining assertions.
\end{proof}

%The tensor $Q_P$ is defined only on directions for which the stated
%limits exist. Moreover, it can have null directions: for a finite-rank
%tangent operator $V$, one has $g_P(V,V)=0$. On a common admissible real
%linear space, Cauchy--Schwarz implies that a null direction is
%orthogonal to every direction for both $g_P$ and $\omega_P$. One can
%therefore quotient by these null directions. If the space is also
%preserved by $\calJ_P$, the complex structure descends to that quotient.
%These statements concern the tangent geometry at $P$. The trace per
%unit volume alone does not supply a smooth nondegenerate K\"ahler
%metric on the whole projection manifold.

Suppose now that all pairings exist on $E$. By \cref{prop:qgt ambient compatibility} they exist also on $\widetilde E:=E+\calJ_PE$. Let
\eq{
 \calN_P:=\Set{V\in\widetilde E\mid g_P(V,V)=0}.
}
Cauchy--Schwarz shows that $Q_P(V,W)=0$ for $V\in\calN_P$ and $W\in\widetilde E$. Moreover $\calN_P$ is invariant under $\calJ_P$. Thus on $\widetilde E/\calN_P$ we have an inner product, an orthogonal complex structure and the alternating form $g_P(\cdot,\calJ_P\cdot)$. For instance, to decide whether the two spatial directions span a complex line we need at most four real dimensions before taking the quotient.

\subsection{Distances between projections}\label{app:distance}
Could we have made the identification already for the projections themselves? Recall that for finite matrices the squared chordal distance between two projections is half the Hilbert--Schmidt norm squared of their difference. On the lattice consider accordingly
\eql{\label{eq:chordal distance}
 d(P,Q):=\limsup_{n\to\infty}
 \frac{\HSn{(P-Q)C_n}}{\sqrt{2v_n}}.
}
In other words we compare the two projections by applying them to the same localized orbitals and averaging the squared differences of the resulting vectors. The triangle inequality holds before taking the upper limit, hence also afterwards. Identifying projections at distance zero gives a metric space. In particular a finite-rank difference gives distance zero.

How fast does a curve of projections move in this distance? If $P(t)=P+tV+R(t)$ with $\norm{R(t)}=o(|t|)$, then
\eq{
 \frac{\HSn{R(t)C_n}}{\sqrt{v_n}}\leq\sqrt{N}\norm{R(t)}=o(|t|)
}
uniformly in $n$. Hence by the triangle inequality
\eq{
 \lim_{t\to0}\frac{d(P,P(t))^2}{t^2}
 =\frac12\limsup_{n\to\infty}\tau_n(V^2).
}
For $P,V$ exponentially localized and $g_P(V,V)$ defined, the right hand side is precisely $g_P(V,V)$. Indeed $V^2=2PV^2+[V,PV]$ and we may apply \cref{lem:qgt boundary}. In particular this computation applies to the curves generated by the corrected positions in \cref{prop:qgt coordinate corrections} whenever the diagonal limit exists.

Thus in \cref{thm:minimal metric} we are asking how small we can make the squared speed at $t=0$ of the curve
\eq{
 t\longmapsto e^{\ii tY_i^\varphi}P e^{-\ii tY_i^\varphi}
}
by varying the bounded part of its generator.

\subsection{Ideality and minimality}\label{app:ideal}
Let $d=2$ and consider the two spatial tangent vectors $\delta_{Y_1^\varphi}(P),\delta_{Y_2^\varphi}(P)$ of \cref{eq:qgt affine tangent directions}. We may vary them independently, yet by \cref{eq:qgt corrected chern} the alternating form evaluated on them remains unchanged. Whenever the limits in \cref{eq:qgt corrected tensors} and the original Chern pairing exist, we have
\eq{
 \sqrt{\det g^\varphi}\ \geq\ |\omega^\varphi_{12}|
 =\frac{|\operatorname{Chern}(P)|}{4\pi}.
}
To interpret this inequality put $E=\operatorname{span}_{\RR}\{\delta_{Y_1^\varphi}(P),\delta_{Y_2^\varphi}(P)\}$ and pass to the quotient of $E+\calJ_PE$ by the null directions as in \cref{app:tangents}. When $g^\varphi>0$ the image of $E$ is a real plane in this Hermitian space. The determinant bound in \cref{eq:qgt chern bounds} is Wirtinger's inequality for this plane. Mera and Ozawa give this interpretation for the finite-dimensional band problem in Prop.~3 of Appendix~A of~\cite{MeraOzawa2021}.

In \cref{defn:qgt ideal spatial} we called the geometry ideal in case of equality, assuming $g^\varphi>0$. On the quotient the metric and the alternating form determine the complex structure $\calJ_P$ by \cref{eq:qgt ambient compatibility}. If we repeat the construction on the plane, will the resulting operator still square to minus the identity?

\begin{defn}[Ideal geometry on a space of tangent vectors]\label{defn:qgt ideal geometry}
Let $E$ be a nonzero finite-dimensional real space of tangent directions at
$P$ on which the tensor is defined and $g_P|_E$ is positive definite.
Define the real linear map $J_E:E\to E$ by
\eql{\label{eq:qgt induced complex structure}
 \omega_P(u,v)=g_P(u,J_Ev)\qquad(u,v\in E).
}
We call the geometry on $E$ \emph{ideal} when
\eql{\label{eq:qgt ideal compatibility}
 J_E^2=-\Id_E.
}
This is the linear K\"ahler compatibility condition. In any real basis
of $E$ we have $J_E=g^{-1}\omega$, so the condition reads
$(g^{-1}\omega)^2=-\Id$.
In particular, $E$ must have even dimension.

For corrected spatial coordinates, take
$E=\operatorname{span}_{\RR}\{\delta_{Y_1^\varphi}(P),\ldots,\delta_{Y_d^\varphi}(P)\}$.
If $g_P|_E$ is degenerate and all mixed pairings on $E$ exist,
Cauchy--Schwarz implies that both $g_P$ and $\omega_P$ descend to
the quotient of $E$ by the null space of $g_P|_E$. If this quotient
is nonzero, we may apply the definition of ideality to the induced
forms on it.
\end{defn}

Let us check that on the spatial plane the two definitions agree. In the first assertion below we use \cref{defn:qgt ideal geometry}, in the second \cref{defn:qgt ideal spatial}.

\begin{prop}[Ideality on a spatial plane]\label{prop:qgt ideal plane}
Under the hypotheses of \cref{prop:qgt coordinate corrections} in
$d=2$, suppose the original Chern pairing and all corrected QGT
entries exist, and $g^\varphi>0$.
Then the following are equivalent:
\begin{enumerate}
 \item The corrected geometry is ideal.
 \item The determinant bound is saturated:
 \eql{\label{eq:qgt ideal determinant}
  \det g^\varphi=(\omega^\varphi_{12})^2
  =\frac{\operatorname{Chern}(P)^2}{16\pi^2}.
 }
 \item The plane spanned by $\delta_{Y_1^\varphi}(P),\delta_{Y_2^\varphi}(P)$ is preserved
 by $\calJ_P$ modulo the null directions of $g_P$.
\end{enumerate}
\end{prop}
\begin{proof}
On a plane the equivalence of the first two assertions follows by inspection. Writing $c=\omega^\varphi_{12}$ and multiplying the two $2\times2$ matrices gives
\eq{
 \br{(g^\varphi)^{-1}\omega^\varphi}^2
 =-\frac{c^2}{\det g^\varphi}\Id_2.
}

To see where the ambient complex structure enters, take the real span of $E$ and $\calJ_PE$ and divide out the null directions. By \cref{prop:qgt ambient compatibility} all the pairings in question exist and $\calJ_P$ descends to an isometry. Comparing the two compatibility relations, we recognize $J_E$ as the $g_P$-orthogonal projection of $\calJ_P|_E$ back onto $E$.

If $E$ is invariant under $\calJ_P$ modulo null directions there is nothing to project out and this restriction squares to $-\Id_E$. Conversely, if $J_E^2=-\Id_E$, skew-adjointness gives $g_P(J_Ev,J_Ev)=g_P(v,v)$. Thus in projecting $\calJ_Pv$ back onto the plane we have lost nothing in norm, whence the third assertion.
\end{proof}

The complex structure $\calJ_P$ is available on the Grassmannian irrespective of the positions chosen. Assuming $g^\varphi>0$, ideality asks that $\calJ_P$ preserve the spatial plane modulo the null directions of $g_P$. For $\operatorname{Chern}(P)\ne0$ the required positivity of $g^\varphi$ follows from \cref{cor:qgt chern bounds}. At zero Chern number the determinant bound can be saturated simply by degeneracy. To saturate also the \emph{trace} bound one needs in addition equality in the arithmetic-geometric mean inequality used above, i.e., $g^\varphi=|\omega^\varphi_{12}|\Id_2$.

We still owe the reader an explanation of why, having minimized the area in this way, we have also minimized the length of each of the two vectors. The point will be that we can vary just one of them at a time without affecting the Chern pairing. We shall do the calculation in finite boxes so as to dispense with any assumption on the existence of mixed limits involving the variation.

\begin{prop}[Ideal geometry is minimal in two dimensions]
\label{prop:qgt ideal implies minimal}
Under \cref{ass:qgt locality}, let $d=2$ and let $\varphi$ be a
bounded correction for which the geometry is ideal and
$g^\varphi>0$.
Then $\varphi$ is minimal among all bounded diagonal corrections
for which the compared diagonal metric limits exist. In particular,
it is minimal in any such admissible class containing it.
\end{prop}
\begin{proof}
The point is that equality in Cauchy--Schwarz makes the two off-diagonal parts proportional in the mean, with a \emph{non-real} proportionality constant. Indeed, let $T_i=P^\perp Y_i^\varphi P$ and set $a=Q^\varphi_{11}>0$, $z=Q^\varphi_{12}/a$. By ideality we have
\eq{
 \lim_{n\to\infty}\tau_n\br{(T_2-zT_1)^*(T_2-zT_1)}=0.
}
Moreover, $\Im{z}\ne0$, because $g^\varphi>0$ and
$\det g^\varphi=\br{\Im{Q^\varphi_{12}}}^2$.

On the other hand, for any bounded real diagonal $F$, put $T_F=P^\perp FP$. In proving invariance of the Chern pairing in \cref{prop:qgt coordinate corrections} we saw that
\eq{
 \lim_{n\to\infty}\Im{\tau_n(T_F^*T_i)}=0,
 \qquad i=1,2.
}
Here only the mixed commutator limits enter, which we obtained by the boundary estimate. Applying Cauchy--Schwarz in the finite box and using boundedness of $T_F$ we also get
\eq{
 \tau_n(T_F^*T_2)-z\tau_n(T_F^*T_1)\longrightarrow0.
}
The two quantities are asymptotically real. Since $\Im{z}\ne0$, the imaginary part of the last relation and then its real part imply $\tau_n(T_F^*T_i)\to0$ for both $i$. Expanding the square, whenever the two diagonal limits on the left exist we get
\eq{
 &Q_P(\delta_{Y_i^\varphi+F}(P),\delta_{Y_i^\varphi+F}(P))
   -Q_P(\delta_{Y_i^\varphi}(P),\delta_{Y_i^\varphi}(P))\\
 &\qquad=\lim_{n\to\infty}\tau_n(T_F^*T_F)\ge0.
}
In particular the limit on the right exists as well. It remains to take $F=M_{\psi_i-\varphi_i}$.
\end{proof}

\subsection{Ideality before and after averaging}
Let $T_*$ be a frame satisfying the criterion of \cref{sec:periodic minimality}. By \cref{prop:periodic attainment} it realizes minimal geometry in the sense of \cref{defn:qgt minimal geometry}, even in comparison with bounded nonperiodic corrections for which the metric limits exist. In two dimensions we saw in \cref{prop:qgt ideal implies minimal} that ideality implies minimality. If we wish to check whether the minimizing frame gives also ideal geometry, to which metric should we apply the determinant criterion of \cref{defn:qgt ideal spatial}?

Recall the definitions of $g_{ij}(k)$ and $\Omega_{12}(k)$ in \cref{sec:Bloch tensor}. By positivity of $q(k)$ we have at each momentum
\eq{
 \det g(k)\ge\frac{\Omega_{12}(k)^2}{4},
 \qquad
 \operatorname{tr}_{\RR^2}g(k)\ge|\Omega_{12}(k)|.
}
For a single band see also~\cite{Roy2014}. Where $g(k)>0$, equality in the determinant bound expresses complex compatibility at that momentum. For equality in the trace bound one needs in addition isotropy, $g(k)=|\Omega_{12}(k)|\Id_2/2$. For the relation to the K\"ahler property of the Bloch projection see Thm.~1 of~\cite{MeraOzawa2021}. In~\cite{MeraOzawaFlat2021} the same authors construct K\"ahler bands for which the metric and the Berry curvature become increasingly uniform as the number of bands increases.

What difference does it make whether we take the determinant before or after averaging? Write $\dif\bar k=\dif^2k/(2\pi)^2$ and $g_{\mathrm{av}}=\int_{\TT^2}g(k)\,\dif\bar k$. For filled bands of non-interacting electrons $g_{\mathrm{av}}$ is the metric on the torus of boundary twists in the thermodynamic limit. The comparison of the two quantum volumes by Ozawa and Mera~\cite{OzawaMera2021}, Eqs.~(11)--(16), reads in our normalization
\eq{
 \frac{|\operatorname{Chern}(P)|}{4\pi}
 \ \leq\ \int_{\TT^2}\sqrt{\det g(k)}\,\dif\bar k
 \ \leq\ \sqrt{\det g_{\mathrm{av}}}\,.
}
Equality holds on the left iff the pointwise determinant bound is saturated everywhere and $\Omega_{12}$ does not change sign. If $g(k)>0$ for all $k$, equality on the right holds iff the $g(k)$ are all positive multiples of one and the same matrix, see Thm.~2 of~\cite{MeraOzawa2021}. Thus even if the geometry is ideal at each $k$, the induced complex structure may vary with $k$.

Pullback to the Brillouin zone and subsequent averaging both preserve positivity of the quantum geometric tensor~\cite{PeottaTorma2015}. Compatibility of the metric and the alternating form with a complex structure can be lost at either step, as the equality conditions above show.

When do we have equality throughout? By \cref{eq:Chern normalization} this happens iff the average of $q(k)$ has a nonzero null vector. Since $q(k)$ is positive semidefinite and continuous, such a vector must be a null vector of $q(k)$ for \emph{every} $k$. Conversely, any such common null vector is annihilated by the average. For the relation of this condition to the holomorphicity of the Bloch functions in the case of a single band see Wang et al.~\cite{WangCanoEtAl2021}. It is for the averaged tensor, with $g_{\mathrm{av}}>0$, that ideality implies minimality by \cref{prop:qgt ideal implies minimal}.

For a lower bound on transport we can, however, average the inequality itself. By \cref{eq:Chern normalization,eq:qgt chern invariance} the integral of $\Omega_{12}$ is unchanged by the choice of orbital frame.

In particular we may use the minimizing frame $T_*$, in which by \cref{thm:minimal metric,prop:periodic attainment} and the normalization in \cref{eq:qgt corrected normalization} we find
\eq{
 \operatorname{tr}_{\RR^2}\calD^{H_\flat}
 &=\frac{2\mu q_{\mathrm{pair}}^2}{N(2\pi)^2}
   \int_{\TT^2}\operatorname{tr}_{\RR^2}g^{T_*}(k)\,\dif^2k\\
 &\ge\frac{2\mu q_{\mathrm{pair}}^2}{N(2\pi)^2}
   \left|\int_{\TT^2}\Omega^{T_*}_{12}(k)\,\dif^2k\right|\\
 &=\frac{\mu q_{\mathrm{pair}}^2}{\pi N}|\operatorname{Chern}(P)|.
}
This gives a second derivation of \cref{eq:bulk Drude bound}, this time in the minimizing frame. Here too we used neither ideality nor simplicity of the ground eigenvalue of the pair fiber.

\newpage
\section{The microscopic response for two flat bands}\label[appendix]{app:microscopic}

What makes the calculation in \cref{prop:microscopic Drude} possible is that the free resolvent, compressed to the space of on-site pairs, is an affine function of $H_\flat$. We shall use this fact twice, first to find the bottom of the spectrum and then to compute the current correlation.

\paragraph{The bottom of the spectrum.}
For $H_0=\Delta P^\perp$ the occupation projections $\mathfrak{E}_j$ of \cref{sec:projected response} are the spectral projections of $\mathfrak{H}_0$ at $j\Delta$, $j=0,1,2$. Put $W=|A|^2$ and $L=H_\flat+\mu\nu\Id=\mu(\nu\Id-W)$. By \cref{eq:pair factorization,eq:one outside} and $\sum_{j=0}^2\mathfrak{E}_j=\Id$,
\eql{\label{eq:three compressions}
 \iota^*\mathfrak{E}_0\iota=W,\qquad
 \iota^*\mathfrak{E}_1\iota=2(\nu\Id-W),\qquad
 \iota^*\mathfrak{E}_2\iota=(1-2\nu)\Id+W.
}
Since $W\mathbf{1}=\nu\mathbf{1}$, this also proves the assertion about the row sums in \cref{sec:microscopic}.

For $z>0$ let $\mathfrak{G}_z=(\mathfrak{H}_0+z)^{-1}$ and $C_z=\mathfrak{G}_z\iota$. By \cref{eq:three compressions},
\eql{\label{eq:two band compression}
 S(z):=\iota^*\mathfrak{G}_z\iota
 &=a(z)\Id-\frac{\beta(z)}{\mu}L,\notag\\
 a(z)&=\frac{\nu}{z}+\frac{1-\nu}{2\Delta+z},\qquad
 \beta(z)=\frac1z-\frac2{\Delta+z}+\frac1{2\Delta+z}
 =\frac{2\Delta^2}{z(\Delta+z)(2\Delta+z)}.
}
Since $\mu a(u)=1$ and $L\ge0$, we have $\mu S(u)\le\Id$. Equivalently, $\norm{\sqrt\mu\,\mathfrak{G}_u^{1/2}\iota}\le1$, whence $\mathfrak{K}:=\mathfrak{H}+u\Id\ge0$ by \cref{eq:inclusion identities}. On the other hand,
\eq{
 \mathfrak{K}C_u&=\iota(\Id-\mu S(u))=\beta(u)\iota L,\\
 \norm{\Phi_n}^2&=-\ip{\Omega_n}{(\partial_z S)(u)\Omega_n}\longrightarrow m:=-a'(u)>0,
}
where we used $L\Omega_n\to0$ from \cref{eq:approximate ground}. Thus $\mathfrak{K}\Psi_n\to0$ and $\Psi_n\rightharpoonup0$, proving the first assertion.

\paragraph{The current.}
Fix a real linear combination $X$ of the coordinates and let $\mathfrak{X}$ be the corresponding component of the center of mass. Primes on operators denote the derivations $\delta_X$ and $\delta_{\mathfrak{X}}$ on the respective spaces. Since $\mathfrak{X}\iota=\iota X$, the interaction commutes with $\mathfrak{X}$ and $\mathfrak{K}'=\mathfrak{H}_0'$. All successive commutators of $\mathfrak{H}_0$ with $\mathfrak{X}$ are bounded by locality of $P$, so the derivation of \cref{eq:linear response} applies to the full system in this direction. Commuting position once and twice through \cref{eq:two band compression} at $z=u$ gives
\eql{\label{eq:two band derivatives}
 C_u^*\mathfrak{K}'C_u
 &=\frac{\beta(u)}{\mu}L',\notag\\
 C_u^*\br{\mathfrak{K}''-2\mathfrak{K}'\mathfrak{G}_u\mathfrak{K}'}C_u
 &=\frac{\beta(u)}{\mu}L''.
}
The second identity already exhibits a contribution to the initial response which will cancel against part of the current correlation.

In order to compute that correlation we need to know how the free resolvent acts on $h_n:=\mathfrak{K}'\Phi_n$. We claim that $\norm{(\Id-\mathfrak{E}_1)h_n}\to0$, i.e., up to an error vanishing in the box limit the current applied to $\Phi_n$ lies in the sector with one electron in each band. To see this let $\chi_n=\iota\Omega_n$. By \cref{eq:one outside}, $\mathfrak{E}_1\chi_n\to0$. Also $\mathfrak{K}'\chi_n\to0$. Indeed, in the basis $(\delta_a\otimes s_\uparrow)\wedge(\delta_b\otimes s_\downarrow)$ its $ab$ component is
\eq{
 -\frac{\ii\Delta}{2}[X,P]_{ab}\br{(\Omega_n)_b-(\Omega_n)_a},
}
so only bonds crossing the boundary contribute, as in \cref{eq:current on ground}.

Put $\mathfrak{B}=\mathfrak{E}_0-\mathfrak{E}_2=\Id-\mathfrak{H}_0/\Delta$. On $\im(\mathfrak{E}_0+\mathfrak{E}_2)$ the resolvent $\mathfrak{G}_u$ is a linear combination of $\Id$ and $\mathfrak{B}$. The term proportional to $\Id$ contributes $o(1)$ to $h_n=\mathfrak{K}'\mathfrak{G}_u\chi_n$ by the preceding observation. Using $\mathfrak{E}_1=\Id-\mathfrak{B}^2$ we thus get
\eq{
 h_n&=\frac12\left(\frac1u-\frac1{2\Delta+u}\right)\mathfrak{K}'\mathfrak{B}\chi_n+o(1)
 =\kappa\mathfrak{E}_1'\chi_n+o(1),\qquad
 \kappa=\frac{\Delta}{2}\left(\frac1u-\frac1{2\Delta+u}\right).
}
Here we used $\Delta\mathfrak{E}_1'=\mathfrak{K}'\mathfrak{B}+\mathfrak{B}\mathfrak{K}'$. As $\mathfrak{E}_1'$ is off-diagonal w.r.t.\ $\mathfrak{E}_1$, this proves the claim. Differentiating $\mathfrak{E}_1^2=\mathfrak{E}_1$ twice we find
\eq{
 \norm{\mathfrak{E}_1'\chi_n}^2
 =\frac12\ip{\chi_n}{\mathfrak{E}_1''\chi_n}+o(1)
 =\frac1\mu\ip{\Omega_n}{L''\Omega_n}+o(1)
 \longrightarrow G(X,X)
}
by \cref{eq:three compressions,eq:initial trace response}. In particular, for each fixed $z>0$,
\eql{\label{eq:one excited electron}
 \mathfrak{G}_z h_n=\frac{h_n}{\Delta+z}+o(1),\qquad
 \norm{h_n}^2\longrightarrow\eta:=\kappa^2 G(X,X).
}

\paragraph{The Drude coefficient.}
Write $v_n=L'\Omega_n$, $c=\mu G(X,X)$ and
\eq{
 r(\delta)=\lim_{n\to\infty}\ip{v_n}{(L+\delta\Id)^{-1}v_n},\qquad
 r=\lim_{\delta\downarrow0}r(\delta).
}
By \cref{eq:current on ground,lem:energy bound,thm:response}, $r$ is finite and the auxiliary Drude coefficient in this direction is $q_{\mathrm{pair}}^2(c-2r)$. From \cref{eq:two band derivatives,eq:one excited electron} we obtain
\eq{
 C_z^*h_n&=\frac{\Delta+u}{\Delta+z}C_u^*h_n+o(1)
 =\frac{\Delta+u}{\Delta+z}\frac{\beta(u)}{\mu}v_n+o(1),\\
 c_*&:=\lim_{n\to\infty}\ip{\Phi_n}{\mathfrak{K}''\Phi_n}
 =\frac{\beta(u)}{\mu}c+\frac{2\eta}{\Delta+u}.
}
For $\epsilon>0$ set $z=u+\epsilon$. By the resolvent identity and \cref{eq:two band compression},
\eq{
 (\mathfrak{K}+\epsilon\Id)^{-1}
 &=\mathfrak{G}_z+\mu C_z(\Id-\mu S(z))^{-1}C_z^*,\\
 \Id-\mu S(z)&=\beta(z)(L+\delta_z\Id),\qquad
 \delta_z=\frac{1-\mu a(z)}{\beta(z)}>0.
}
Taking the box limit at fixed $\epsilon$ we thus have
\eql{\label{eq:microscopic resolvent limit}
 \lim_{n\to\infty}\ip{h_n}{(\mathfrak{K}+\epsilon\Id)^{-1}h_n}
 =\frac{\eta}{\Delta+z}
 +\frac{\beta(u)^2}{\mu\beta(z)}
 \left(\frac{\Delta+u}{\Delta+z}\right)^2r(\delta_z).
}
As $\epsilon\downarrow0$ the right hand side tends to
$r_*:=\eta/(\Delta+u)+\beta(u)r/\mu$.

To pass to the Cesàro average, let $\rho_n$ be the spectral measure of $\mathfrak{K}$ in the vector $\mathfrak{K}'\Psi_n$. These measures have common compact support in $[0,2\Delta+u]$ and their masses tend to $\eta/m$. By \cref{eq:microscopic resolvent limit} they converge weakly to a measure $\rho$, since the constants and the functions $\lambda\mapsto(\lambda+\epsilon)^{-1}$, $\epsilon>0$, span a dense subspace of the continuous functions on this interval by the resolvent identity and Stone--Weierstrass. By monotone convergence,
\eq{
 \int_{[0,\infty)}\frac{\dif\rho(\lambda)}{\lambda}=\frac{r_*}{m}<\infty,
}
so in particular $\rho(\{0\})=0$.

The current in the chosen direction is $-q_{\mathrm{pair}}\mathfrak{K}'$. Since $\mathfrak{K}\Psi_n\to0$, we may drop the outer time evolution in \cref{eq:Duhamel derivation} at each fixed time, just as in the proof of \cref{thm:response}. Thus the longitudinal response at $t\ge0$, divided by $q_{\mathrm{pair}}^2$, is
\eq{
 \frac{c_*}{m}-2\int\frac{1-\cos(t\lambda)}{\lambda}\,\dif\rho(\lambda).
}
The Cesàro average of the integrand is bounded by $2/\lambda$ and tends to $1/\lambda$ for $\lambda>0$. Dominated convergence therefore gives for the Drude coefficient in the same units
\eq{
 \frac{c_*-2r_*}{m}
 =\frac{\beta(u)}{\mu m}(c-2r),\qquad
 \frac{\beta(u)}{\mu m}
 =\frac{2\Delta^2}{(\Delta+u)(2\Delta+2u-\mu)},
}
where we used $u(2\Delta+u)=\mu(2\nu\Delta+u)$ from \cref{eq:two band binding}. The terms containing $\eta$ have thus canceled. By polarization and \cref{thm:projected Drude} we obtain \cref{eq:microscopic Drude}.

\newpage
\begingroup
\let\itshape\upshape
\printbibliography
\endgroup
\end{document}

